\documentclass[aps,prl,reprint,superscriptaddress,longbibliography,floatfix]{revtex4-2}

\usepackage{amsmath,amssymb,bm}
\usepackage{slashed}
\usepackage{graphicx}
\usepackage{booktabs}
\usepackage{multirow}
\usepackage{xcolor}
\usepackage{hyperref}
\usepackage{microtype}
\usepackage{array}
\usepackage[normalem]{ulem}
\DeclareUnicodeCharacter{03B3}{\ensuremath{\gamma}}
\DeclareUnicodeCharacter{03C0}{\ensuremath{\pi}}
\hypersetup{colorlinks=true,citecolor=blue,linkcolor=blue,urlcolor=blue}

\newcommand{\MSbar}{\overline{\mathrm{MS}}}

\begin{document}

\title{Precise Determination of Pion and Kaon Distribution Amplitudes from Lattice QCD}

\collaboration{\bf{Lattice Parton Collaboration ($\rm {\bf LPC}$)}}

\author{Ji-Hao Wang}
\affiliation{Institute of Theoretical Physics, Chinese Academy of Sciences, Beijing 100190, China}

\author{
Mengchu Cai}
\affiliation{CAS Key Laboratory of Theoretical Physics, Institute of Theoretical Physics, Chinese Academy of Sciences, Beijing 100190, China}

\author{Jun~Hua}
\email[Corresponding author: ]{junhua@scnu.edu.cn}
\affiliation{State Key Laboratory of Nuclear Physics and Technology, Institute of Quantum Matter, South China Normal University, Guangzhou 510006, China}
\affiliation{Guangdong Basic Research Center of Excellence for Structure and Fundamental Interactions of Matter, Guangdong Provincial Key Laboratory of Nuclear Science, Guangzhou 510006, China}

\author{Xiangdong~Ji}
\affiliation{Tsung-Dao Lee Institute and School of Physics and Astronomy,
Shanghai Jiao Tong University, Shanghai 201210, China}

\author{Jian~Liang}
\affiliation{State Key Laboratory of Nuclear Physics and Technology, Institute of Quantum Matter, South China Normal University, Guangzhou 510006, China}
\affiliation{Guangdong Basic Research Center of Excellence for Structure and Fundamental Interactions of Matter, Guangdong Provincial Key Laboratory of Nuclear Science, Guangzhou 510006, China}

\author{Andreas~Sch\"afer}
\affiliation{Institut f\"ur Theoretische Physik, Universit\"at Regensburg, D-93040 Regensburg, Germany}

\author{Wei~Wang}
\affiliation{State Key Laboratory of Dark Matter Physics, Key Laboratory for Particle Astrophysics and Cosmology (MOE), Shanghai Key Laboratory for Particle Physics and Cosmology, School of Physics and Astronomy, Shanghai Jiao Tong University, Shanghai 200240, China}
\affiliation{Southern Center for Nuclear-Science Theory (SCNT), Institute of Modern Physics, Chinese Academy of Sciences, Huizhou 516000, Guangdong Province, China}

\author{Yi-Bo~Yang}
\email[Corresponding author: ]{ybyang@mail.itp.ac.cn}
\affiliation{CAS Key Laboratory of Theoretical Physics, Institute of Theoretical Physics, Chinese Academy of Sciences, Beijing 100190, China}
\affiliation{School of Fundamental Physics and Mathematical Sciences, Hangzhou Institute for Advanced Study, UCAS, Hangzhou 310024, China}
\affiliation{International Centre for Theoretical Physics Asia-Pacific, Beijing/Hangzhou, China}
\affiliation{School of Physical Sciences, University of Chinese Academy of Sciences,
Beijing 100049, China}

\author{Jian-Hui~Zhang}
\affiliation{School of Science and Engineering, The Chinese University of Hong Kong, Shenzhen 518172, China}

\author{Qi-An Zhang}
\affiliation{School of Physics, Beihang University, Beijing 102206, China}

\date{\today}

\begin{abstract}
We present a precision lattice-QCD determination of the
$x$-dependent leading-twist pion and kaon light-cone
distribution amplitudes (LCDAs) within large-momentum
effective theory (LaMET).
Operator selection based on LaMET power counting reduces
statistical uncertainties in the correlator ratio by a factor of $5$--$6$, enabling
systematic control of excited-state contamination.
Combining Wilson-line self-renormalization,
leading-renormalon resummation, next-to-next-to-leading-order
(NNLO) matching, and asymptotic long-distance continuation yields better control on the systematic uncertainties and then the
most precise lattice determinations of these LCDAs to date.
By replacing the first and second moments of the LCDA with values obtained from local operators that are consistent within uncertainties but more precise, our LCDA predictions are further improved.
NNLO predictions for pion and kaon electromagnetic form factors demonstrate the
importance of LCDA shape information beyond the lowest moments and the potential
of our precision LCDAs to improve predictions for hard exclusive processes.
\end{abstract}

\maketitle

\paragraph{Introduction.---}

The leading-twist light-cone distribution amplitude
(LCDA) describes the longitudinal momentum sharing
between the valence quark and antiquark in a meson.
It enters QCD factorization formulas for electromagnetic
and transition form factors~\cite{Lepage:1980fj,Efremov:1979qk},
hard exclusive meson production~\cite{Collins:1996fb},
and nonleptonic heavy-meson decays~\cite{Beneke:1999br}.
For the pion and kaon, these distributions also encode
nonperturbative information about the structure of light
mesons and flavor-$SU(3)$ breaking.
Exclusive amplitudes sample the LCDA through convolutions
with hard-scattering kernels, making their predictions
sensitive to its shape as well as its lowest moments.
Precise knowledge of the momentum-fraction dependence,
with reliable uncertainties, is therefore needed to
connect the internal structure of light mesons to
hard exclusive observables.

Lattice QCD has made substantial progress toward this goal.
Calculations of local twist-two matrix elements have
established precise low-order pion and kaon
moments~\cite{Gottlieb:1986ie,Martinelli:1987si,Braun:2015axa,RQCD:2019osh},
while large-momentum effective theory
(LaMET)~\cite{Ji:2013dva,Ji:2014gla,Ji:2020ect}
provides access to the $x$ dependence through spatial
correlations of boosted mesons.
Early calculations~\cite{Zhang:2017bzy,Zhang:2017zfe,Zhang:2020gaj} have led to the LPC22 determination at physical quark masses, with continuum and large-momentum extrapolations~\cite{LatticeParton:2022zqc}.
Although LPC22 provided the full information on the $x-$dependence of LCDA, the low-order moments extracted from it are much less precise than those obtained from local matrix elements. This imprecision
is already relevant to the pion electromagnetic form factor, whose NNLO analysis depends on combinations of LCDA moments and yields different predictions for different lattice inputs~\cite{Chen:2023byr}. As the perturbative description of hard exclusive processes advances~\cite{Braun:2021grd,Gao:2021iqq,Chen:2024oem, Dai:2026nzt,Chen:2026wtl}, more precise first-principles determinations of the full distributions are needed to separate uncertainties in meson structure from other theoretical effects in comparisons with data. 

Operator selection based on LaMET power
counting~\cite{Burkardt:2002uc,Ji:2003fw,Ji:2020ect}
can substantially reduce statistical uncertainty~\cite{Zhang:2025hyo}
and enable systematic control of excited-state
contamination~\cite{Ji:2026pen}.
Recent theoretical developments—the complete NNLO meson-LCDA matching kernel~\cite{Ji:2025mvk}, leading-renormalon resummation (LRR) for Wilson-line mass subtraction~\cite{Holligan:2023rex,Zhang:2023bxs}, renormalon subtraction and logarithmic resummation~\cite{Baker:2024zcd,Cloet:2024vbv}, and the asymptotic expansion of Euclidean Wilson-line correlators~\cite{Ji:2026vir}, also substantially reduce the systematic uncertainty in converting quasi-DAs to LCDAs.

In this work, we determine the pion and kaon LCDAs
at physical quark masses using three lattice spacings,
with continuum and large-momentum extrapolations. We also compute the first and second moments from local twist-two operators on the same lattice setup, and combine them to obtain $x$-dependent LCDAs with significantly reduced errors relative to our previous determination. Our precision determination thus provides access to nonperturbative shape information beyond the lowest moments, whose phenomenological relevance we examine through NNLO predictions for meson electromagnetic form factors.

\paragraph{Numerical setup.---}
\label{sec:framework}

For a pseudoscalar meson $M=\pi,K$, the leading-twist LCDA
is defined by the light-cone matrix element
\begin{align}
&\langle 0|
\bar q_\ell(\tau n)\slashed n\gamma_5
W(\tau n,0)q_2(0)
|M(P)\rangle
\nonumber\\
&\qquad =
i f_M(n\cdot P)
\int_0^1 dx\,
e^{-ix\tau(n\cdot P)}\phi_M(x,\mu),
\label{eq:lcda_def}
\end{align}
where $n^2=0$, $W$ is a straight Wilson line, and
$\int_0^1 dx\,\phi_M(x,\mu)=1$.
We assign $x$ to the light-quark or light-antiquark
constituent, so that the strange constituent in the kaon
carries $1-x$.

In this work, normalized non-local matrix elements
\begin{align}
\tilde{h}^{\rm B}_{M}(z,P_z;{\Gamma})
&=e^{-{\rm i}\lambda/2}\frac{\langle O_{A}(z)|M(P_z)\rangle}{\langle O_{A}(0)|M(P_z)\rangle},\ \lambda=zP_z,
\label{eq:h_bare}
\end{align}
are calculated using the two point correlation at sufficiently large source-sink separation with the source interpolator $\bar{q}_\ell\Gamma q_2$, and $O_{A}(z)
=\bar q_\ell(z\hat{\mathbf z})
\gamma_5\gamma_t W(z\hat{\mathbf z},0)
q_2(0)$. We perform the calculation on the 
HISQ gauge ensembles~\cite{MILC:2012znn}. Based on LaMET power counting~\cite{Burkardt:2002uc,Ji:2003fw,Ji:2020ect}, both the signal-to-noise ratios and also finite-momentum correction can be sensitive to the choice of $\Gamma$, as discussed below.

To avoid residual contamination from hadronic external states, we apply the self-renormalization procedure~\cite{LatticePartonLPC:2021gpi} to the gauge-fixed Wilson line, with LRR included in the short-distance perturbative input to address the leading renormalon ambiguity at short distances~\cite{Holligan:2023rex,Zhang:2023bxs}. After dividing these matrix elements by the perturbative zero-momentum expression to convert to the ratio scheme~\cite{Zhang:2024omt}, the renormalized correlation $\widetilde h_M^R(\lambda,P_z)=Z_h^{-1}(z)\widetilde h_M^{\rm B}(z,P_z)$ becomes less sensitive to whether LRR is incorporated.

Eventually the light-cone distribution in momentum space is obtained with the NNLO matching~\cite{Ji:2025mvk},
\begin{equation}
\begin{aligned}
\phi_M(x,\mu)
&=\bigl[(C^{\rm NNLO})^{-1}\otimes\widetilde\phi_M^R\bigr](x,P_z,\mu)\\
&\quad+\mathcal O\!\left(\frac{\Lambda_{\rm QCD}^2}{(xP_z)^2},
\frac{\Lambda_{\rm QCD}^2}{[(1-x)P_z]^2}\right),
\end{aligned}\label{eq:fourier_lcda}
\end{equation}
where $\widetilde\phi_M^R(x,P_z)
=\int_{-\infty}^{\infty}\frac{d\lambda}{2\pi}\,
e^{i(x-\frac12)\lambda}\,\widetilde h_M^R(\lambda,P_z)$, and $\widetilde h_M^R(\lambda,P_z)$ at
$\lambda$ beyond the separations measured on the lattice is obtained
using the recently developed asymptotic expansion of
Euclidean Wilson-line correlators~\cite{Ji:2026vir}. 
We extrapolate the matched distributions first
to the continuum and then to the infinite-momentum limit, keeping $x$ fixed in both steps. 

The details of the renormalization with different schemes, large $\lambda$ extrapolation, and also matching procedure are described in the Supplemental Material~\cite{supply}.

To independently test the lattice analysis, we also
calculate the lowest pion and kaon moments $\langle \xi^{n} \rangle_M = \int_{0}^{1} (2x-1)^{n} \phi_M(x) \, \mathrm{d}x$ from local
twist-two operators, 
\begin{align}
    & i f_{M} p_{(\mu} p_{\nu)} \langle \xi \rangle_{M} = \langle \Omega | O^{-}_{\mu\nu} | M(\mathbf{p}) \rangle , \\
    & i f_{M} p_{(\mu} p_{\nu} p_{\rho)} \langle \xi^{2} \rangle_{M} = \langle \Omega | O^{-}_{\mu\nu\rho} | M(\mathbf{p}) \rangle ,
\end{align}
where
$O^{-}_{\mu\nu} = \bar{\psi}_{1} \gamma_{(\mu} \gamma_5 [\overrightarrow{D}_{\nu)} - \overleftarrow{D}_{\nu)}] \psi_{2}$, 
$O^{\pm}_{\mu\nu\rho} = \bar{\psi}_{1} \gamma_{(\mu}\gamma_5 [\overleftarrow{D}_{\nu} \overleftarrow{D}_{\rho)} \pm 2 \overleftarrow{D}_{\nu} \overrightarrow{D}_{\rho)} + \overrightarrow{D}_{\nu} \overrightarrow{D}_{\rho)}] \psi_{2}$, and the parentheses denote symmetrization and subtraction of the trace. These moments can also be extracted from \(\widetilde h^{R}_M(\lambda,P_z)\) at small \(\lambda\), while they suffer from \(1/P_z^2\) corrections arising from the unsubtracted trace.

\begin{table}[!h]
\centering
\caption{Ensembles and measurement statistics for the nonlocal
LCDA calculation (upper block) and the independent local-moment
calculation (lower block). Valence meson masses are in MeV.}
\label{tab:ensembles}
\resizebox{\columnwidth}{!}{\begin{tabular}{l|ll|cc|c}
\hline
\hline
Ensembles & $a$ (fm) & $L^3 \times T$ & $m_{\pi}^{\rm v}$ & $m_{\eta_s}^{\rm v}$ & $N_{\rm conf} \times N_{\rm meas}$ \\
\hline
a06m130  & 0.0574(5) & $96^3 \times 192$ & 141 & 713 & $561 \times 64$ \\
a09m130  & 0.0882(7) & $64^3 \times 96$  & 136 & 692 & $710 \times 48$ \\
a12m130  & 0.1213(9) & $48^3 \times 64$  & 134 & 677 & $906 \times 32$ \\
\hline
\hline
a04m310  & 0.0425(5) & $64^3 \times 192$ & 300 & 636 & $187 \times\ \ \! 8$ \\
a06m310  & 0.0574(5) & $48^3 \times 144$ & 332 & 656 & $\ \ \!83 \times 16$ \\
a06m130 & $0.0574(5)$ & $96^3\times192$ & 142 & 715 & \ \ \! $50 \times 96$ \\
a09m310  & 0.0882(7) & $32^3 \times 96$  & 313 & 647 & $129 \times 12$ \\
a09m130 & $0.0882(7)$ & $64^3\times96$ & 138 & 693 & \ \ \! $97 \times 96$ \\
a12m310  & 0.1213(9) & $24^3 \times 64$  & 310 & 612 & $200 \times \ \ \!4$ \\
a12m220S & 0.1213(9) & $24^3 \times 64$  & 222 & --  & $\ \ \!86 \times 16$ \\
a12m220  & 0.1213(9) & $32^3 \times 64$  & 225 & --  & $\ \ \!85 \times 16$ \\
a12m130  & 0.1213(9) & $48^3 \times 64$  & 131 & 679 & $165 \times 64$ \\
\hline
\end{tabular}}
\end{table}

As collected in Table~\ref{tab:ensembles}, three physical-mass MILC $N_f=2+1+1$ HISQ gauge ensembles~\cite{MILC:2012znn} at $a\simeq0.12$, $0.09$, and $0.06\,\mathrm{fm}$  listed in the upper block of Table~\ref{tab:ensembles}
are used to calculate these
nonlocal matrix elements, with the clover
valence fermions and one step of HYP smearing on the gauge links~\cite{Hasenfratz:2001hp}.

The local operator calculation uses the same lattice setup as that used for the non-local operators, on nine ensembles in the lower block of Table~\ref{tab:ensembles}.
Those ensembles cover four lattice spacings,
$a\simeq0.042$--$0.121\,\mathrm{fm}$, and several
light-quark masses, including three around the physical point. Heavier-than-physical pion mass ensembles are used to correct the mistuning effect of physical quark masses, and 
provide qualitative estimate on the finite-volume effects. Compared with the previous RQCD calculation~\cite{RQCD:2019osh}, our procedure is similar while has more tightly controlled results at physical point, which strongly constrains the pion-mass dependence of the pion second moment.

\begin{figure}[htbp]
    \centering
    \includegraphics[width=\columnwidth]
    {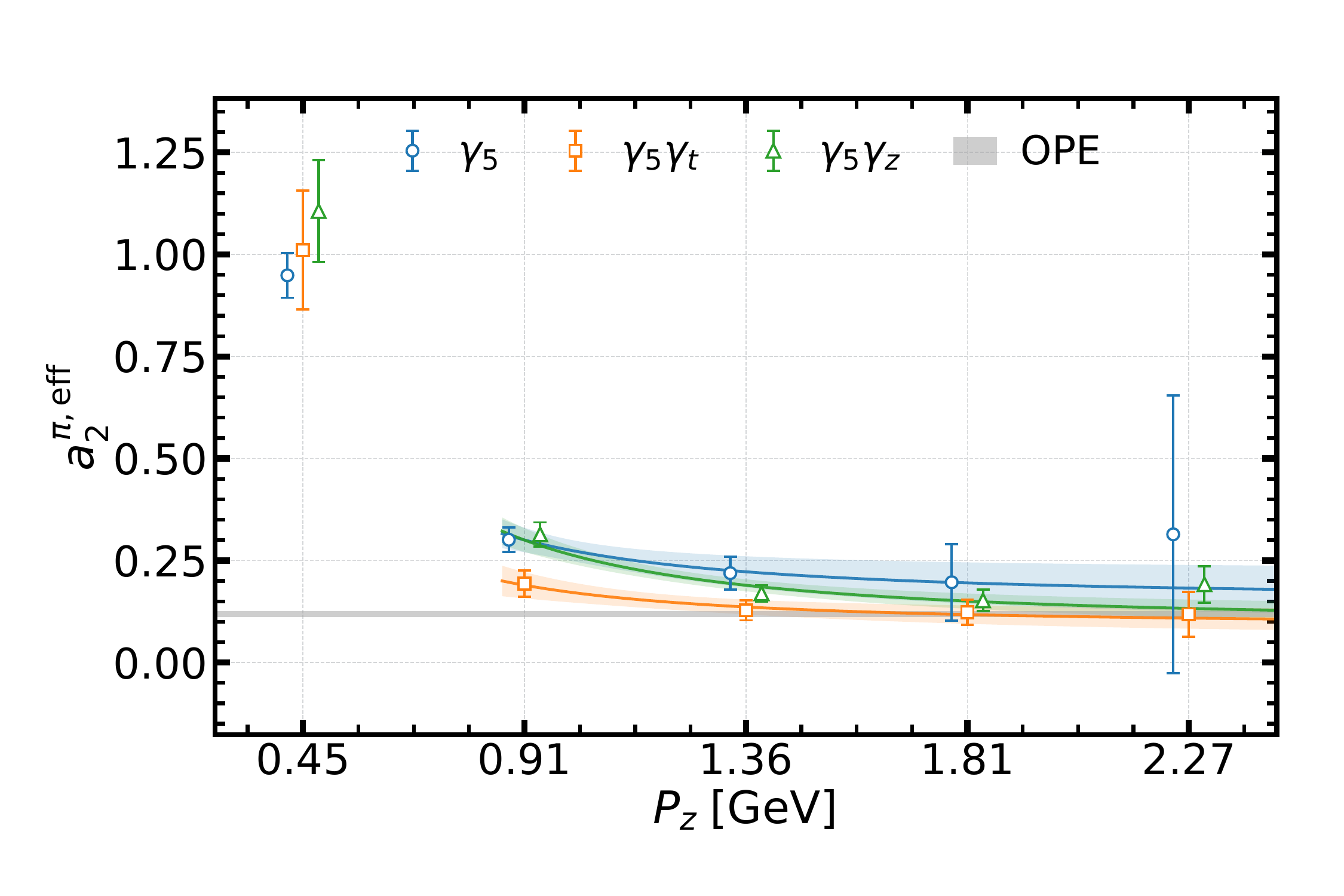}

    \caption{
    Momentum dependence of $a_{2}^{\pi,\mathrm{eff}}$ from short-distance correlations
    after LRR and coordinate-space NNLO matching on the a06m130 ensemble.
    Blue circles, orange squares, and green triangles denote the $\gamma_5$, $\gamma_5\gamma_t$, and $\gamma_5\gamma_z$ sources, respectively.
    The colored bands show separate fits linear in $1/P_z^2$ to the four highest momenta.
    The gray band shows $a_2^\pi$ from the independent local OPE calculation on the same ensemble.
    }
    \label{fig:coordinate_validation}
\end{figure}

Inspired by LaMET power counting~\cite{Burkardt:2002uc,Ji:2003fw,Ji:2020ect},
we systematically examine all relevant combinations of source
and sink Dirac structures, identifying a $\gamma_5\gamma_t$ sink
with either $\Gamma=\gamma_5\gamma_t$ or $\gamma_5\gamma_z$
axial source as the preferred combinations, which offer both improved
signal-to-noise ratios and weaker finite-momentum dependence.
Fig.~\ref{fig:coordinate_validation} compares the effective
second Gegenbauer moment $a_2^{\pi,\mathrm{eff}}(P_z)$
obtained on ensemble a06m130 with the kinematically enhanced
axial sources and the conventional pseudoscalar source $\Gamma=\gamma_5$,
using a short-distance fit with a Gegenbauer expansion
truncated at $a_2^\pi$. For $P_z> $1 GeV, the axial sources increase the relative weight of the boosted meson state, and the gain in the signal-to-noise ratio of the correlator at fixed source--sink separation grows with momentum, reaching a factor of approximately \(5\)--\(6\) at the largest momentum \(P_z=2.27\) GeV. This makes it possible to systematically separate and treat excited-state contamination and residual momentum dependence, thereby overcoming a major statistical limitation of the nonlocal calculation.

Fig.~\ref{fig:coordinate_validation} also compares $a_2^{\pi} = \frac{7}{12}(5\langle \xi^2 \rangle_{\pi} - 1) $ from the local operator in the $\overline{\mathrm{MS}}$
scheme and 2 GeV scale (gray band) with $a_{2}^{\pi,\mathrm{eff}}(P_z)$ with different momentum $P_z$. At sufficiently large \(P_z\), \(a_{2}^{\pi,\mathrm{eff}}(P_z)\) from the \(\gamma_5\gamma_t\) source agrees with the local reference computed at the smallest nonzero momentum, despite having a significantly larger statistical uncertainty that grows rapidly with \(P_z\).

More information on the analogous checks of $a_{1,2}^K$ and detailed comparison procedure can be found in the Supplemental Material~\cite{supply}.

\paragraph{Numerical Results and Discussion.---}

The improved nonlocal signals provide more precise input
to the LaMET analysis, but the precision of the final
LCDAs also depends on the subsequent extraction.
The resulting gain thus extends beyond the statistical
quality of the input data to the complete LCDA determination.

\begin{figure}[t]
    \centering
    \includegraphics[width=\columnwidth]{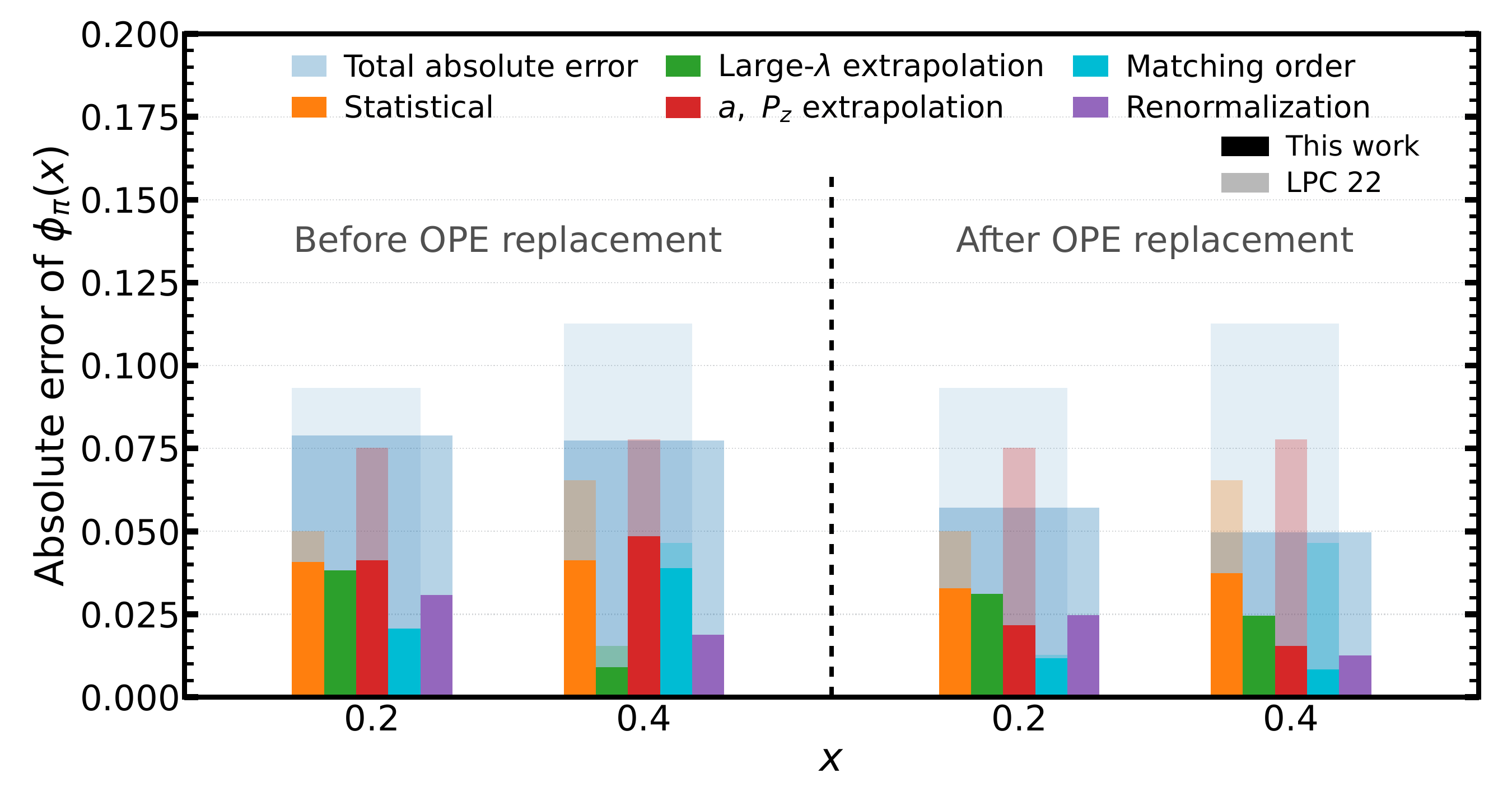}
    \caption{
    Absolute uncertainties of the pion LCDA in this work
    (dark colors) and LPC22 (light colors). The left and right halves show our results before and after replacing $a_2^\pi$ with its local OPE value, respectively.
    Blue bars show the total uncertainty and the remaining
    colors identify the individual contributions.
    The bars show binned root-mean-square uncertainties. After replacement, the ratios of the LPC22 totals to ours are $1.6$ at $x=0.2$ and $2.3$ at $x=0.4$.
    }
    \label{fig:pion_error_budget}
\end{figure}

Fig.~\ref{fig:pion_error_budget} compares the absolute
uncertainties of our pion LCDA with those of LPC22~\cite{LatticeParton:2022zqc}.
The pointwise total uncertainty before moment replacement is reduced by approximately a
factor of $1.2$ at $x=0.2$ and $0.8$ and a factor of $1.5$ at $x=0.4$ and $0.6$.
After replacing $a_2^\pi$ with its local OPE value, the corresponding pointwise reduction factors relative to LPC22 are approximately $1.5$ at $x=0.2$ and $2.5$ at $x=0.4$. Significant suppression of the statistical uncertainty of our correlation function allows us to use more conservative plateau fit to isolate the ground state, thus the reduction in the statistical uncertainty of the extracted LCDA is less significant with much better control on the excited state contamination. The combined uncertainty from the $a$ and $P_z$ extrapolations also decreases, and we estimate the matching-order uncertainty from the
difference between NLO and NNLO results, replacing the
scale-variation estimate used for this purpose in LPC22.
We also include the systematic uncertainty from renormalization.
Imposing the normalization $a_0=1$ and the local OPE values of $a_2^\pi$ ($a_{1,2}^K$ for the kaon) further reduces the total uncertainty, particularly the contribution from the $a$ and $P_z$ extrapolations.

The uncertainty estimates and stability tests for each
stage of the extraction are detailed in the Supplemental
Material~\cite{supply}.

Fig.~\ref{fig:lcda_final} shows our final
pion (upper panel) and kaon (lower panel) LCDAs, respectively, in the
$\overline{\mathrm{MS}}$ scheme at $\mu=2\,\mathrm{GeV}$,
obtained after continuum and large-momentum extrapolations. Both distributions exhibit nonasymptotic structure relative to $\phi_{\mathrm{as}}(x)=6x(1-x)$.
The pion LCDA is symmetric under $x\leftrightarrow1-x$,
while the kaon displays flavor-$SU(3)$ breaking, with
negative $a_1^K$ when $x$ denotes the light-quark momentum fraction.

\begin{figure}[htbp]
    \centering

    \includegraphics[width=0.95\linewidth]{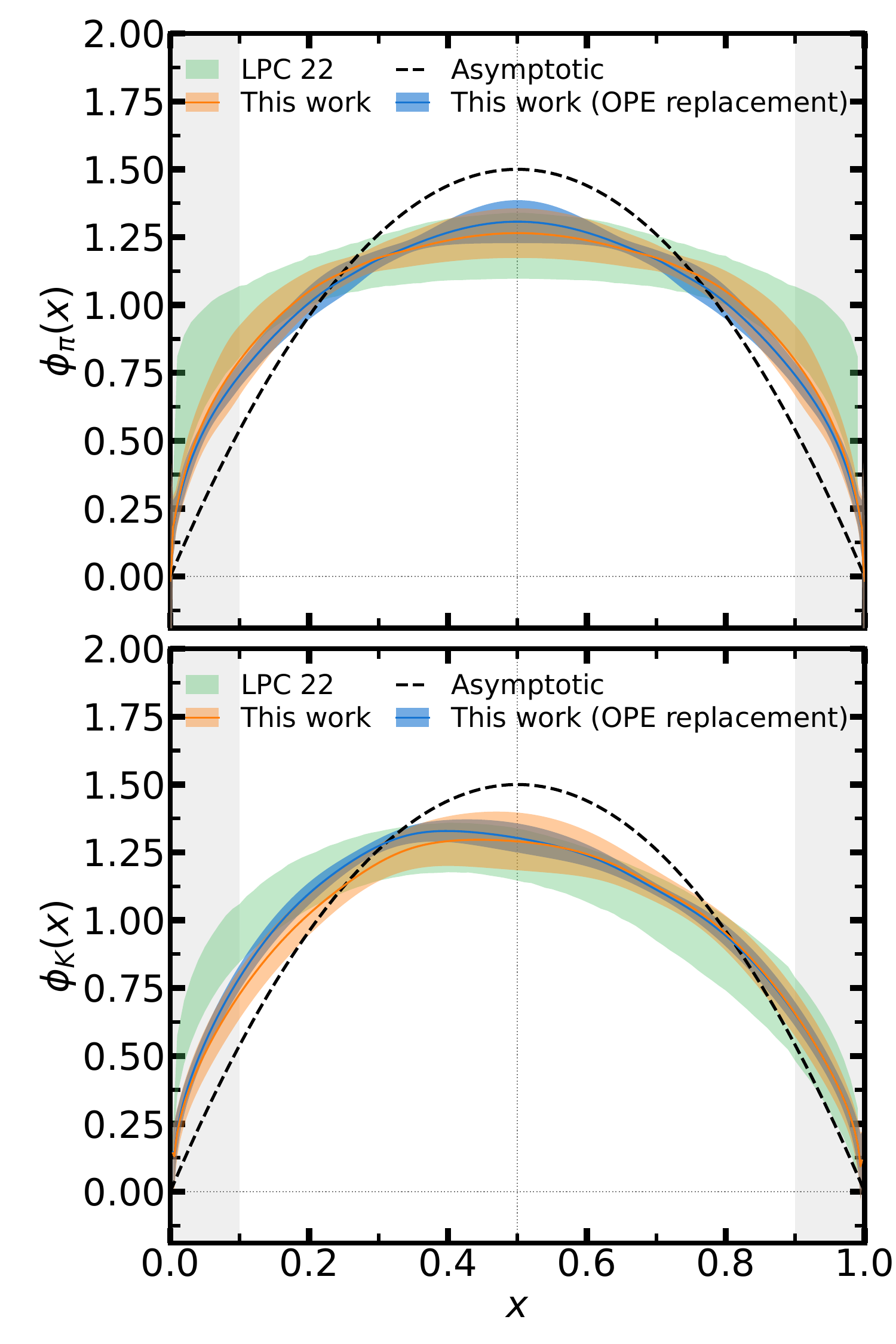}
    \caption{
    Final pion and kaon LCDAs in the
    $\overline{\mathrm{MS}}$ scheme at $\mu=2\,\mathrm{GeV}$, including statistical and systematic uncertainties. The results with $a^{\pi,K}_{1,2}$ replaced by the local operator results (blue) are more precise than those without replacement (orange), and both of them are more precise than the previous LPC 22 result.
    Gray shading marks the estimated endpoint regions $x<0.1$
    and $x>0.9$, where enhanced LaMET power corrections limit
    the reliability of the extraction.}
    \label{fig:lcda_final}
\end{figure}

As shown in Fig.~\ref{fig:lcda_final}, our LCDA predictions are more precise than the previous LPC 22 results, and replacing \(a^{\pi,K}_{1,2}\) with the local-operator results can further reduce the uncertainties.

\begin{table*}[htbp]
    \centering
    \caption{Gegenbauer moments in the $\overline{\mathrm{MS}}$ scheme at
    $\mu=2\,\mathrm{GeV}$, compared with previous determinations.
    The uncertainties quoted for this work are the total uncertainties
    given in the Supplemental Material~\cite{supply}.}
    \small
    \setlength{\tabcolsep}{3pt}
\resizebox{\textwidth}{!}{    \begin{tabular}{@{}ll|ccc|cccccc@{}}
    \hline
    \hline
     & & $a_2^\pi$ & $a_4^\pi$ & $a_6^\pi$ & $a_1^K$ & $a_2^K$ & $a_3^K$ & $a_4^K$ & $a_5^K$ & $a_6^K$ \\
    \hline
    \multirow{2}{*}{Local} & RQCD~\cite{RQCD:2019osh} & $0.116^{+19}_{-20}$ & -- & -- & $-0.053^{+03}_{-03}$ & $0.106^{+15}_{-16}$ & -- & -- & -- & -- \\
    & This work & $ 0.134(20)$ & -- & -- & $-0.052(03)$ & $ 0.113(19)$ & -- & -- & -- & -- \\
    \hline
    \multirow{2}{*}{Nonlocal} & LPC22~\cite{LatticeParton:2022zqc} & $0.258(87)$ & $0.122(55)$ & -- & $-0.108(53)$ & $0.170(46)$ & $-0.043(23)$ & $0.073(22)$ & -- & -- \\
    & This work & $0.161(66)$ & $0.058(29)$ & $0.029(18)$ & $-0.028(26)$ & $0.104(51)$ & $-0.004(09)$ & $0.033(21)$ & $-0.005(03)$ & $0.013(22)$ \\
    \hline
\end{tabular}}
    \label{tab:moments_result}
\end{table*}

Table~\ref{tab:moments_result} compares the RQCD local
moments, our independent local results on MILC ensembles,
and coefficients projected from our final LaMET LCDAs.
The last set summarizes the calculated distributions for
comparisons and phenomenological applications; these
coefficients are derived quantities, not inputs to the
LaMET extraction.
We also encourage the use of the full $x$-dependent LCDAs 
in phenomenological studies to retain shape information 
beyond a finite Gegenbauer truncation. The numerical 
distributions, their uncertainties, and an example of 
direct convolution are provided in the Supplemental Material~\cite{supply}.

\begin{figure}[t]
    \centering
    \includegraphics[width=\columnwidth]{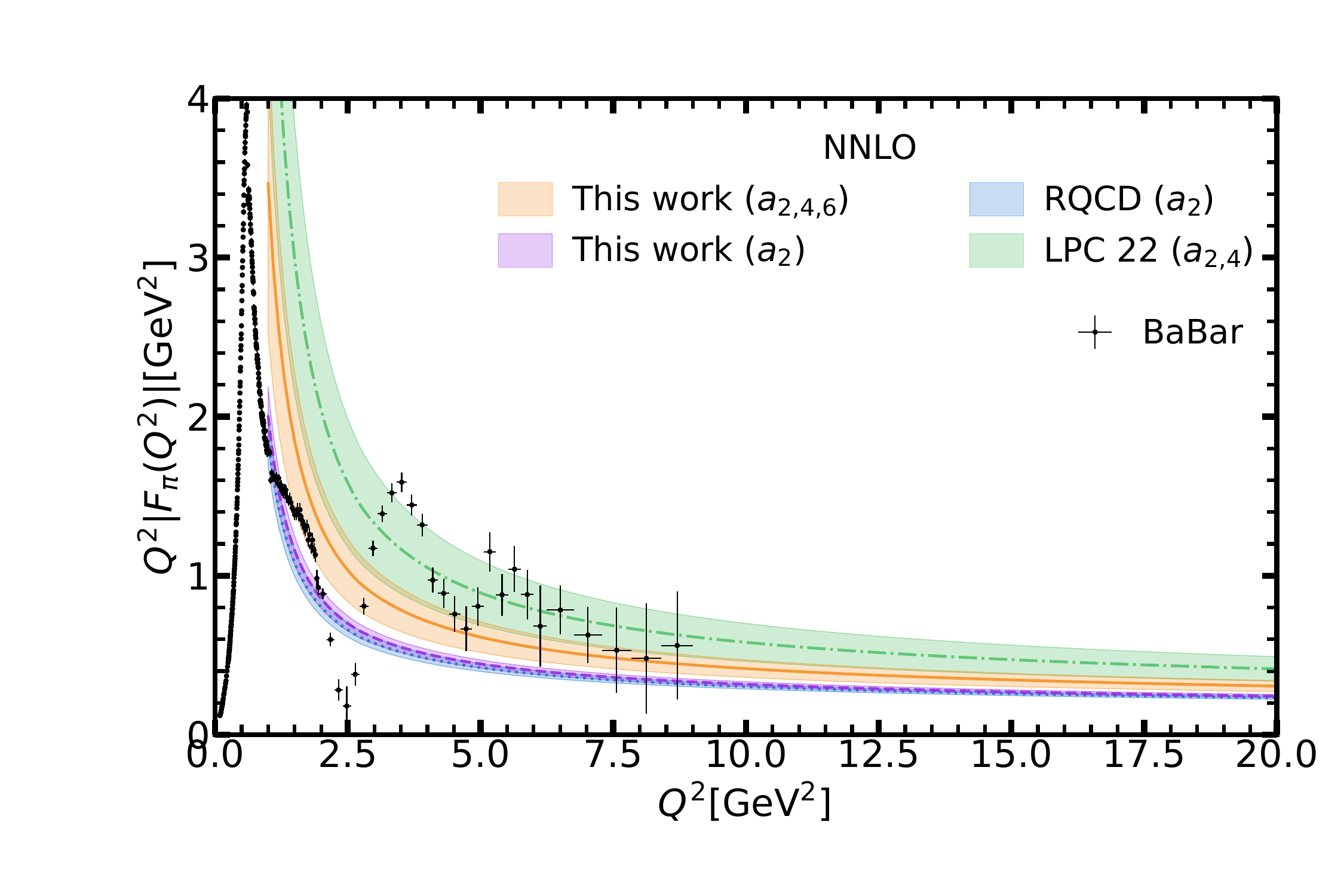}
    \caption{
    Time-like pion electromagnetic form factor at NNLO, shown as $Q^2|F_\pi(Q^2)|$, with $Q^2$ the pion-pair invariant mass squared, compared with BaBar data~\cite{BaBar:2012bdw}. The orange band uses the local OPE value of $a_{2}^\pi$ together with the nonlocal $a_{4,6}^\pi$, while the purple band retains $a_2^\pi$ only. Blue and green bands use the RQCD ($a_2^\pi$) and LPC22 ($a_{2,4}^\pi$)  inputs, respectively. All predictions use the hard-scattering kernels of Ref.~\cite{Chen:2023byr}, including its erratum, with $\mu_R=\mu_F=Q$. The bands propagate the uncertainties of the retained Gegenbauer moments and do not include perturbative scale uncertainties.
    }
    \label{fig:pion_timelike}
\end{figure}

At sufficiently large space-like or time-like momentum
transfer, pion and kaon electromagnetic form factors are
dominated by the leading-twist contribution, given by a
convolution of the meson LCDAs with a perturbative
hard-scattering kernel in collinear
factorization~\cite{Lepage:1980fj,Efremov:1979qk}.
The kernels are now known at
NNLO~\cite{Chen:2023byr,Chen:2024oem,Ji:2024iak}, making these form
factors suitable for testing our lattice LCDAs against data
and assessing the effect of their reduced uncertainties on
exclusive observables.
We use these kernels, including the erratum to the pion
calculation~\cite{Chen:2023byr}, with $\mu_R=\mu_F=Q$ and propagate the
Gegenbauer-moment uncertainties to the form-factor bands.

Fig.~\ref{fig:pion_timelike} shows the time-like pion form
factor. We choose this channel because the BaBar data reach
larger $Q^2$ than the precise space-like measurements in our
comparison~\cite{JeffersonLab:2008jve,BaBar:2012bdw}.
At low $Q^2$, resonances and their interference produce
oscillations that are not described by the leading-twist
calculation. We therefore compare the predictions with
data at the upper end of the measured invariant-mass range.

In this region, our prediction describes the BaBar data better 
than the RQCD-based reconstruction~\cite{RQCD:2019osh} and has 
a smaller LCDA-input uncertainty than LPC22~\cite{LatticeParton:2022zqc}. The results labeled ``This work ($a_{2,4,6}$)'' in this work use our local $a_2^\pi$ and nonlocal $a_4^\pi,a_6^\pi$. This implies that the inclusion of higher Gegenbauer moments leads to a larger 
shift in the central prediction than the change in $a_2^\pi$ from 
the RQCD value to ours, highlighting the importance of determining 
the LCDA shape beyond its lowest moment.
Further results for 
the space-like and time-like form factors of both the pion and kaon 
are presented in the Supplemental Material~\cite{supply}.

To facilitate further phenomenological studies involving
light-meson LCDAs, we also report two additional quantities
characterizing our nonlocal pion LCDA at $\mu=2\,\mathrm{GeV}$: 

1) The inverse moment
$\langle x^{-1}\rangle_\pi=\int_0^1 dx\,\phi_\pi(x,\mu)/x=3.78(40)$ which is evaluated using our extracted moments truncated at
$a_6^\pi$; 

2) The midpoint value
$\phi_\pi(1/2,\mu) = 1.265(91)$
, which is consistent with earlier QCD sum-rule determinations $\phi_\pi(1/2)=1.2\pm0.3$~\cite{Braun:1988qv} with smaller uncertainty. Our lattice result at $2\,\mathrm{GeV}$ is numerically consistent with this low-scale estimate and likewise disfavors a strongly suppressed pion LCDA at equal momentum sharing.

These quantities are relevant, for example, to the
$\gamma^*\gamma\to\pi^0$ transition form
factor~\cite{Braun:2021grd,Gao:2021iqq}, which is sensitive
to the inverse moment, and to light-cone sum rules for
$g_{D^*D\pi}$ and $g_{B^*B\pi}$~\cite{Belyaev:1994zk,Khodjamirian:2020mlb},
whose leading-order twist-two contribution depends on the
midpoint value.

\paragraph{Summary.---}
We have determined the $x$-dependent leading-twist pion and
kaon LCDAs at physical quark masses within LaMET, with
continuum and large-momentum extrapolations.
Source and sink operators selected using LaMET power counting
improve the nonlocal signals and allow a systematic separation of
excited-state and finite-momentum effects.
The low-order moments extracted after ground-state isolation
and large-momentum extrapolation agree with our local-operator
results, supporting the control of these effects.
Combining the improved nonlocal data with Wilson-line
self-renormalization, leading-renormalon resummation,
NNLO matching, and asymptotic long-distance continuation yields our nonlocal LCDAs. With $a_2^\pi$ replaced by its local OPE value,
the pion LCDA total uncertainty is reduced relative to LPC22 by factors of 2-3.
With NNLO hard-scattering kernels, our moment-replaced LCDAs improve the 
description of form-factor data relative to reconstructions 
based on low-order moments and reduce LCDA-input uncertainties 
compared with LPC22 in several channels. The sizable impact of 
higher Gegenbauer moments further highlights the importance 
of determining the momentum-fraction dependence of LCDAs
beyond their lowest moments.

Our pion and kaon LCDAs can reduce nonperturbative
uncertainties in theoretical predictions for hard exclusive
processes, including meson form factors and nonleptonic
heavy-meson decays.
The operator optimization and systematic analysis used here,
combined with simulations at higher meson momenta, could
enable more precise determinations of other light-meson
LCDAs, particularly those of vector mesons.
Extending these methods to higher-twist LCDAs could reduce
uncertainties in power-suppressed contributions, allowing
more complete and precise predictions for exclusive amplitudes.

\begin{acknowledgments}
\paragraph{Acknowledgments.} We thank G. Bali, V. Braun, J. Yu, L.B. Chen, F. Feng and Y.M. Wang for valuable discussions. The calculations were performed using the 
Chroma~\cite{Edwards:2004sx} packages with QUDA~\cite{Clark:2009wm,Babich:2011np,Clark:2016rdz} through HIP programming model~\cite{Bi:2020wpt}. The numerical calculations were carried out on the ORISE Supercomputer, HPC Cluster of ITP-CAS, and Advanced Computing East China Sub-center. This work is supported in part by National Key R\&D Program of China No.2024YFE0109800, NSFC grants No. 12525504, 12293060, 12375069, 12293062, 12435002, 12575084, 12647104 and 12447101, the Strategic Priority Research Program of Chinese Academy of Sciences, Grant No. YSBR-101. J. Hua is supported by Natural  Science Foundation of Guangdong Province under Grant No.2025A151501219 and Guangdong special support plan 2025TQ09A655. 

\end{acknowledgments}

\bibliography{references}

\clearpage
\newcommand{\mom}[4]{%
  \mbox{\(#1[#2]_{\mathrm{tot}}(#3)_{\mathrm{st}}(#4)_{\mathrm{sys}}\)}%
}

\begin{widetext}

\section*{Supplemental materials}

\subsection{From quasi-DA to LCDA}

\subsubsection{Operator selection}

Our operator selection is based on LaMET power counting,
which distinguishes leading-power contributions from
finite-momentum corrections~\cite{Ji:2020ect}.
The leading-twist pion and kaon amplitudes are associated with
axial-vector light-cone operators built from the good quark-field
components~\cite{Burkardt:2002uc,Ji:2003fw}.
For a meson moving along the
$z$ direction, the corresponding equal-time nonlocal sinks are
$\Gamma_{\mathrm{sink}}=\gamma_5\gamma_t$ and $\gamma_5\gamma_z$,
both of which approach the leading-twist LCDA in the large-momentum
limit. The relevant local sources without derivatives are
$\Gamma_{\mathrm{src}}=\gamma_5$, $\gamma_5\gamma_t$, and
$\gamma_5\gamma_z$. We systematically compare all six source--sink
combinations to assess their statistical signals and finite-momentum
effects.

In this counting, the temporal and longitudinal axial sources
contain leading-power light-cone projections, whereas the
pseudoscalar source involves a subleading projection.
For local bilinears, the two axial overlaps scale as $f_M E_M$
and $f_M P_z$, respectively, while the pseudoscalar overlap does
not grow with the boost.
The resulting signal-to-noise improvement, including the behavior
of the variance, was analyzed in Ref.~\cite{Zhang:2025hyo}.
Fig.~\ref{fig:pion_a06m130_pz10_z5_real_two_sinks_side_by_side}
shows that both improve the nonlocal signal-to-noise ratio for
either sink. The gain increases with momentum, reaching a factor
of approximately $5$--$6$ relative to the conventional
$\Gamma_{\mathrm{src}}=\gamma_5$ choice at fixed $t$ in the
large-$t$ region at our largest momentum,
$P_z=2.27\,\mathrm{GeV}$. This improvement gives better access
to the ground-state signal at large source--sink separations.

\begin{figure}
    \centering
    \includegraphics[width=0.96\linewidth]{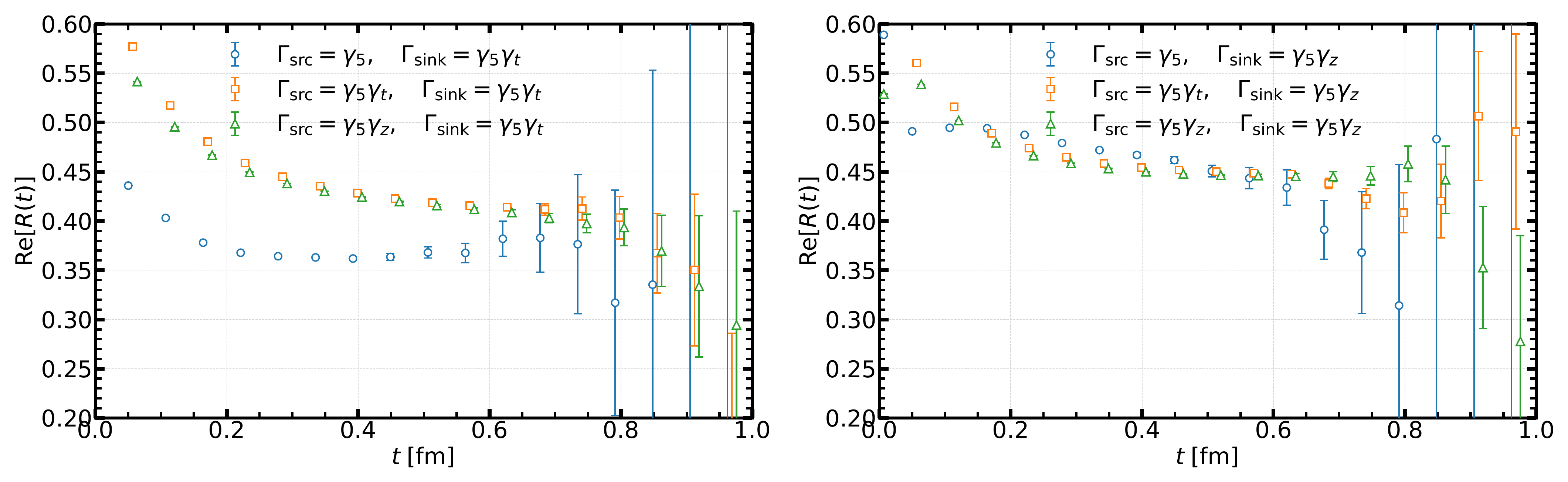}
    \caption{Real part of the pion correlation ratio
    $R_{\pi}(z\simeq0.29\,\mathrm{fm},P_z=2.27\,\mathrm{GeV};t)$
    on the a06m130 ensemble for all six source--sink combinations.
    The left and right panels use
    $\Gamma_{\mathrm{sink}}=\gamma_5\gamma_t$ and $\gamma_5\gamma_z$,
    respectively. Blue circles, orange squares, and green triangles
    denote $\Gamma_{\mathrm{src}}=\gamma_5$, $\gamma_5\gamma_t$,
    and $\gamma_5\gamma_z$, respectively.}
    \label{fig:pion_a06m130_pz10_z5_real_two_sinks_side_by_side}
\end{figure}

To compare the two sinks, we use the kaon first Gegenbauer moment
as a diagnostic of finite-momentum effects.
Fig.~\ref{fig:kaon_a1_a06m130_fixed_t_src_g5gt_two_sinks_pz2_4_6_8_10}
shows $a_{1,K}^{\mathrm{eff}}$ with a common
$\Gamma_{\mathrm{src}}=\gamma_5\gamma_t$ source.
At each $t$ and $P_z$, we match the nonlocal matrix elements in
coordinate space and extract the moment by fitting the matched 
LCDA in coordinate space over $1\leq\lambda=zP_z\leq4$.
The horizontal band is the independent local OPE result.
The longitudinal sink exhibits a substantially stronger $P_z$
dependence, whereas the temporal-sink results cluster more closely
around the OPE band at large $t$.
The stronger momentum dependence requires a larger correction
in the infinite-momentum extrapolation and makes it more sensitive
to the treatment of power corrections.

This difference can be understood from the local OPE, in which
the leading-twist operators are symmetric and
traceless~\cite{RQCD:2019osh}.
For the first moment, the longitudinal sink $\Gamma_{\mathrm{sink}}=\gamma_5\gamma_z$ contains the diagonal
$zz$ component of the one-derivative axial operator, whose trace
must be subtracted to isolate leading twist. The corresponding
symmetric $tz$ component from the temporal sink $\Gamma_{\mathrm{sink}}=\gamma_5\gamma_t$ has no such trace.
The additional higher-twist contributions in the longitudinal
projection are power suppressed at large $P_z$, consistent with
the stronger momentum dependence observed at finite $P_z$.
We therefore choose $\Gamma_{\mathrm{sink}}=\gamma_5\gamma_t$
and combine the results from the $\gamma_5\gamma_t$ and
$\gamma_5\gamma_z$ sources, retaining the signal enhancement
while reducing finite-momentum effects.

\begin{figure}
    \centering
    \includegraphics[width=0.96\linewidth]{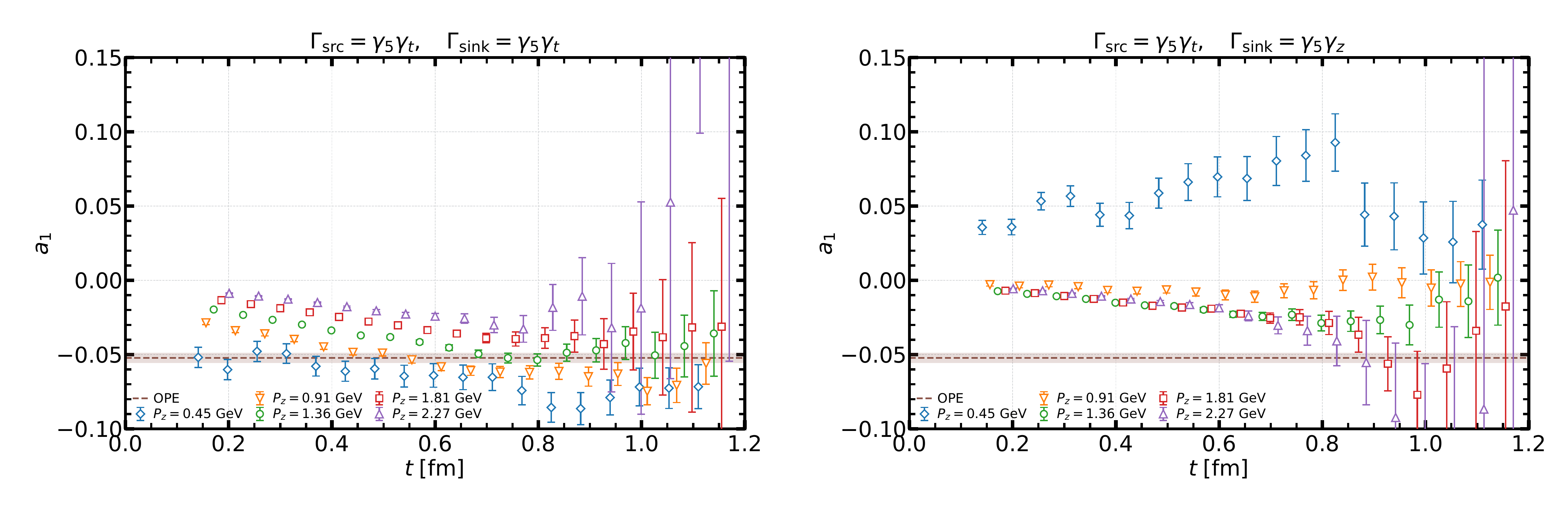}
    \caption{Effective first Gegenbauer moment $a_{1,K}^{\mathrm{eff}}$
    versus source--sink separation $t$ on the a06m130 ensemble,
    obtained after coordinate-space matching with fits over
    $1\leq\lambda\leq4$. Different symbols denote the momenta
    indicated in the legend. Both panels use
    $\Gamma_{\mathrm{src}}=\gamma_5\gamma_t$, with
    $\Gamma_{\mathrm{sink}}=\gamma_5\gamma_t$ on the left and
    $\gamma_5\gamma_z$ on the right. The horizontal band is the
    independent local OPE result extrapolated to the continuum
    limit and the physical pion mass.}
    \label{fig:kaon_a1_a06m130_fixed_t_src_g5gt_two_sinks_pz2_4_6_8_10}
\end{figure}

\subsubsection{Renormalization}

The renormalization constant is calculated in the self-renormalization scheme. The quantity $Z^{\mathrm{self}}(z,a)$ is parameterized as
\begin{align}
    Z^{\mathrm{self}}(z,a) \equiv \exp \Bigg\{ \frac{k z}{a \ln[a \Lambda_{\mathrm{QCD}}]} + m_0 z + f(z)a + \frac{3 C_F}{b_0} \ln \left[ \frac{\ln[1/(a \Lambda_{\mathrm{QCD}})]}{\ln[\mu/\Lambda_{\mathrm{QCD}}]} \right] + \ln \left[ 1 + \frac{d}{\ln(a \Lambda_{\mathrm{QCD}})} \right] \Bigg\}.
\end{align}
In Ref.~\cite{Zhang:2024omt}, the linear divergence can be removed by dividing by the Landau-gauge Wilson line when the gauge-fixing precision is sufficiently high. Therefore, we use the Wilson line to extract the coefficients in $Z^{\mathrm{self}}(z,a)$ by matching to the perturbative result $Z_{\mathrm{MS}}$ at short distance:
\begin{align}
    \ln W(a,z) = {} & \frac{k z}{a \ln(a \Lambda_{\mathrm{QCD}})} + f(z)a + \frac{3 C_F}{b_0} \ln \frac{\ln(1/a \Lambda_{\mathrm{QCD}})}{\ln(\mu/\Lambda_{\mathrm{QCD}})} + \ln\!\left(1 + \frac{d}{\ln(a \Lambda_{\mathrm{QCD}})}\right) \nonumber \\
    & + 
    \begin{cases} 
    m_0 z + \ln Z_{\mathrm{MS}}, & z < z_0, \\[4pt]
    g(z), & z \geq z_0,
    \end{cases}
\end{align}
where we use $z_0=0.18~\mathrm{fm}$, and $W(a,z)$ denotes the Wilson line
\begin{align}
    W(z) = \left \langle \frac{1}{3}\mathrm{Tr} \left[ \prod_x U_{\mu}(x) \right] \right \rangle.
\end{align}
The NLO fixed-order (FO) result for $Z_{\mathrm{MS}}$ is
\begin{align}
    Z_{\mathrm{MS}}^{\text{FO}} =1 + \frac{\alpha_s C_F}{2\pi} \left[ \frac{3}{2}\ln \frac{z^2 \mu^2}{4e^{-2\gamma_E}} \right],
    \label{eq:Zms_nlo}
\end{align}
as given in Ref.~\cite{Zhang:2024omt}. We also apply leading renormalon resummation (LRR) following Ref.~\cite{Holligan:2023rex}:
\begin{align}
    Z_{\mathrm{MS}}^{\mathrm{LRR}} = 1+ C_{00}^{\mathrm{tp}}\big|_{\mathrm{PV}} + C_{00}^{(1)} - C_{00}^{\mathrm{tp},(1)}.
\end{align}
Since $C_{00}^{\mathrm{tp}}|_{\mathrm{PV}}$ and $C_{00}^{\mathrm{tp},(1)}$ only involve the Wilson-line self-energy diagram, they do not depend on the choice of physical observable and are the same as those used in Ref.~\cite{Holligan:2023rex}:
\begin{align}
    C_{00}^{\mathrm{tp}}\big|_{\mathrm{PV}} &= \int_{0,\mathrm{PV}}^{\infty} du \, e^{-4\pi u/\alpha(\mu)\beta_0} \frac{2C_F}{\beta_0} \left[ \frac{\Gamma(1-u)e^{\frac{5}{3}u}(z^2\mu^2/4)^u}{(1-2u)\Gamma(1+u)} - 1 \right] \frac{1}{u}, \\
    C_{00}^{\mathrm{tp},(1)} &= \frac{\alpha_s C_F}{2\pi} \left( \ln \frac{z^2 \mu^2}{4e^{-2\gamma_E}} + \frac{11}{3} \right).
\end{align}
The quantity $C_{00}^{(1)}$ depends on the physical observable and should be replaced by the NLO fixed-order result for that observable, e.g.,
\begin{align}
    C_{00}^{(1)} = \frac{\alpha_s C_F}{2\pi} \left[ \frac{3}{2}\ln \frac{z^2 \mu^2}{4e^{-2\gamma_E}} \right].
\end{align}
Fig.~\ref{fig:self_renormalization} shows the fit of the self-renormalization constant extracted from the Wilson line by matching to the perturbative results at short distances. 

\begin{figure}
    \centering
    \includegraphics[width=0.48\linewidth]{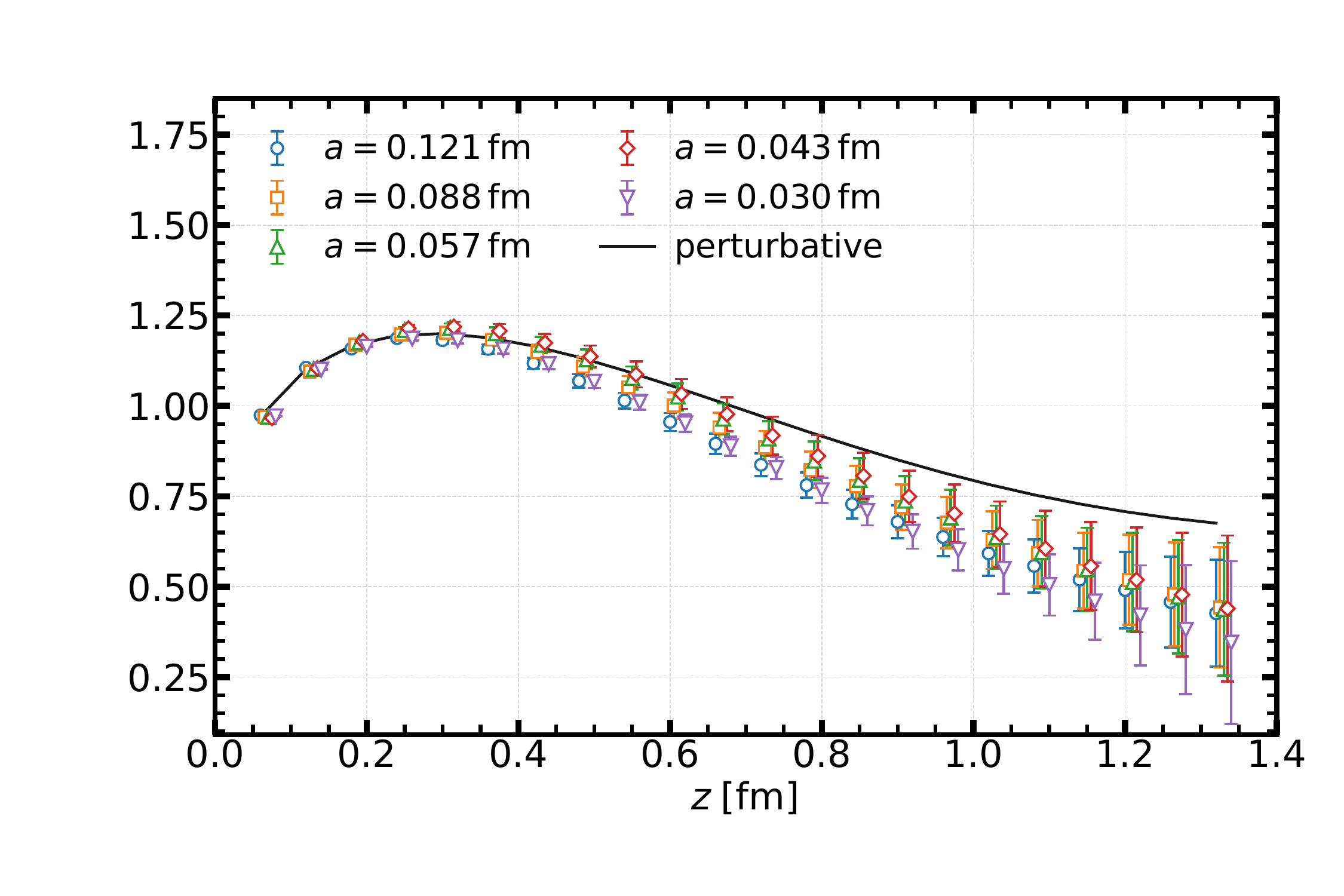}
    \caption{Extract the self-renormalization constant from the Wilson line by matching to the LRR perturbative results at short range.}
    \label{fig:self_renormalization}
\end{figure}

\subsubsection{Large $\lambda$ Extrapolation}

On the lattice, only finite $z$ quasi distribution can be obtained. To perform the Fourier transformation, we need large-$\lambda$ data for the quasi-DA. Therefore, we need the large-$\lambda$ extrapolation. Following recent Ref.~\cite{Ji:2026vir}, the asymptotic long-distance expansion of quasi-DA is
\begin{align}
    \widetilde h_M^{\overline{\mathrm{MS}}}(z,P_z)
    \underset{|z|\to\infty}{\sim}
    e^{-\Lambda_M|z|}
    \left[
    A_M(z,P_z)+\frac{B_M(z,P_z)}{|z|}+\cdots
    \right],
    \label{eq:z_extrapolation}
\end{align}
where
\begin{align}
    & A_M(z,P_z) = A_{1,M} e^{i\phi_{1,M} \text{sign}(z)} e^{-\frac{i z P^z}{2}} + A_{2,M} e^{i\phi_{2,M} \text{sign}(z) }e^{\frac{i z P^z}{2}}, \\
    & B_M(z,P_z) =  B_{1,M} e^{i\phi_{1,M}' \text{sign}(z)} e^{-\frac{i z P^z}{2}} + B_{2,M} e^{i\phi_{2,M}' \text{sign}(z) }e^{\frac{i z P^z}{2}}.
\end{align}
For $K$ meson, the coefficients in $A_{K}(z,P_z)$ and $B_{K}(z,P_z)$ are independent. While, for $\pi$ meson, due to isospin symmetry, the coefficients have additional constraints as: $A_{1,\pi}=A_{2,\pi}$, $B_{1,\pi}=B_{2,\pi}$, and $\phi_{1,\pi}=-\phi_{2,\pi}$, $\phi_{1,\pi}'=-\phi_{2,\pi}'$. Fig.~\ref{fig:z_extrapolation} shows the results of the leading-asymptotic (LA) and next-to-leading-asymptotic (NLA) extrapolations, which correspond to Eq.~(\ref{eq:z_extrapolation}) truncated at $A_M(z,P_z)$ and $B_M(z,P_z)$, for $\pi$ and $K$. The LA and NLA extrapolation results for the real parts shown are almost consistent within statistical uncertainty. We take the LA extrapolation results as the final results and estimate the systematic uncertainty from the difference between the NLA and LA extrapolations. We also consider the fit-range dependence in the systematic uncertainty. Fig.~\ref{fig:z_extrapolation_fit_range} shows the LA extrapolations using the fit ranges $\lambda>5.5$ and $\lambda>6.5$. The results are consistent within statistical uncertainty for the different fit ranges. For the final results, we typically use the fit range $\lambda>5.5$ and estimate the systematic uncertainty from the fit range $\lambda>6.5$.

\begin{figure}
    \centering
    \includegraphics[width=0.48\linewidth]{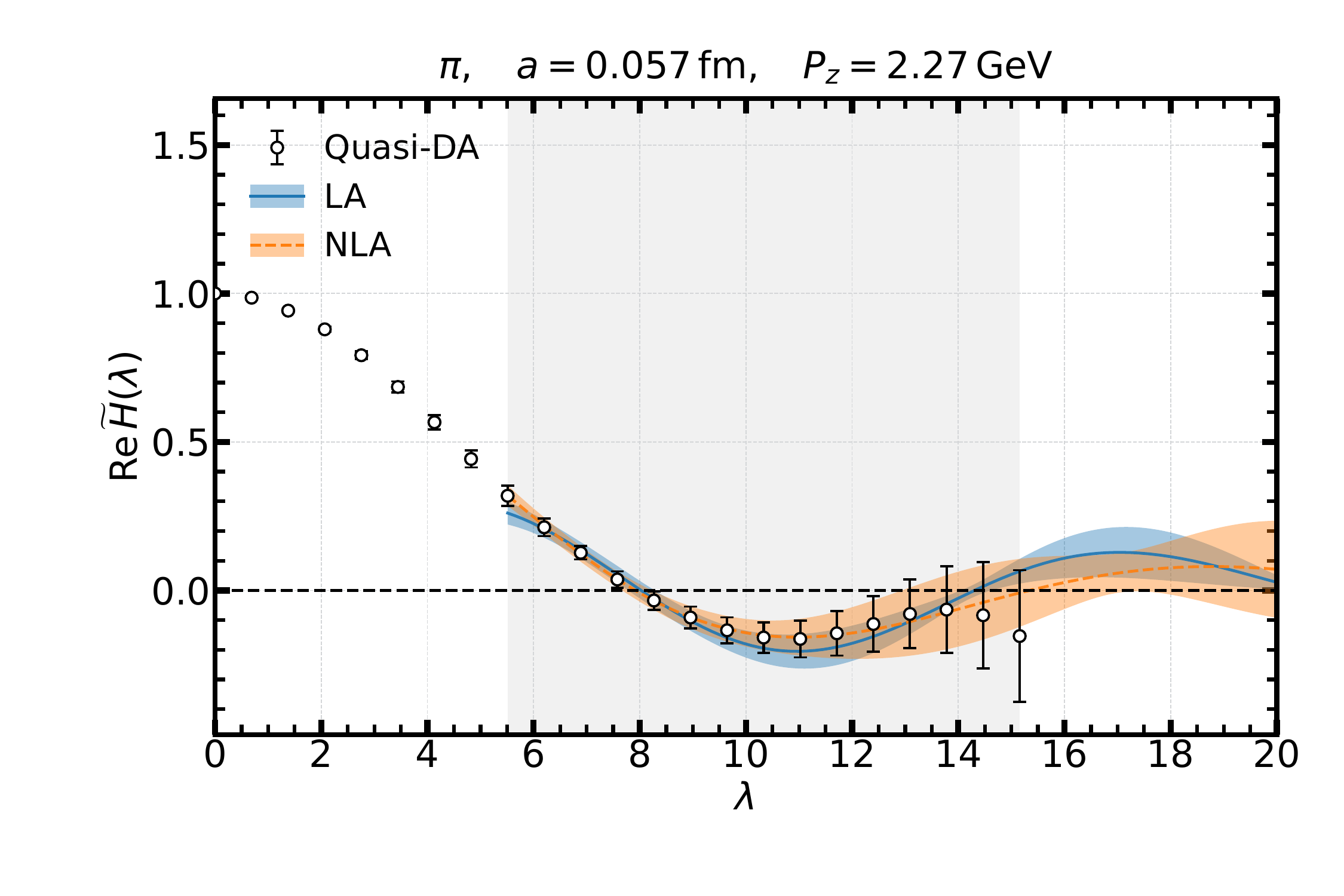}
    \includegraphics[width=0.48\linewidth]{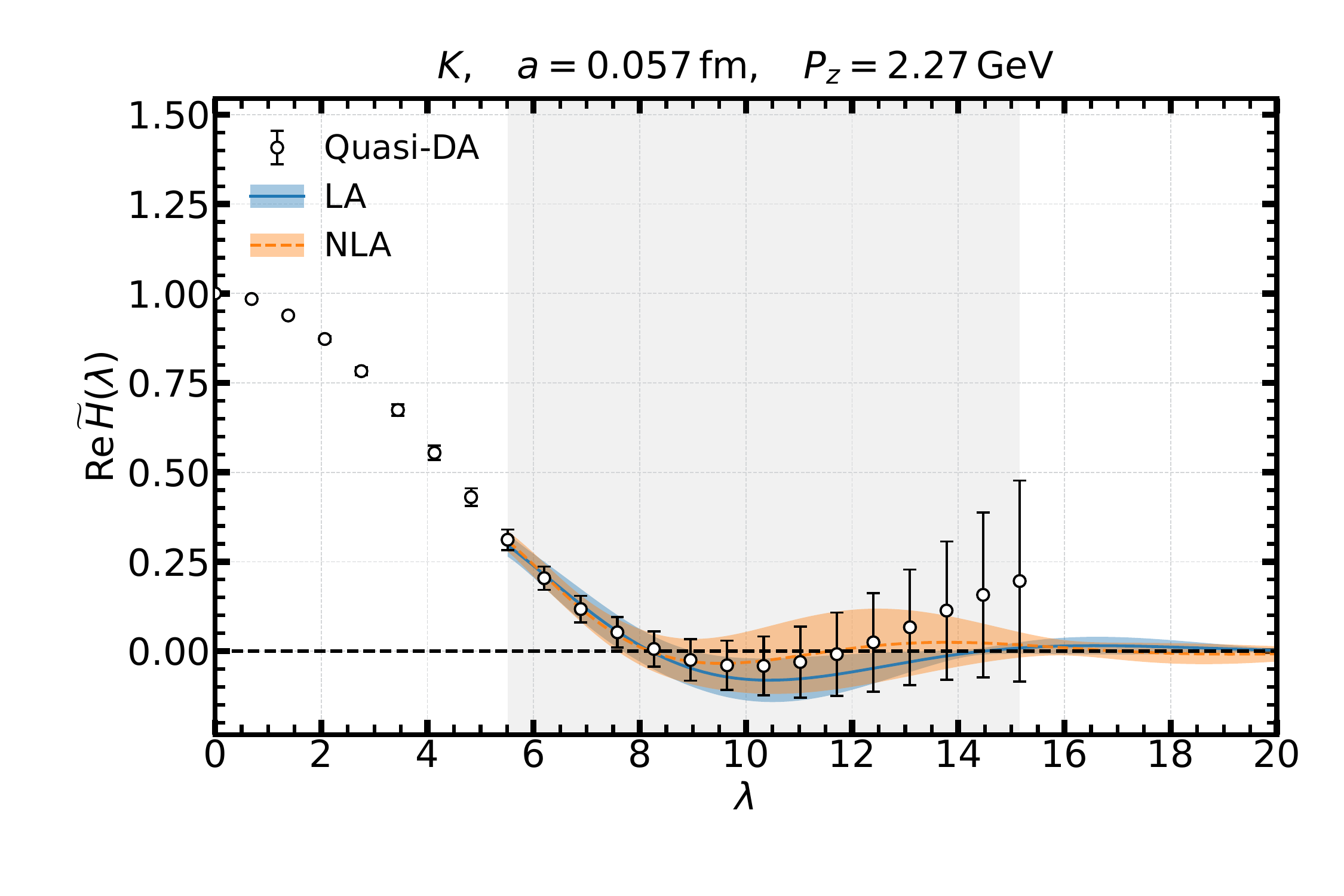}
    \caption{LA and NLA extrapolation for real part of quasi-DA. The left panel is for $\pi$ and the right panel is for $K$. }
    \label{fig:z_extrapolation}
\end{figure}

\begin{figure}
    \centering
    \includegraphics[width=0.48\linewidth]{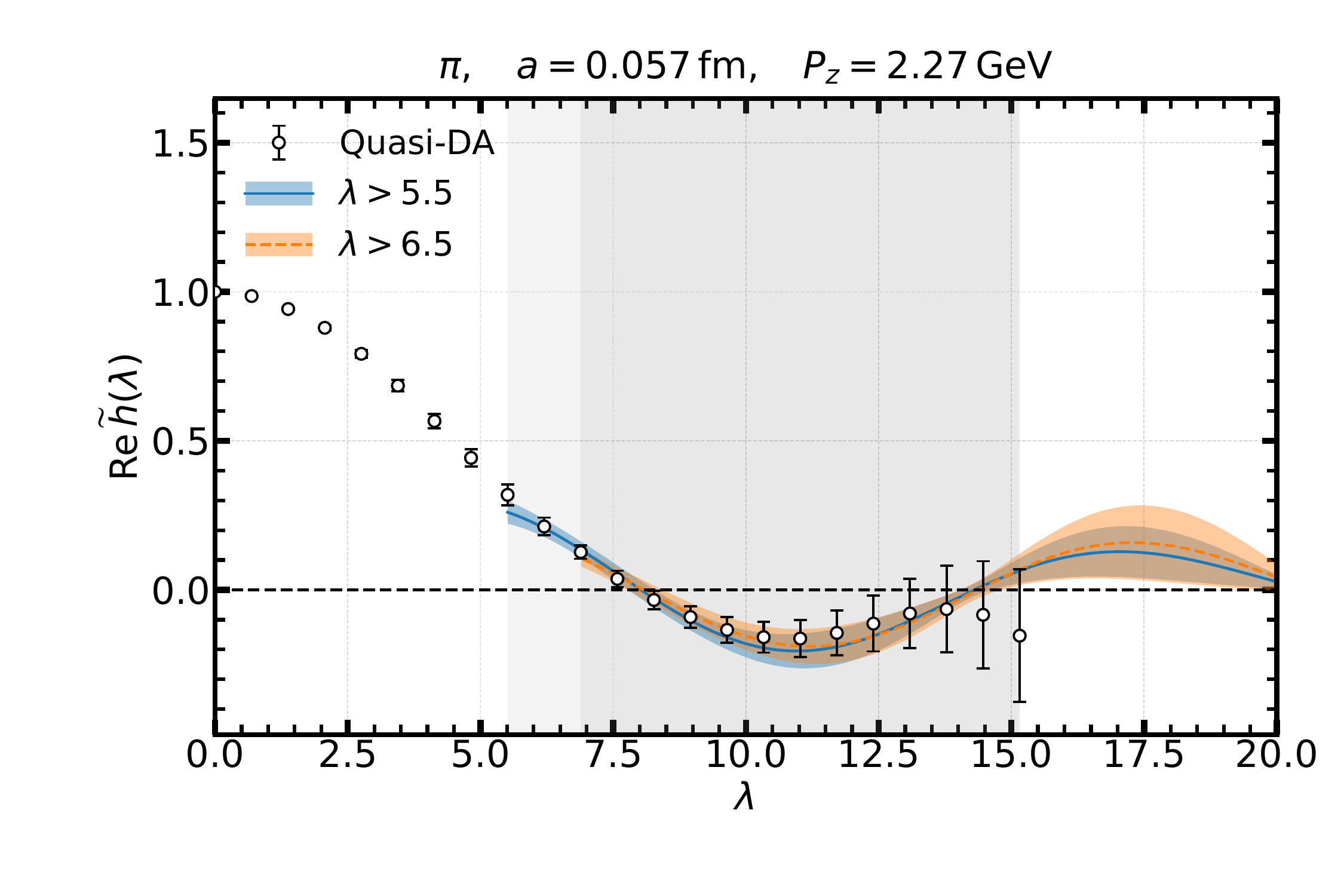}
    \includegraphics[width=0.48\linewidth]{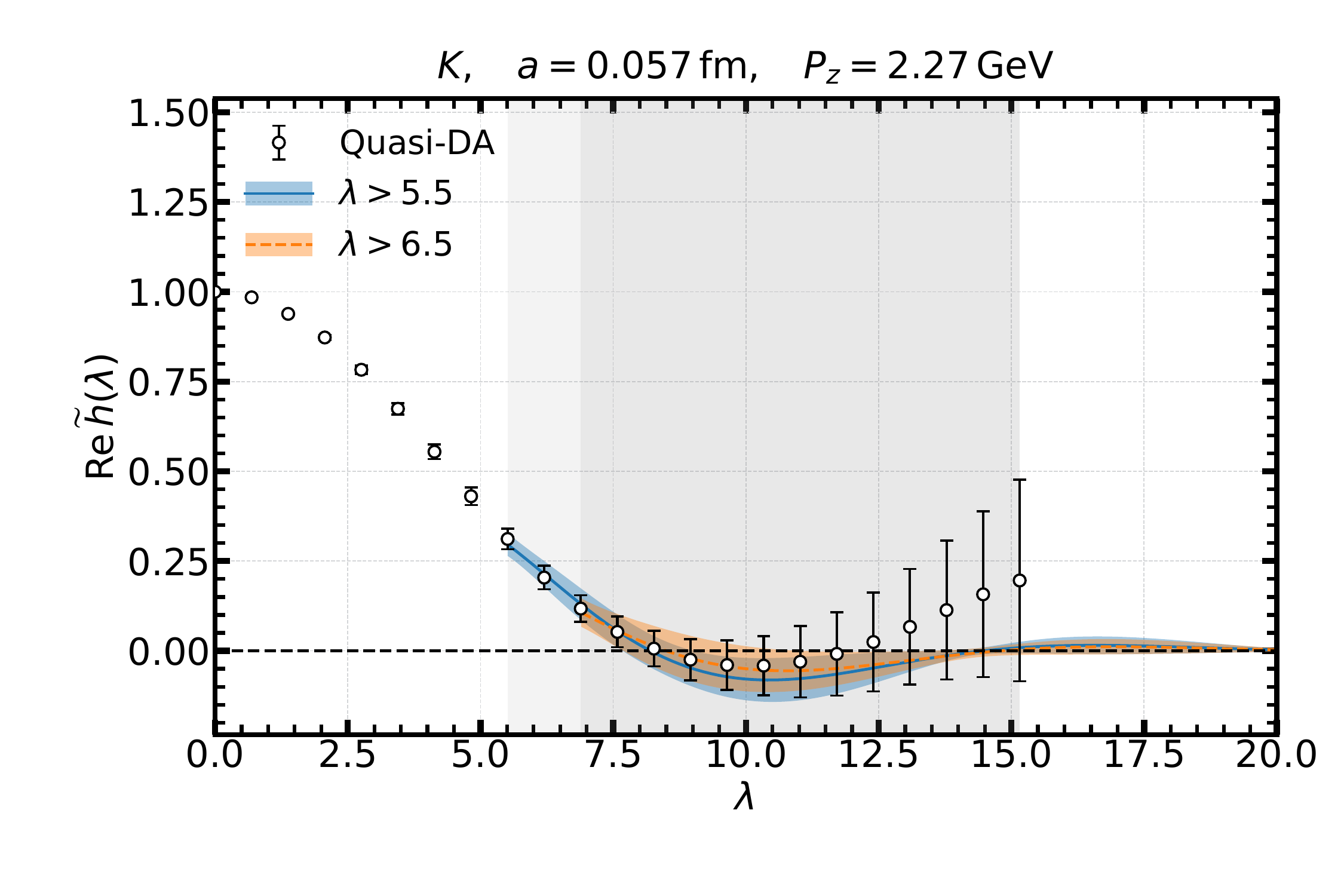}
    \caption{LA extrapolation with different fit ranges for the real part of the quasi-DA. The left panel corresponds to $\pi$ and the right panel to $K$.}
    \label{fig:z_extrapolation_fit_range}
\end{figure}

\subsubsection{Matching with LRR}

By removing the linear divergence, we obtain the renormalized results in $\MSbar$ scheme
\begin{align}
    \widetilde h_M^{\overline{\mathrm{MS}}}(z,P_z) = \widetilde h_M^{B}(z,P_z)/Z^{\mathrm{self}}(z,a),
\end{align}
and we further divide by the perturbative result to remove the logarithmic ultraviolet divergence and convert to the ratio scheme:
\begin{align}
    \widetilde h_M^{R}(z,P_z) = \widetilde h_M^{\overline{\mathrm{MS}}}(z,P_z)/\widetilde h_M^{\overline{\mathrm{MS}}, \text{pert}}(z,P_z=0) = Z_h^{-1}\widetilde h_M^{B}(z,P_z),
\end{align}
where $Z_h = Z^{\mathrm{self}}(z,a)\, \widetilde h_M^{\overline{\mathrm{MS}}, \text{pert}}(z,P_z=0)$ denotes the full renormalization factor, including both the linear and logarithmic ultraviolet subtractions. The left panel in Fig.~\ref{fig:quasi_da_renormalization_and_NNLOvsNLO} displays a comparison of the quasi-DA using self-renormalization with the fixed-order $Z_{\mathrm{MS}}^{\mathrm{FO}}$ and the leading-renormalon-resummation $Z_{\mathrm{MS}}^{\mathrm{LRR}}$ at lattice spacing $a=0.057 ~\mathrm{fm}$ and $P_z=2.27 ~\mathrm{GeV}$. The $\widetilde h_M^{\overline{\mathrm{MS}}}$ results differ because of the different behaviors of $Z_{\mathrm{MS}}^{\mathrm{FO}}$ and $Z_{\mathrm{MS}}^{\mathrm{LRR}}$. However, after dividing by the perturbative results to convert to the ratio scheme, these two schemes give very close results. In the final results, we choose the central value obtained with $Z_{\mathrm{MS}}^{\mathrm{LRR}}$ and estimate the systematic uncertainty using $Z_{\mathrm{MS}}^{\mathrm{FO}}$. 

In the ratio scheme, the linear divergence cancels in the ratio, so no LRR modification is required for the matching kernel in the ratio scheme. The matching in momentum space can be expressed as
\begin{equation}
\widetilde\phi_M^R(x,P_z)
 = \int_0^1 dy\,C\!\left(x,y,\frac{\mu}{P_z}\right)\phi_M(y,\mu)
 + \mathcal{O}\!\left(\frac{\Lambda_{\rm QCD}^2}{(xP_z)^2},
                       \frac{\Lambda_{\rm QCD}^2}{[(1-x)P_z]^2}\right).
\label{eq:sm_momentum_matching}
\end{equation}
The NLO matching kernel is given below for $0<y<1$. We set $\bar x=1-x$, $\bar y=1-y$ and $d=y-x$.
\begin{equation}
\begin{aligned}
 C^{\rm NLO}\!\left(x,y,\frac{\mu}{P_z}\right)
 &=\delta(x-y)+\frac{\alpha_s(\mu)C_F}{2\pi}\,[H(x,y)]_{+},\\
 H(x,y)\big|_{x<y}
 &=\frac{3}{2d}+\frac{(1-d)\bar x}{d\bar y}\ln\frac{d}{\bar x}
   +\frac{x}{dy}
     \begin{cases}
       (1+d)\ln\!\dfrac{d}{-x}, & x<0,\\[3pt]
       (1+d)\ln\!\dfrac{4xdP_z^2}{\mu^2}-(1-d), & 0<x<y .
     \end{cases}
\end{aligned}
\label{eq:sm_momentum_nlo}
\end{equation}
For $x>y$ we use $H(x,y)=H(\bar x,\bar y)$. The plus prescription acts on $x$ at fixed $y$, so its action on a test function $g(x)$ is $\int_{-\infty}^{\infty}dx\,H(x,y)[g(x)-g(y)]$.
For the NNLO result we use the two-loop momentum-space coefficient in the ratio scheme~\cite{Ji:2025mvk} and apply the perturbative inverse kernel as in Eq.~\eqref{eq:fourier_lcda}. The right panel in Fig.~\ref{fig:quasi_da_renormalization_and_NNLOvsNLO} displays a comparison of the momentum-space distributions using LO (quasi-DA), NLO, and NNLO matching at lattice spacing $a=0.057 ~\mathrm{fm}$ and $P_z=2.27 ~\mathrm{GeV}$. The difference between the NNLO and NLO results is small in the central region and more pronounced near $x=0$ and $x=1$. In the final results, we choose the  central value obtained with the momentum-space NNLO kernel and estimate the systematic uncertainty using the corresponding NLO kernel.

\begin{figure}
    \centering
    \includegraphics[width=0.48\linewidth]{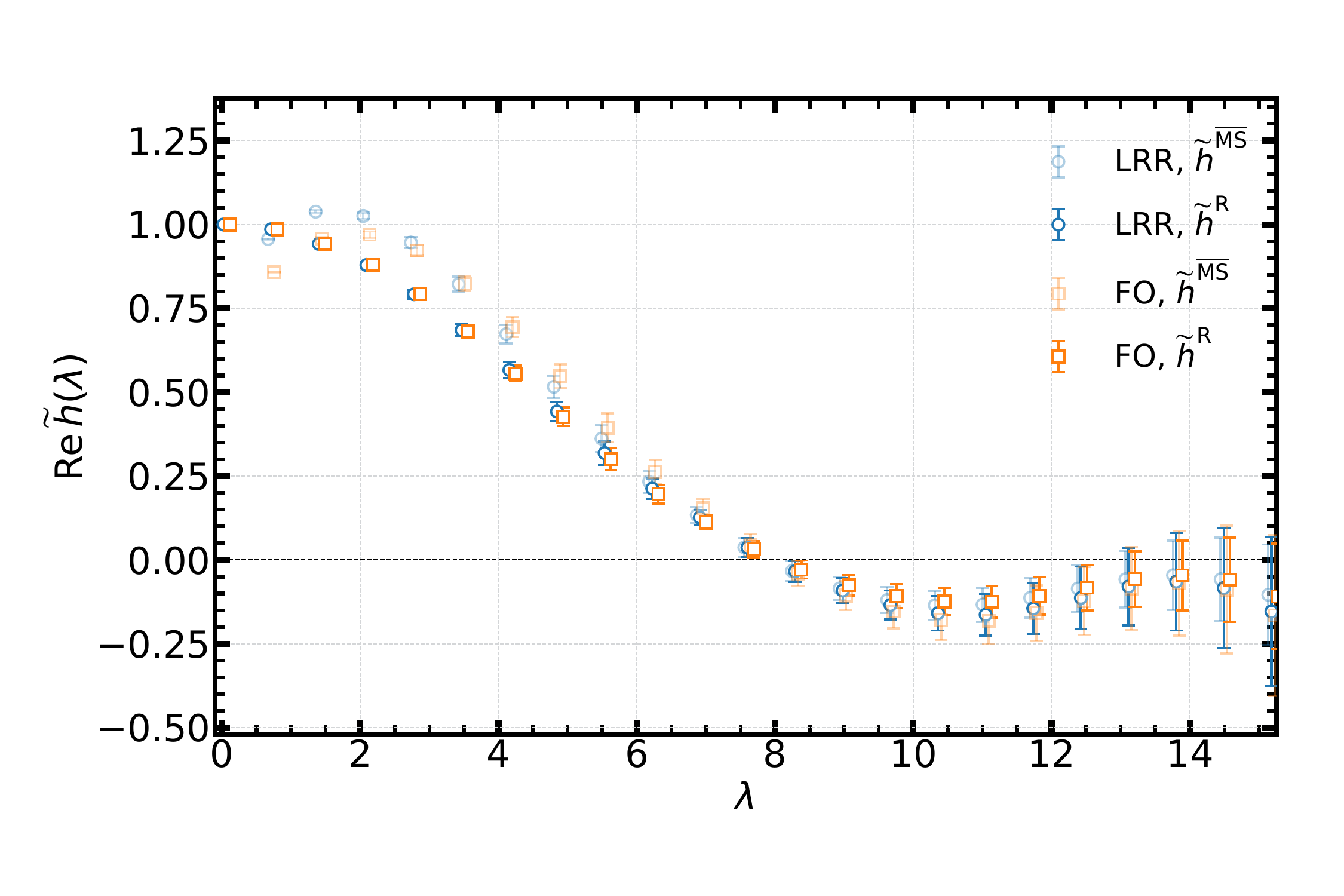}
    \includegraphics[width=0.32\linewidth]{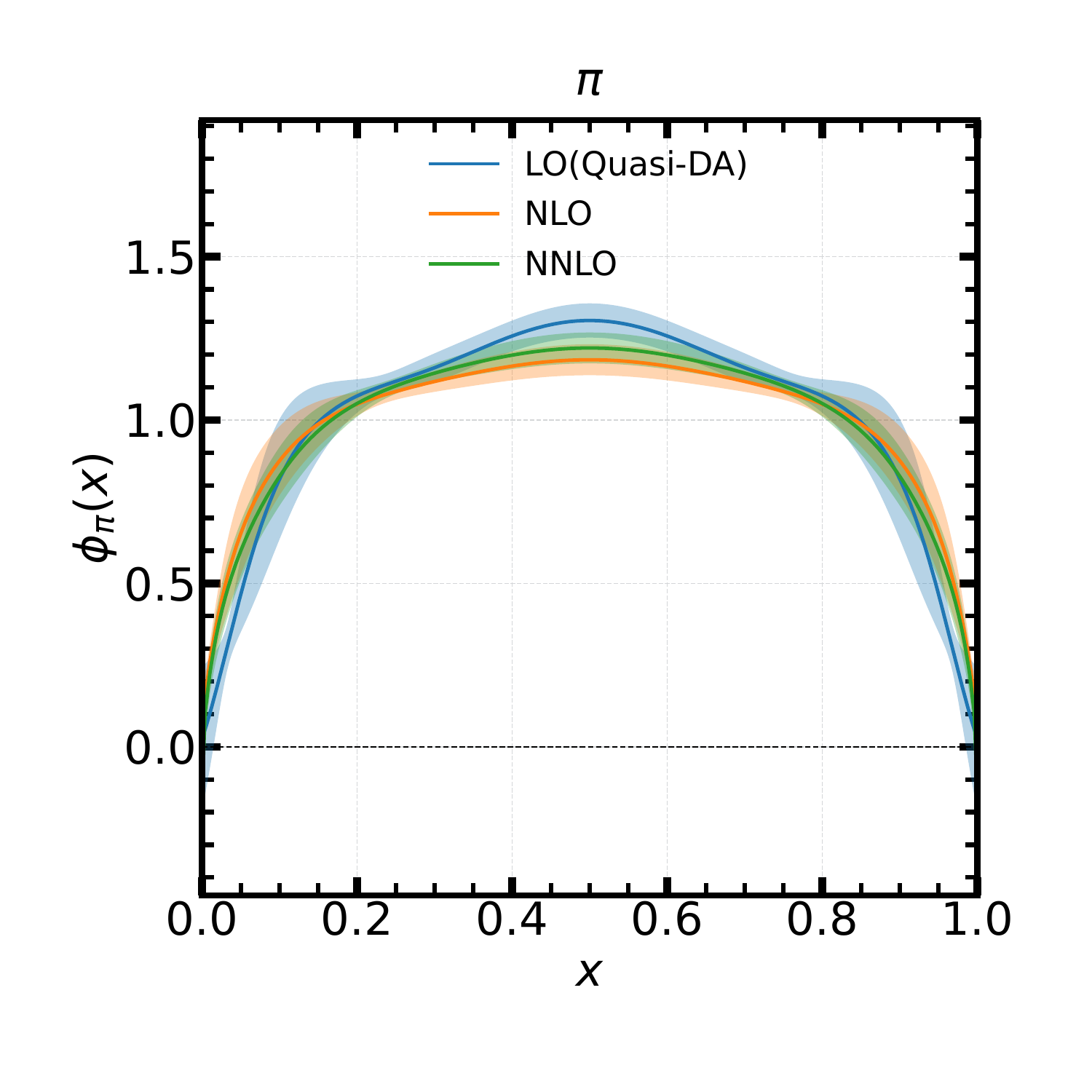}
    \caption{Comparison of renormalization and matching for pion quasi-DA. The left panel shows the real part of quasi-DA using fixed-order (FO) and leading-renormalon-resummation (LRR) self-renormalization at $a=0.057~\mathrm{fm}$ and $P_z=2.27~\mathrm{GeV}$; the lighter results are in the $\overline{\mathrm{MS}}$ scheme, and the darker ones are obtained by dividing by the perturbative results to convert to the ratio scheme. The right panel shows a comparison of the  momentum-space distributions using LO (quasi-DA), NLO, and NNLO matching at $a=0.057~\mathrm{fm}$ and $P_z=2.27~\mathrm{GeV}$.}
    \label{fig:quasi_da_renormalization_and_NNLOvsNLO}
\end{figure}

\subsubsection{Continuum and infinite-momentum extrapolation}

To obtain the physical results, we need to perform the continuum and infinite-momentum extrapolations. For each set of corresponding lattice momenta, $P_z$ denotes the average over ensembles. Then, we take the continuum limit at each $x$ for the momentum-space LCDA using an $a^2$ extrapolation at fixed $P_z$:
\begin{equation}
\phi_M(x,a,P_z)=\phi_M(x,P_z)+c_{a^2,M}(x,P_z)\,a^2.
\end{equation}
Fig.~\ref{fig:a_extrapolation} shows the continuum extrapolation at the largest boost ($P_z=2.27~\mathrm{GeV}$ on the finest lattice), where significant lattice-spacing dependence is observed. We estimate the systematic uncertainty as the difference between the continuum limit results and those at the smallest lattice spacing, $a=0.057~\mathrm{fm}$.

After the continuum extrapolation, we perform the infinite-momentum extrapolation at each $x$:
\begin{equation}
\phi_M(x,P_z)=\phi_M(x,\mu)+\frac{c_{P_z,M}(x)}{P_z^2}.
\end{equation}
Fig.~\ref{fig:pz_extrapolation} shows the infinite-momentum extrapolation in the continuum limit, where the $P_z$ dependence is mild in the central $x$ region. We estimate the systematic uncertainty as the difference between the results at infinite momentum and those at the largest momentum, $P_z=2.27~\mathrm{GeV}$. 

\begin{figure}
    \centering
    \includegraphics[width=0.38\linewidth]{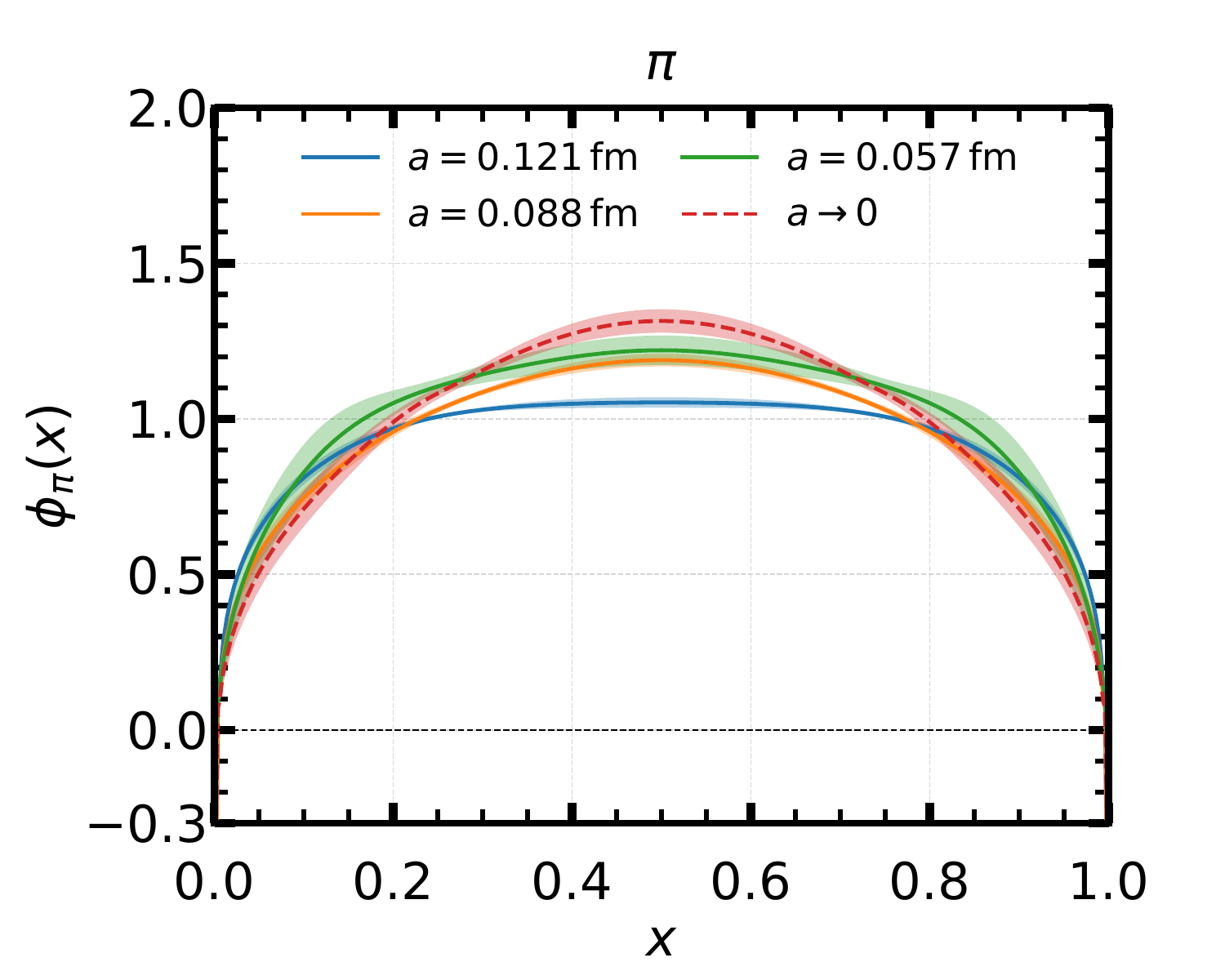}
    \includegraphics[width=0.38\linewidth]{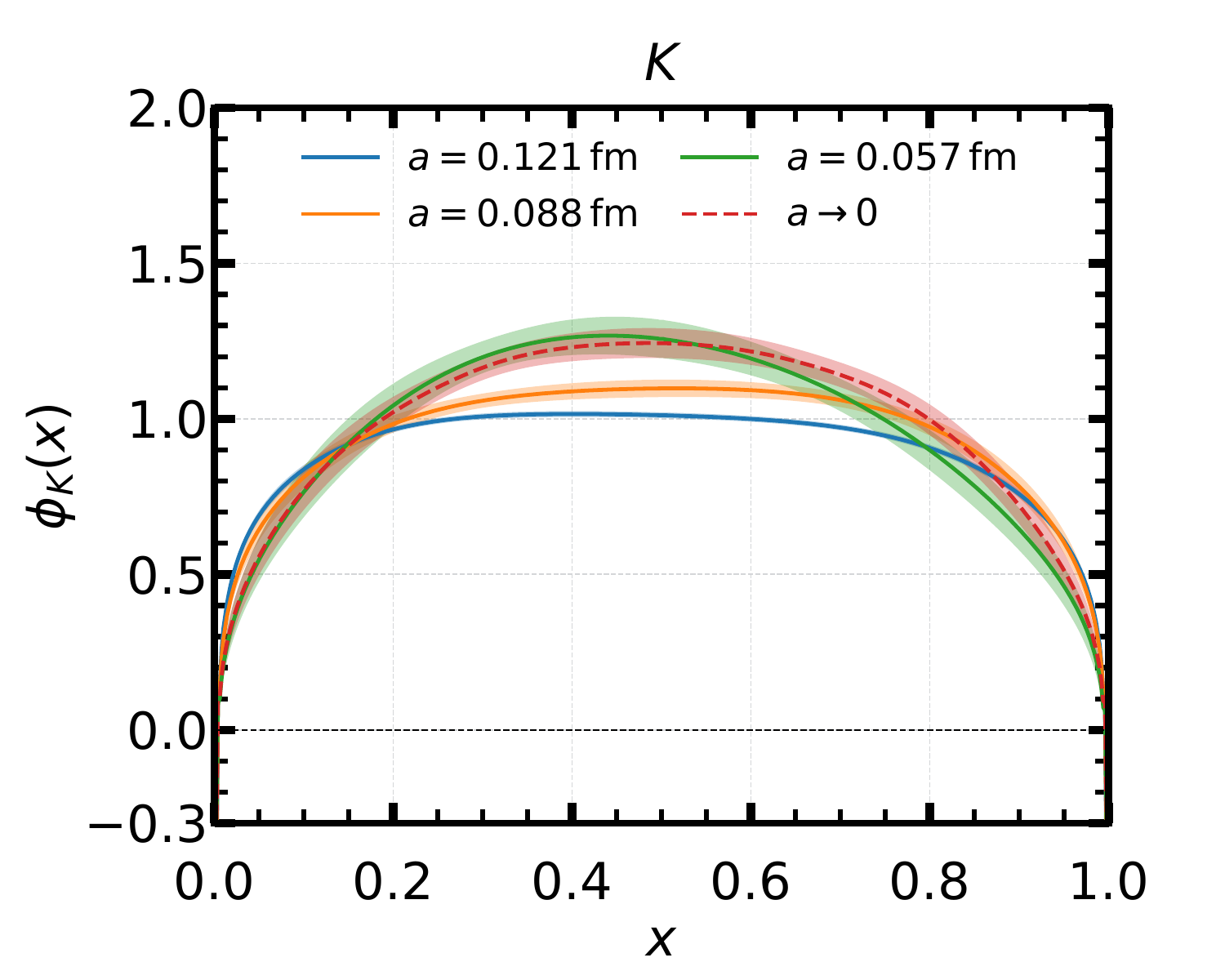}
    \caption{Continuum extrapolation of the momentum-space LCDA at the largest boost ($P_z=2.27~\mathrm{GeV}$ on the finest lattice). The left panel corresponds to  $\pi$ and the right panel to $K$. The bands show statistical uncertainties.}
    \label{fig:a_extrapolation}
\end{figure}

\begin{figure}
    \centering
    \includegraphics[width=0.38\linewidth]{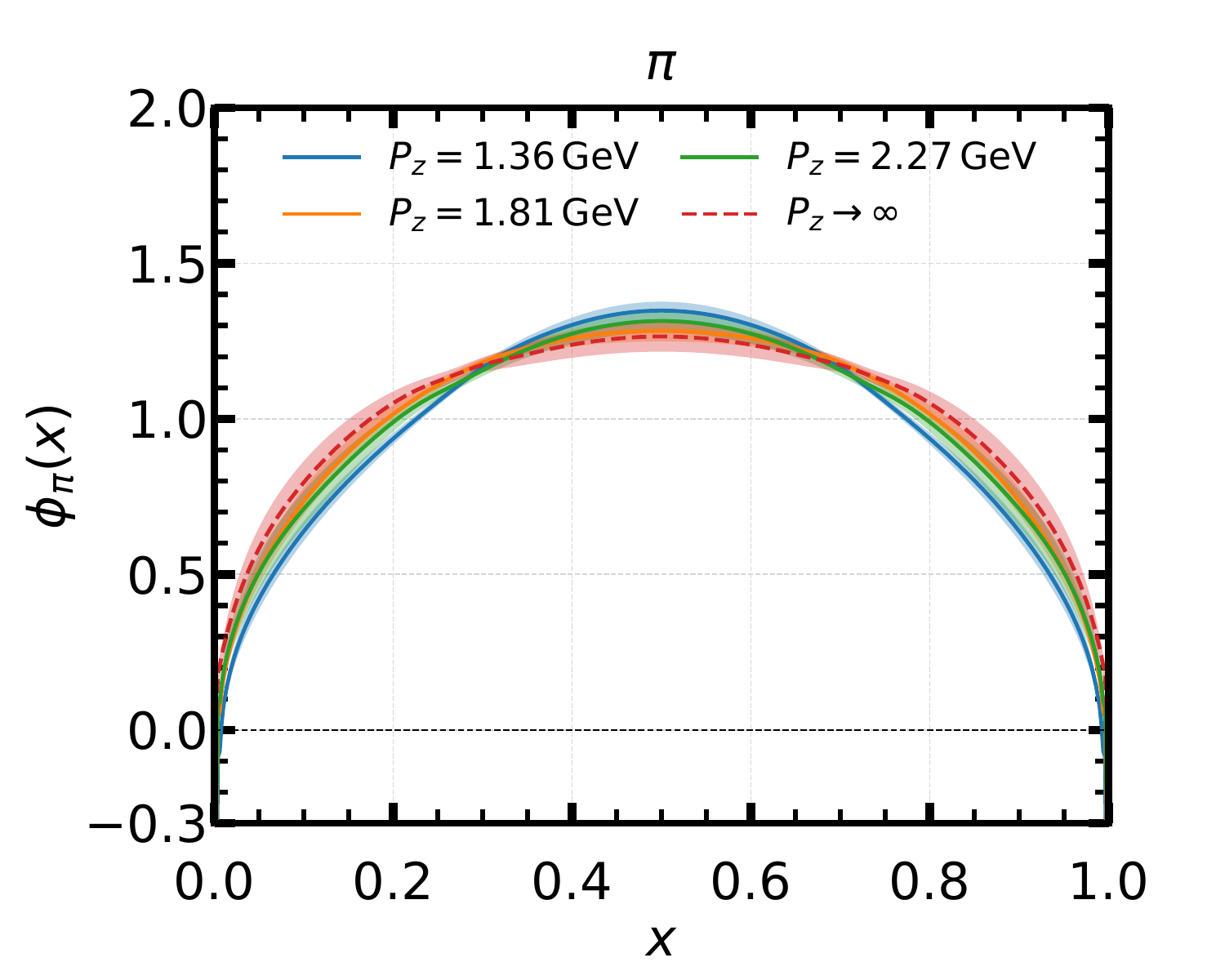}
    \includegraphics[width=0.38\linewidth]{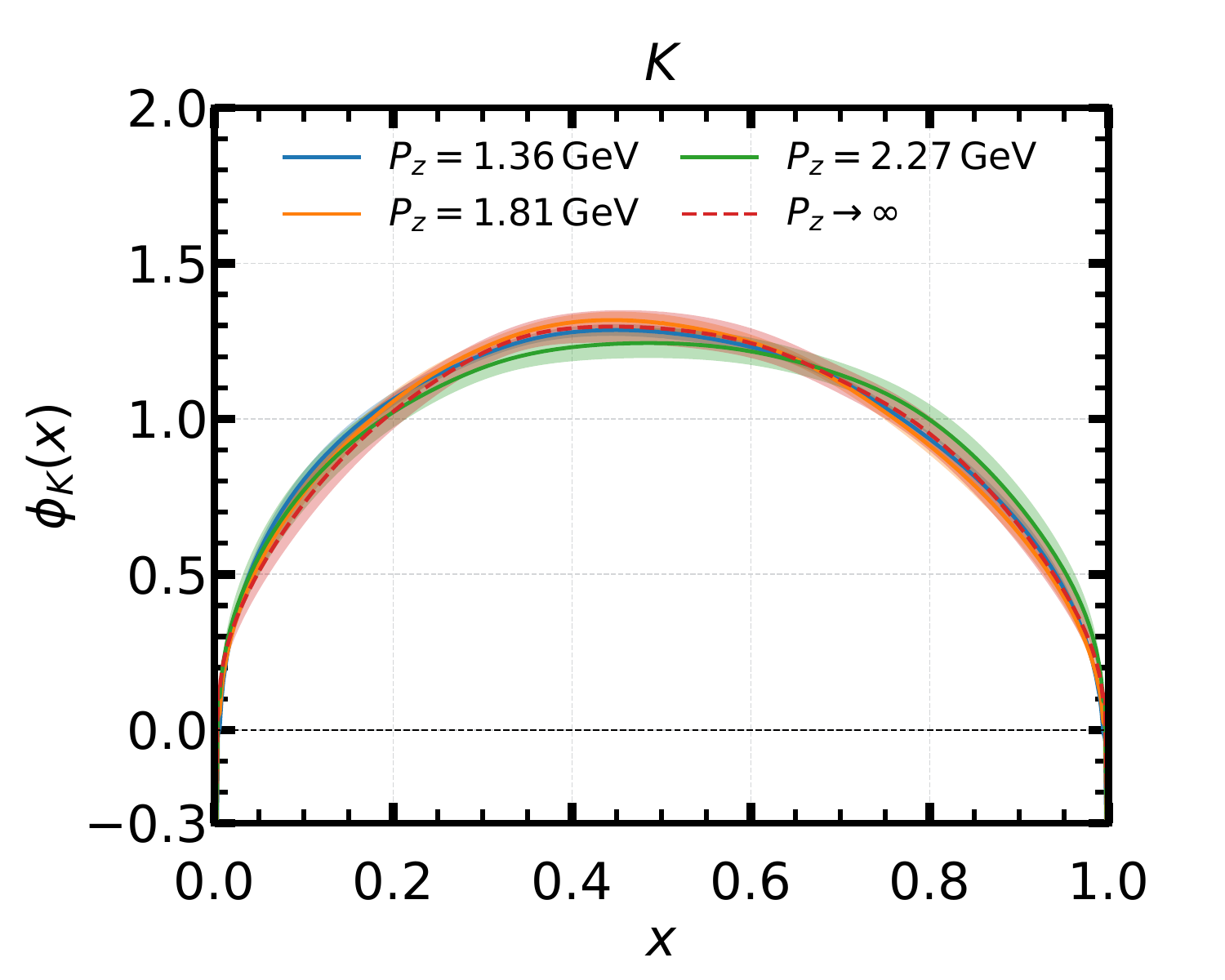}
    \caption{Infinite-momentum extrapolation of the  momentum-space LCDA in the continuum limit. The left panel corresponds to $\pi$ and the right panel to $K$. The finite momenta in the legends are those on a06m130. The bands show statistical uncertainties.}
    \label{fig:pz_extrapolation}
\end{figure}

\subsubsection{Momentum-space matching vs. Coordinate-space matching}

Coordinate- and momentum-space matching describe the same leading-twist
LCDA, with perturbative kernels related by a Fourier
transform~\cite{Ji:2025mvk}.
The associated power expansions are organized differently.
In coordinate space, the short-distance expansion has a higher-twist
remainder of $\mathcal{O}(z^2\Lambda_{\mathrm{QCD}}^2)$, which at
fixed $\lambda=zP_z$ scales as
$\lambda^2\Lambda_{\mathrm{QCD}}^2/P_z^2$.
In momentum space, the power counting involves the parton momenta
$xP_z$ and $(1-x)P_z$, with endpoint-enhanced corrections of order
$\mathcal{O}\!\left(\Lambda_{\mathrm{QCD}}^2/(xP_z)^2,
\Lambda_{\mathrm{QCD}}^2/[(1-x)P_z]^2\right)$~\cite{Ji:2025mvk,Holligan:2023rex}.
The short-distance expansion is not uniformly valid over all
separations entering the Fourier transform.
At finite momenta and with a finite range of lattice data, the two
extractions can therefore differ in their sensitivity to the omitted
power corrections, particularly near the endpoints.

Fig.~\ref{fig:comparsion_coordinate_momentum_matching} compares the
LCDAs obtained with the two matching procedures.
The statistical bands overlap in the central
$x$ region, while differences appear near the endpoints, especially
for the kaon.
We use momentum-space matching for the central result and show coordinate-space matching for comparison.
This comparison illustrates the sensitivity to residual endpoint-enhanced power corrections.
Perturbative truncation and numerical reconstruction can also
contribute to the difference, so it does not isolate these power
corrections or determine their full uncertainty.

\begin{figure}
    \centering
    \includegraphics[width=0.48\linewidth]{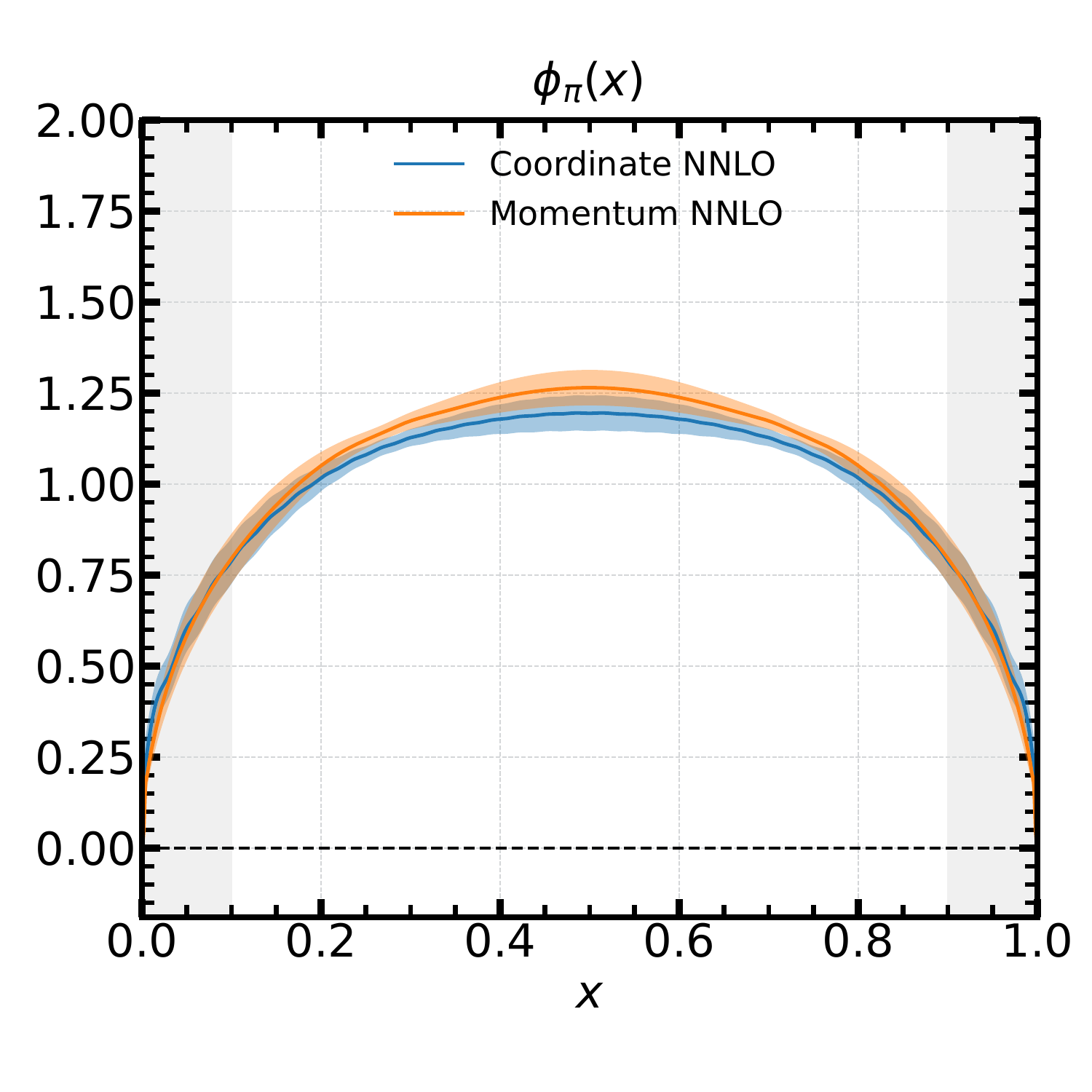}
    \includegraphics[width=0.48\linewidth]{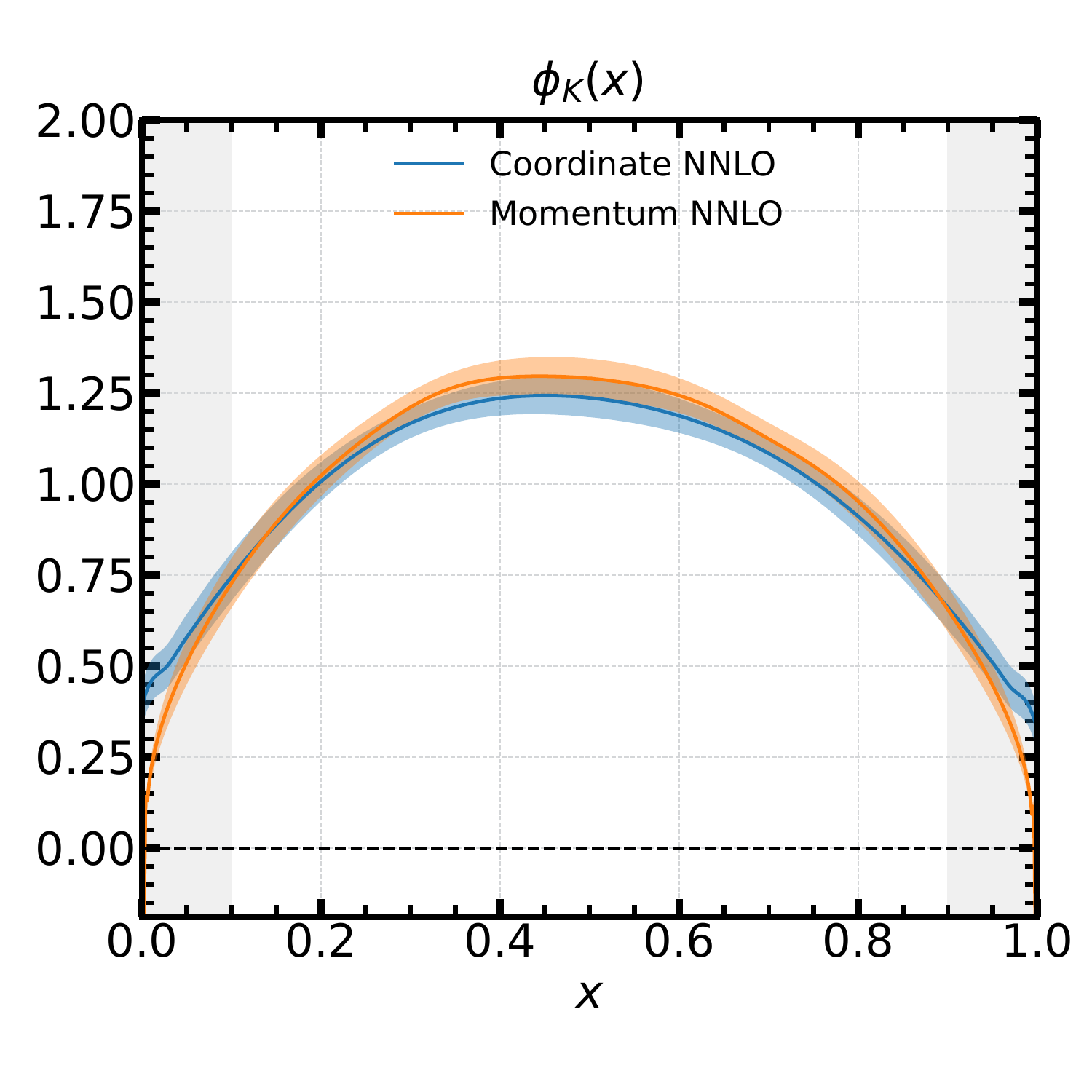}
    \caption{Comparison of the LCDA from coordinate space matching and momentum space matching. The left panel is for $\pi$ and the right panel is for $K$. The bands in the figures indicate the statistical uncertainties.}
    \label{fig:comparsion_coordinate_momentum_matching}
\end{figure}

\subsubsection{Systematic uncertainty}

We consider the following six sources of systematic uncertainty:
\begin{enumerate}
\item \textit{Extrapolation range:} For the large-$\lambda$ extrapolation of the quasi-DA, the standard fit range is $\lambda=zP_z\ge 5.5$. We typically change it to $\lambda=zP_z\ge 6.5$ and take the shift in the central value as the systematic uncertainty.
\item \textit{Extrapolation model:} For the large-$\lambda$ extrapolation, the standard model is the leading-asymptotic ansatz (LA). We change it to the next-to-leading-asymptotic ansatz (NLA) and take the shift in the central value as the systematic uncertainty.
\item \textit{Matching:} The standard matching uses the NNLO matching kernel. We replace it with the NLO matching kernel and take the shift in the central value as the systematic uncertainty.
\item \textit{Renormalization:} The standard self-renormalization uses leading-renormalon resummation (LRR). We replace it with the fixed-order (FO) result and take the shift in the central value as the systematic uncertainty.
\item \textit{Continuum extrapolation:} We take the difference in central values between the continuum-limit result and the result at the smallest lattice spacing, $a=0.057~\mathrm{fm}$, as the systematic uncertainty.
\item \textit{Large-momentum extrapolation:} We take the difference in central values between the infinite-momentum result and the result at the largest momentum, $P_z=2.27~\mathrm{GeV}$, as the systematic uncertainty. 
\end{enumerate}

Fig.~\ref{fig:error_budget} compares the absolute uncertainties of
our LCDAs with those of LPC22~\cite{LatticeParton:2022zqc}. The upper row shows the nonlocal results. In the lower row the local OPE determination supplies $a_2^\pi$ for the pion and $a_1^K,a_2^K$ for the kaon. For example, at the displayed $x=0.4$ the total absolute uncertainty drops from $0.0775$ to $0.0497$ for the pion and from $0.0914$ to $0.0415$ for the kaon.
The systematic studies above quantify the sensitivity to
renormalization, matching, and extrapolation, supporting a more
reliable determination of the LCDAs and their uncertainties.

\begin{figure}
     \centering
     \includegraphics[width=0.48\linewidth]{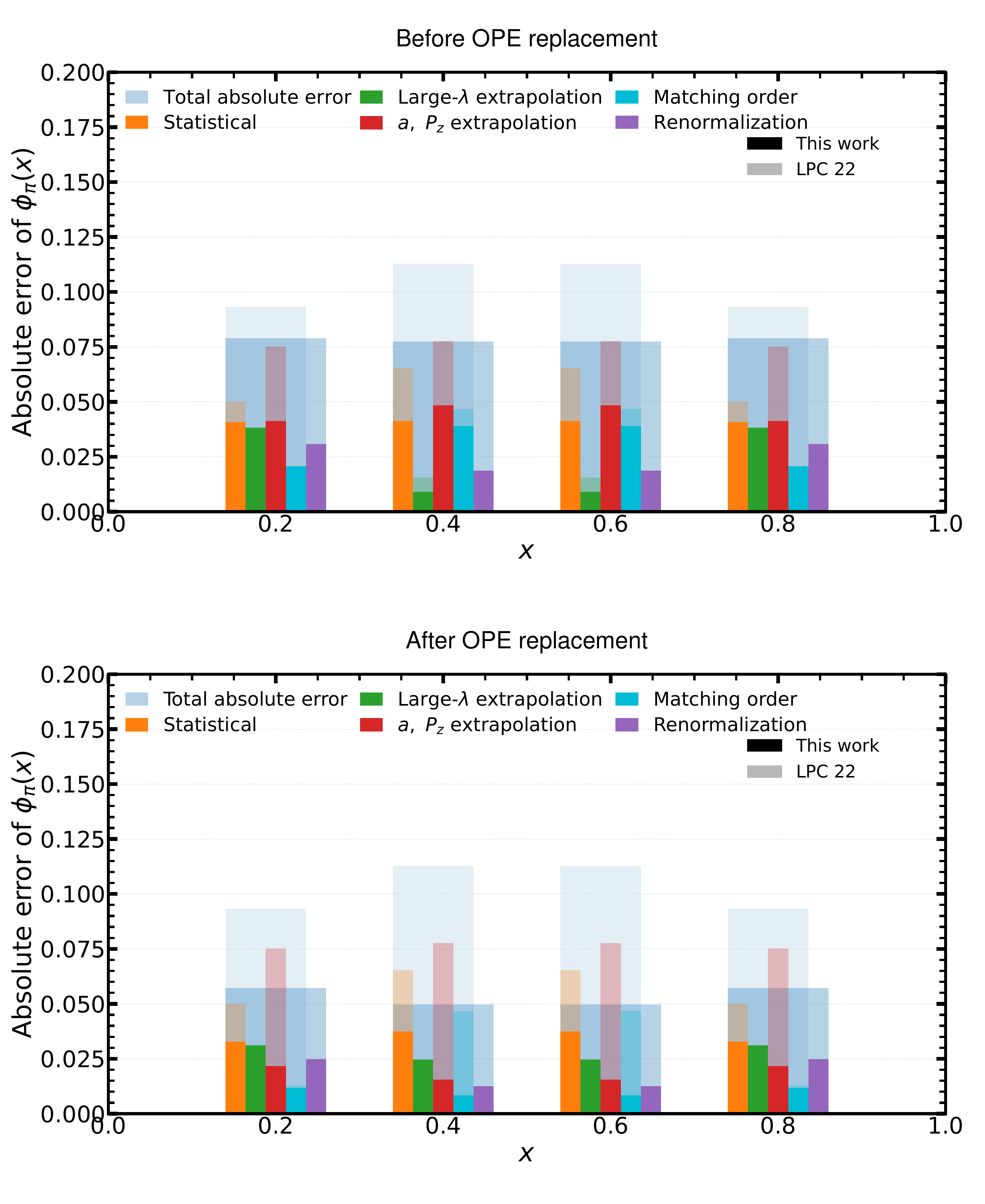}
     \includegraphics[width=0.48\linewidth]{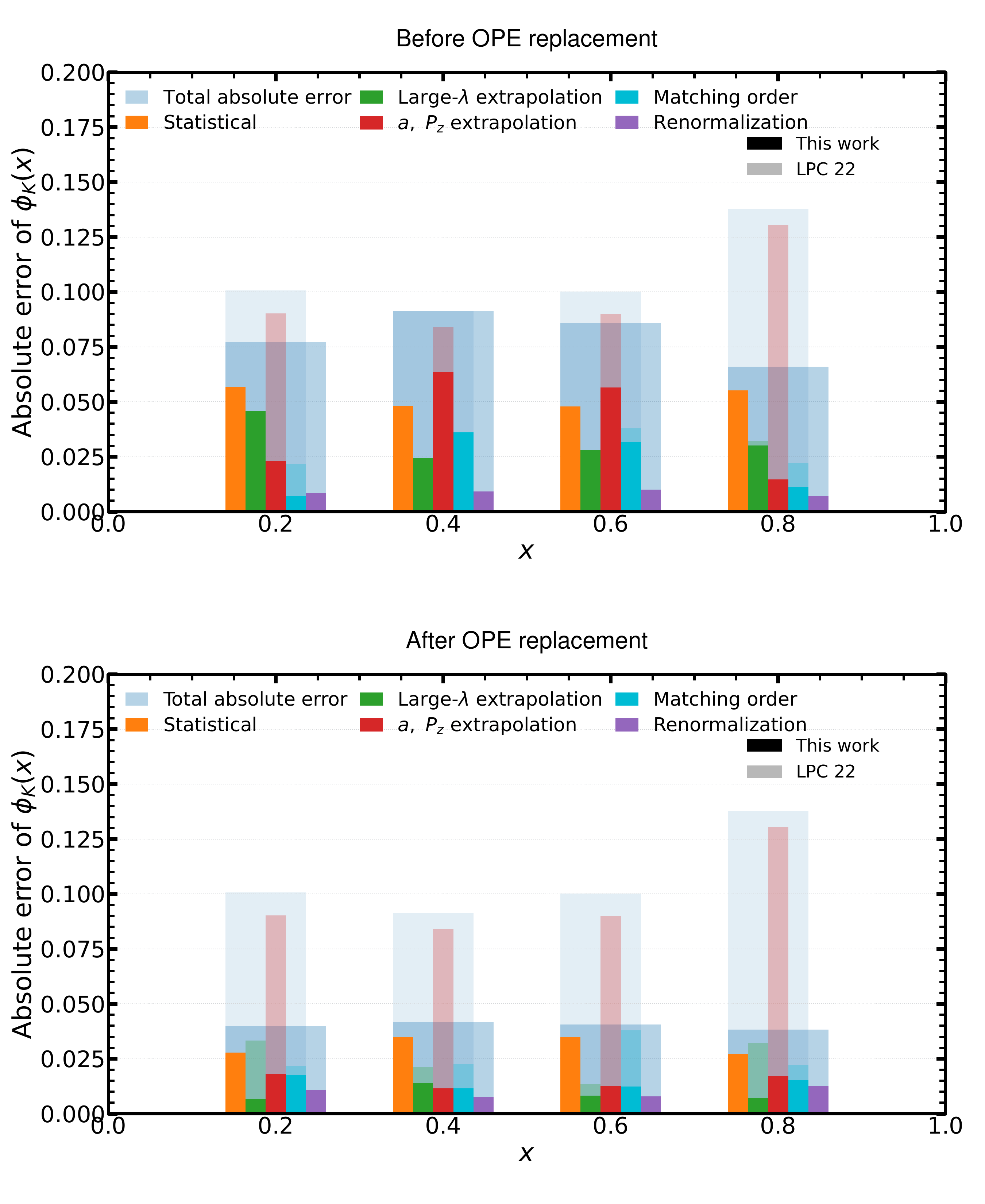}
     \caption{Absolute uncertainties of the LCDA in this work
     (dark colors) and LPC22 (light colors).
     Blue bars show the total uncertainty; the remaining
     colors identify the individual contributions.
     The left column is for $\pi$ and the right column is for $K$. The upper and lower rows show our results before and after moment replacement, respectively. Our statistical bars in the lower row include the propagated uncertainty of the local moments.}
     \label{fig:error_budget}
 \end{figure}

\clearpage

\subsection{Moments}

\subsubsection{Moments from local operators}

As mentioned in the main text, the moments of the LCDA can be related to hadronic matrix elements of local operators. For the first and second moments, they can be expressed as
\begin{align}
    & i f_{M} p_{(\mu} p_{\nu)} \langle \xi \rangle_{M} = \langle \Omega | O^{-}_{\mu\nu} | M(\mathbf{p}) \rangle , \\
    & i f_{M} p_{(\mu} p_{\nu} p_{\rho)} \langle \xi^{2} \rangle_{M} = \langle \Omega | O^{-}_{\mu\nu\rho} | M(\mathbf{p}) \rangle ,
\end{align}
where
$O^{-}_{\mu\nu} = \bar{\psi}_{1} \gamma_{(\mu} \gamma_5 [\overrightarrow{D}_{\nu)} - \overleftarrow{D}_{\nu)}] \psi_{2}$
and
$O^{\pm}_{\mu\nu\rho} = \bar{\psi}_{1} \gamma_{(\mu}\gamma_5 [\overleftarrow{D}_{\nu} \overleftarrow{D}_{\rho)} \pm 2 \overleftarrow{D}_{\nu} \overrightarrow{D}_{\rho)} + \overrightarrow{D}_{\nu} \overrightarrow{D}_{\rho)}] \psi_{2}$.
The parentheses denote symmetrization and subtraction of the trace.

Following Refs.~\cite{Bali:2017ude,RQCD:2019osh,Bali:2020isn}, we calculate the first and second moments of the meson LCDAs on the MILC ensembles, together with the corresponding renormalization constants. The ensembles used in this calculation are listed in Table~\ref{tab:ensembles}. We use the same ratios as in Ref.~\cite{RQCD:2019osh} to extract the bare hadron matrix elements. The ratios for the first moments $\langle \xi \rangle_M$ can be expressed as
\begin{align}
    R_{1,a}^{-} &= \frac{i}{3}\sum_{i=1}^{3} \frac{1}{p_i}\frac{C_{O_{4i}^{-}P}(\mathbf{p},t)}{C_{A_4P}(\mathbf{p},t)}, \quad
    R_{1,b}^{-} = \frac{4E}{3E^{2}+p^{2}}\frac{C_{ O_{44}^{-}P}(\mathbf{p},t)}{C_{A_4P}(\mathbf{p},t)},
\end{align}
and for the second moments $\langle \xi^{2}\rangle_M$,
\begin{align}
    R_{2,a_1}^{\pm} &= -\frac{1}{3}\sum_{i< j}^{3} \frac{1}{p_i p_j}\frac{C_{O_{4ij}^{\pm}P}(\mathbf{p},t)}{C_{A_4P}(\mathbf{p},t)}, \quad
    R_{2,a_2}^{\pm} = \frac{1}{3}\sum_{i=1}^{3} \frac{p_i}{p_1 p_2 p_3}\frac{C_{O_{123}^{\pm}P}(\mathbf{p},t)}{C_{A_iP}(\mathbf{p},t)},
\end{align}
where
$C_{\mathcal{O}_1\mathcal{O}_2}(\mathbf{p},t)=\sum_{\mathbf{x}}e^{i\mathbf{p}\cdot\mathbf{x}}\langle \mathcal{O}_1(\mathbf{x},t)\mathcal{O}_2(\mathbf{0},0)\rangle$,
$A_\mu$ is the axial-vector operator, and $P$ is the pseudoscalar operator.

Fig.~\ref{fig:ratio_t} shows the $t$ dependence of the ratio $R_{2,a_{1}}^{-}$ and $R_{2,a_{2}}^{-}$ on the physical pion-mass ensemble with $a=0.121~\mathrm{fm}$. To obtain the physical values, the bare matrix elements should be multiplied by the corresponding renormalization constant. For the first moments, there are two irreducible representations, $r_{2a}$ and $r_{2b}$, corresponding to $R_{1,a}^{-}$ and $R_{1,b}^{-}$, respectively. Their detailed definitions can be found in Ref.~\cite{Bali:2020isn}. For the second moments, the mixing between $O^{+}_{\mu\nu\rho}$ and $O^{-}_{\mu\nu\rho}$ under renormalization should be taken into account. We calculate them in the RI/SMOM scheme on the lattice at renormalization scale $\mu = p$ and convert them to the $\MSbar$ scheme at $\mu = 2~\mathrm{GeV}$. The $a^2 p^2$ dependence of the renormalization constants is shown in Fig.~\ref{fig:first_moments_renorm} and Fig.~\ref{fig:second_moments_renorm} for the first and second moments, respectively. For the second moments, we combine the fitted $R^-$ and $R^+$ plateaus with their mixing coefficients.

\begin{figure}[tbp]
    \centering
    \includegraphics[width=0.48\linewidth]{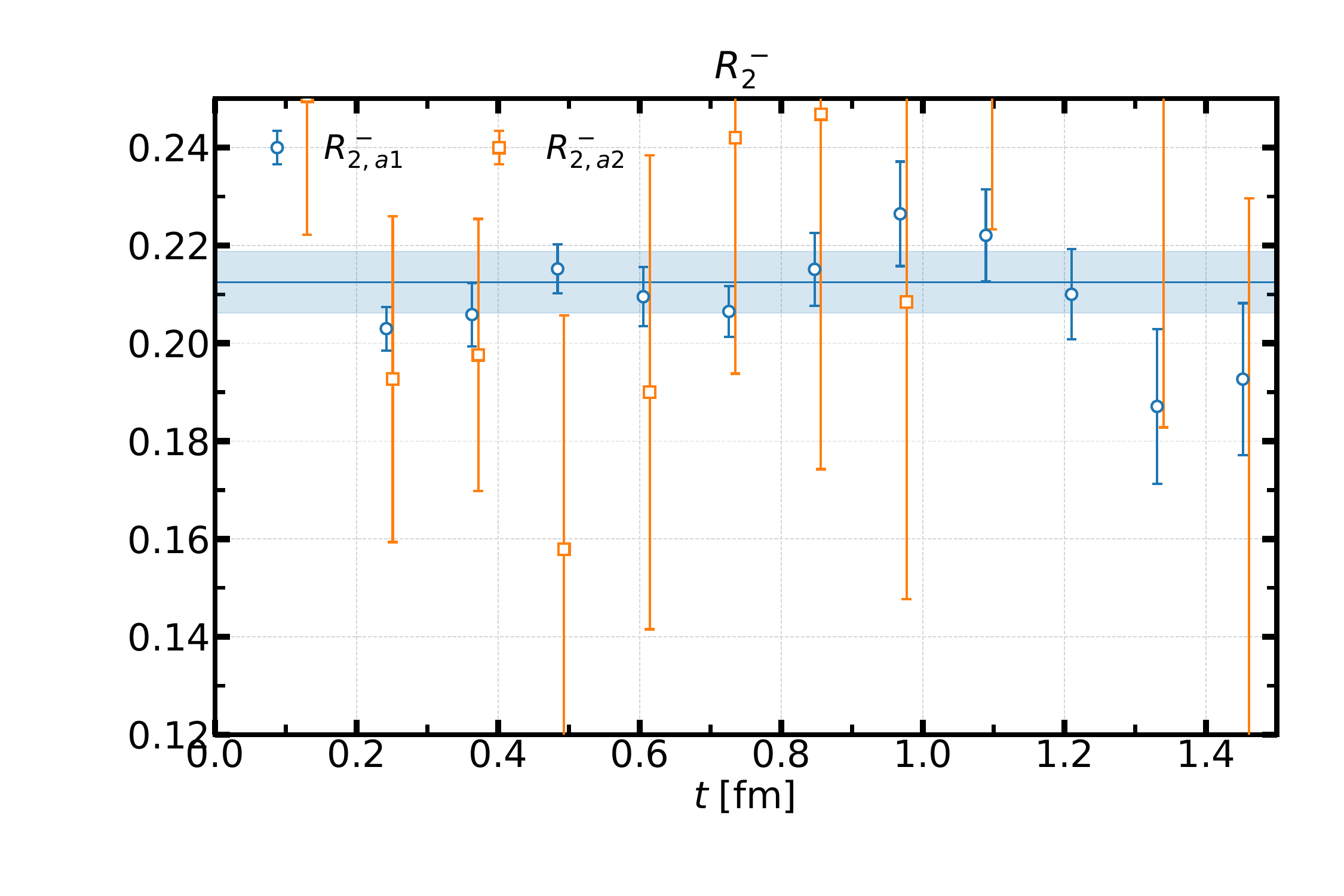}\hfill
    \includegraphics[width=0.48\linewidth]{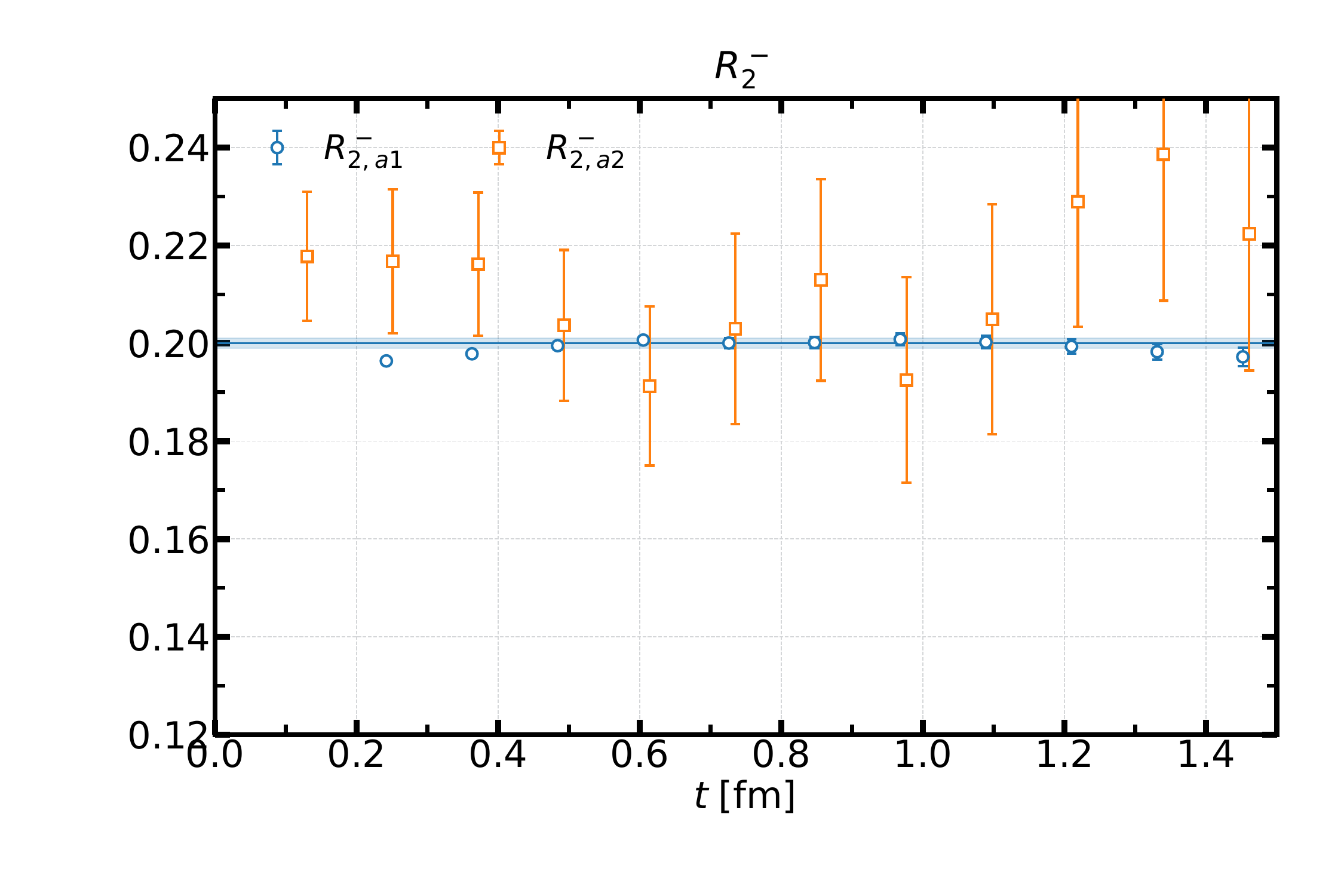}
    \caption{The $t$ dependence of the ratio on the physical pion-mass ensemble with $a=0.121~\mathrm{fm}$. The left panel is for $\pi$ and the right panel is for $K$. }
    \label{fig:ratio_t}
\end{figure}

\begin{figure}[tbp]
    \centering
    \includegraphics[width=0.48\linewidth]{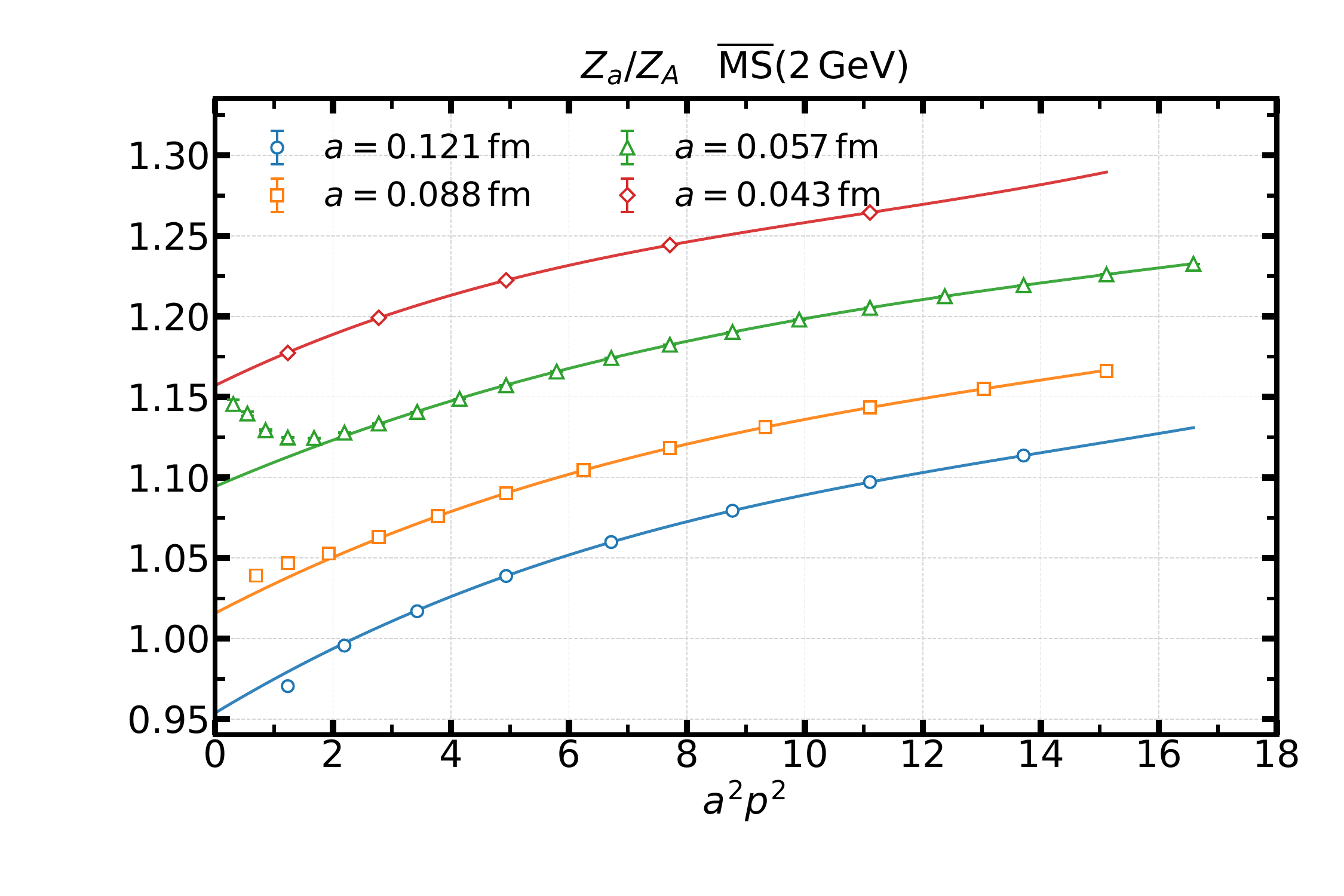}\hfill
    \includegraphics[width=0.48\linewidth]{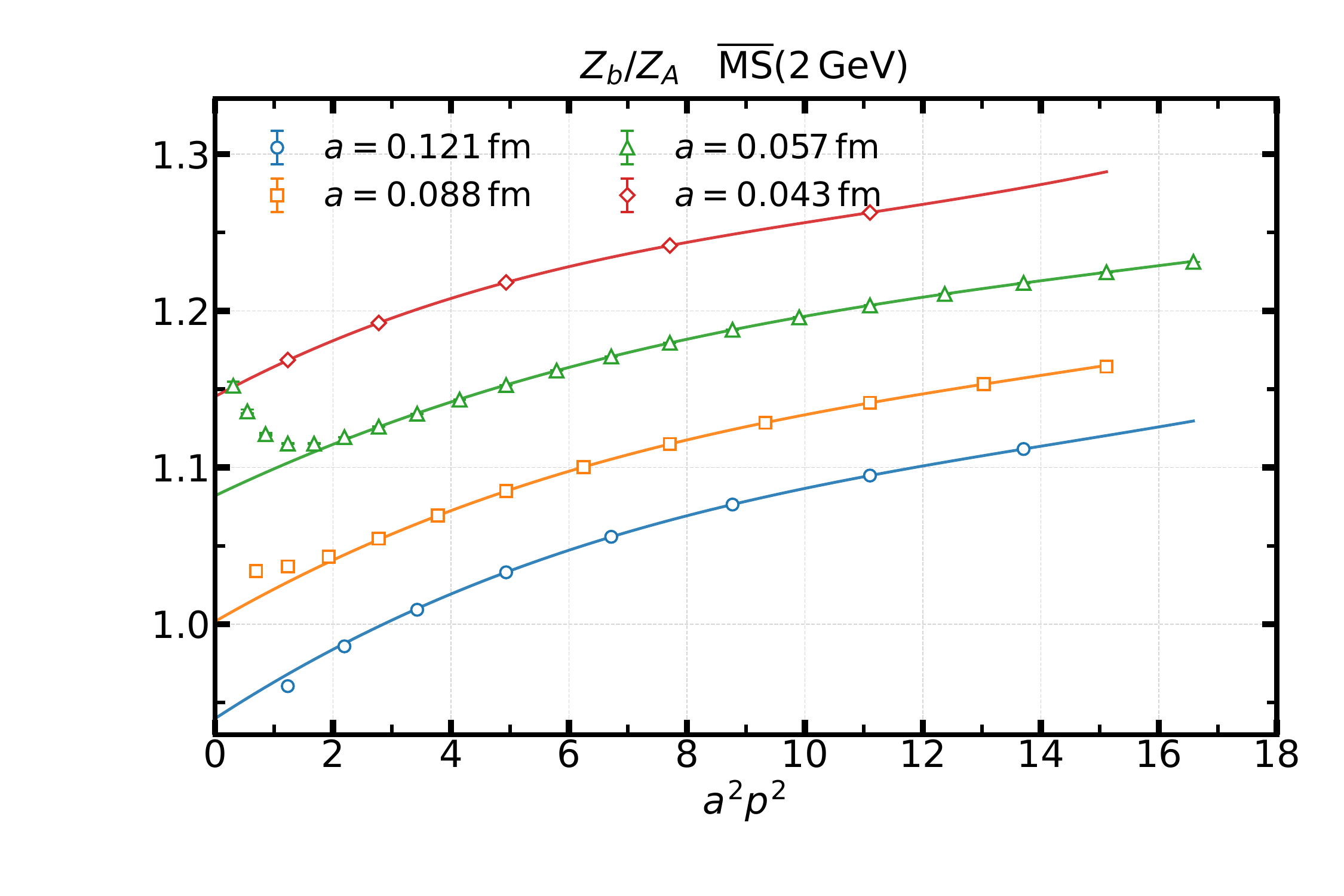}
    \caption{The $a^{2}p^{2}$ dependence of the renormalization constants for $O_{\mu\nu}^{-}$ in the $\overline{\mathrm{MS}}$ scheme at $\mu=2~\mathrm{GeV}$. The left and right panels show the representations $r_{2a}$ and $r_{2b}$, respectively.}
    \label{fig:first_moments_renorm}
\end{figure}

\begin{figure}[tbp]
    \centering
    \includegraphics[width=0.48\linewidth]{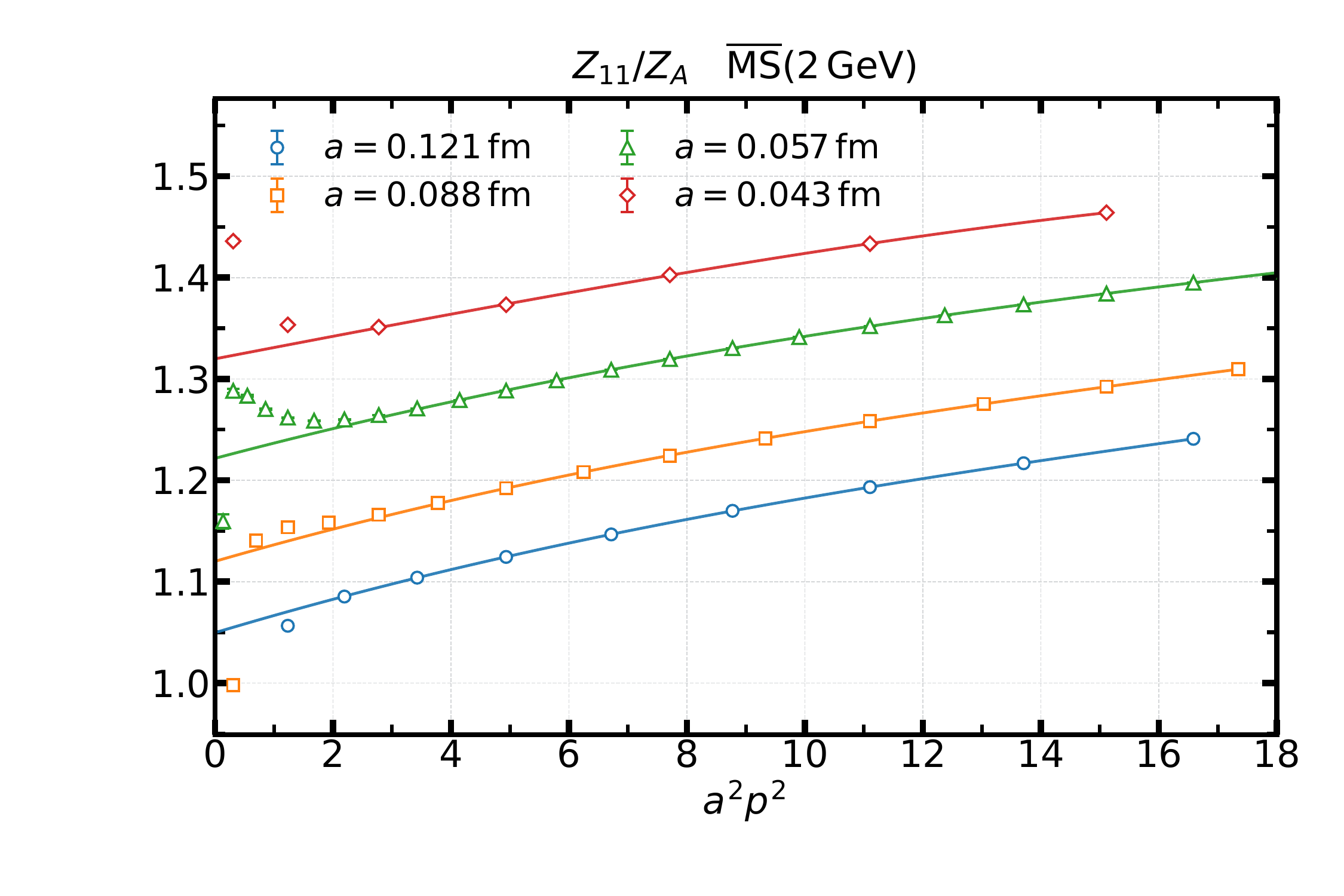}\hfill
    \includegraphics[width=0.48\linewidth]{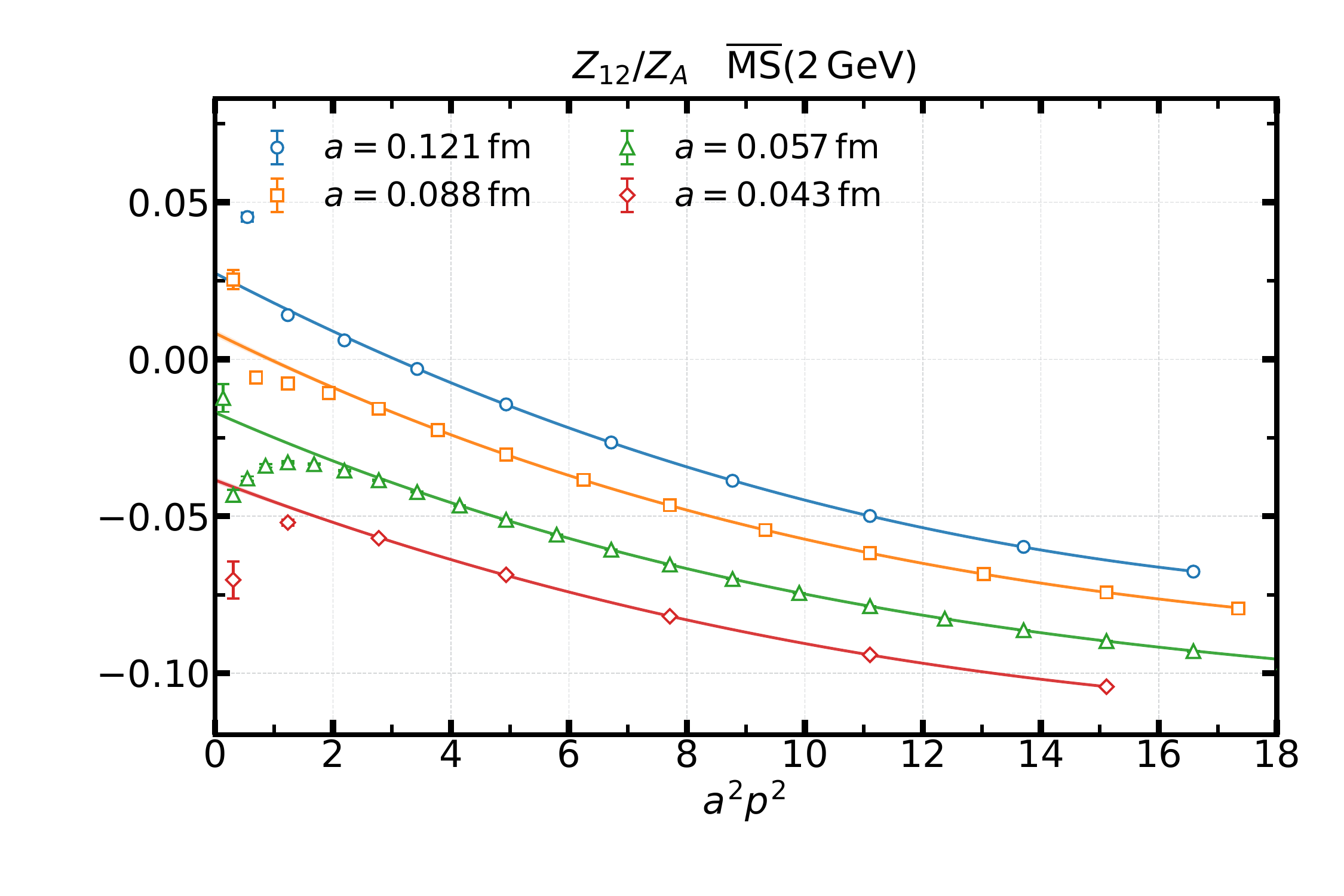}\par\vspace{0.5em}
    \includegraphics[width=0.48\linewidth]{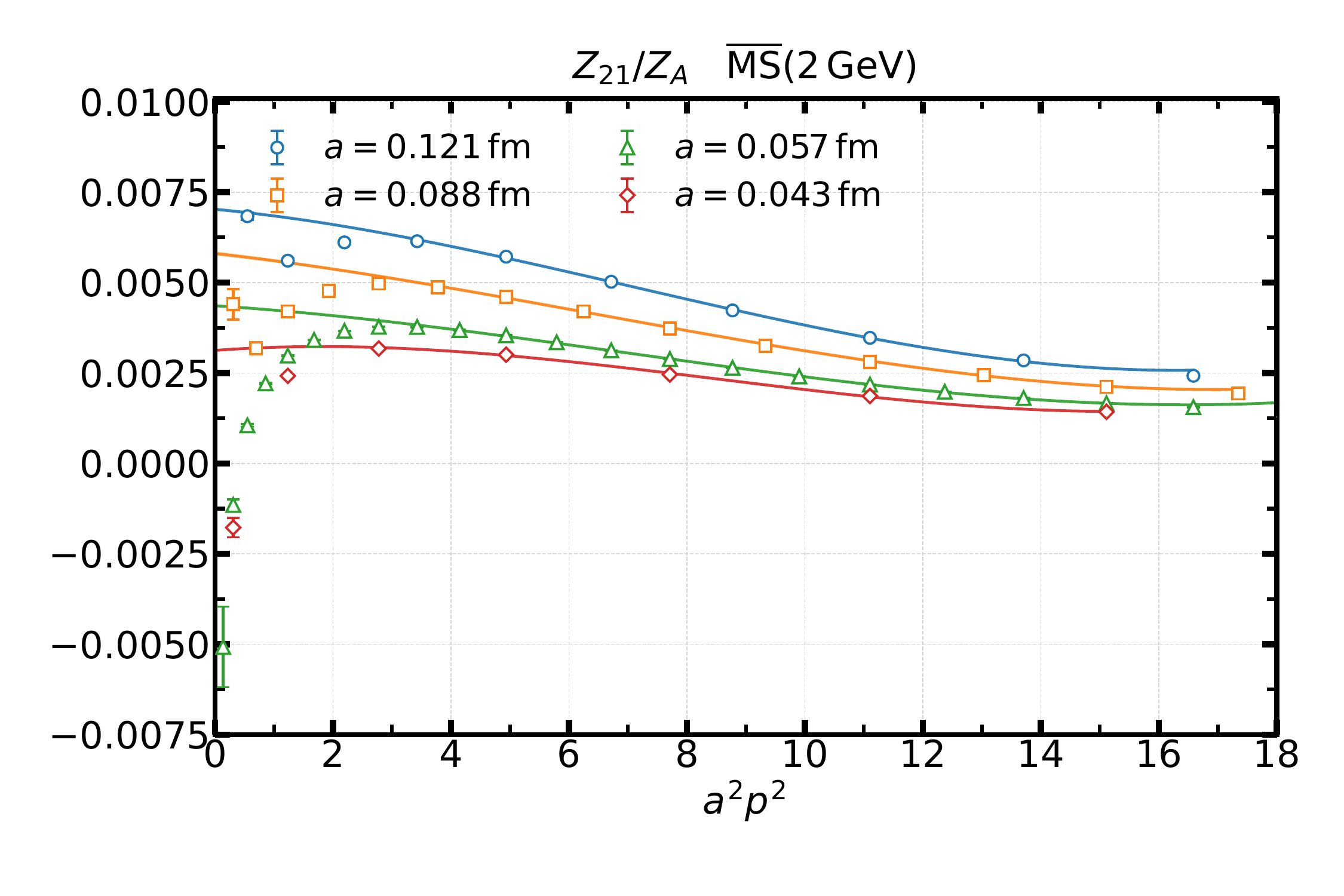}\hfill
    \includegraphics[width=0.48\linewidth]{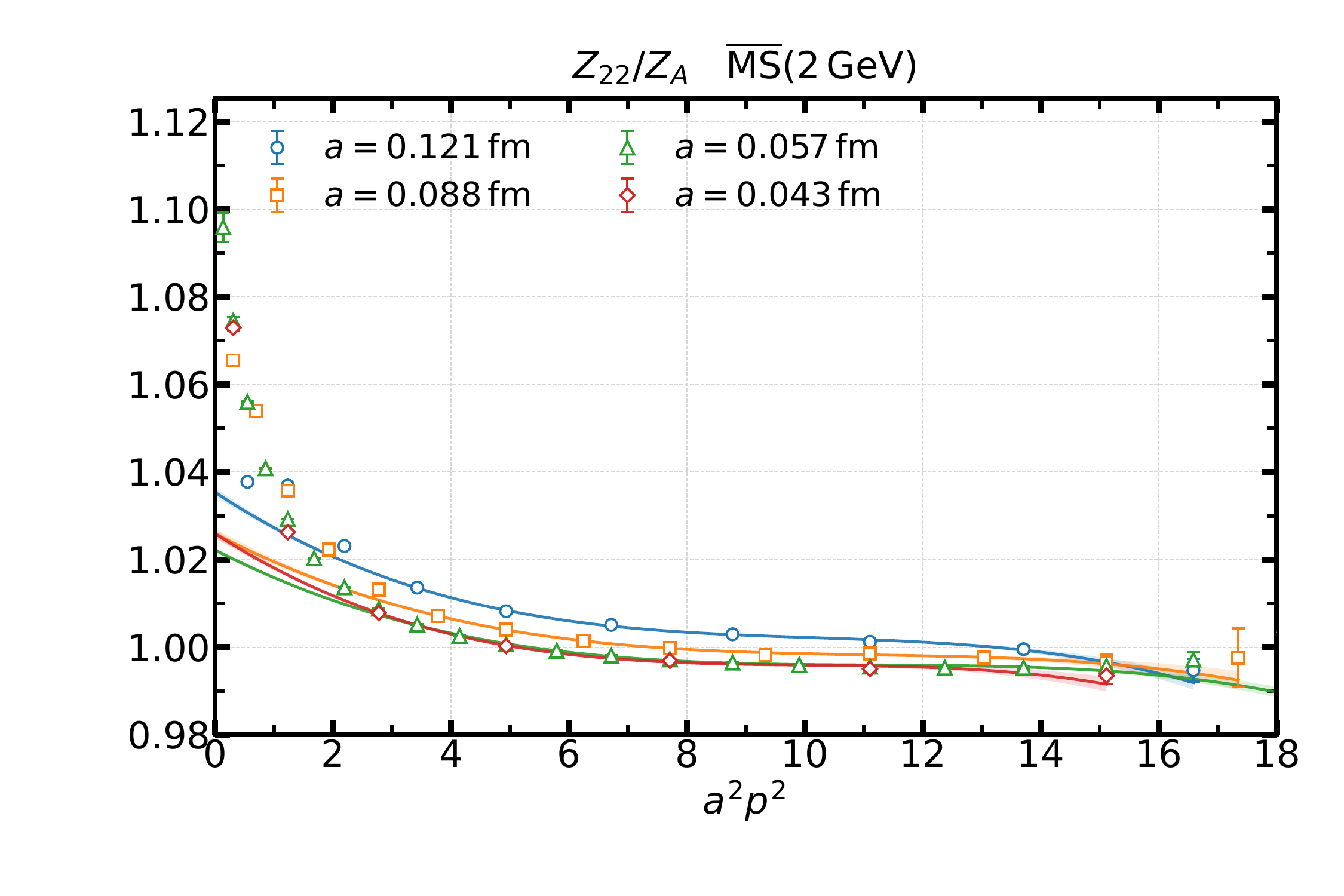}
    \caption{The $a^{2}p^{2}$ dependence of the renormalization constants for $O_{\mu\nu\rho}^{\pm}$ and of their mixing, in the $\overline{\mathrm{MS}}$ scheme at $\mu=2~\mathrm{GeV}$.}

\label{fig:second_moments_renorm}
\end{figure}

After extracting the first and second moments on each ensemble, we perform the following extrapolations:
\begin{equation}
\langle\xi\rangle_K=\langle\xi\rangle_0\,\Delta_v(1+\delta^{(1)})[1+d_s(\bar m_s^2-\bar m_{\rm phys}^2)]
\end{equation}
for the first moments, and
\begin{equation}
\langle\xi^2\rangle_M=\langle\xi^2\rangle_0(1+\delta^{(2)})+c_m\bar m_v^2+w_Mc_\Delta\Delta_v,
\end{equation}
for the second moments. The discretization error correction is defined as
\begin{equation}
\delta^{(j)}=c_a^{(j)}a\,\bar{\alpha}_s+c_{a^2}^{(j)}a^2+c_{a^2m}^{(j)}a^2m_{\pi,v}^2,
\end{equation}
where $\bar{\alpha}_s\equiv -\frac{4}{3}\ln u_0$, with $u_0$ being the tadpole improvement factor~\cite{Orginos:1998ue}. Here $\bar m_q^2=(2m_{K,q}^2+m_{\pi,q}^2)/3$ and $\Delta_q=m_{K,q}^2-m_{\pi,q}^2$ for valence ($q=v$) or sea ($q=s$) masses, with $w_\pi=-2$ and $w_K=1$. The second moments share the discretization coefficients and have no explicit sea-mass term. The fit uses nine pion and seven kaon points and is evaluated at $a=0$, $m_\pi=135$ MeV and $m_K=494$ MeV. The lattice spacing dependence and pion mass dependence are shown in Fig.~\ref{fig:first_moment_dependence} and Fig.~\ref{fig:second_moment_dependence} for the first and second moments, respectively.

\begin{figure}
    \centering
    \includegraphics[width=0.48\linewidth]{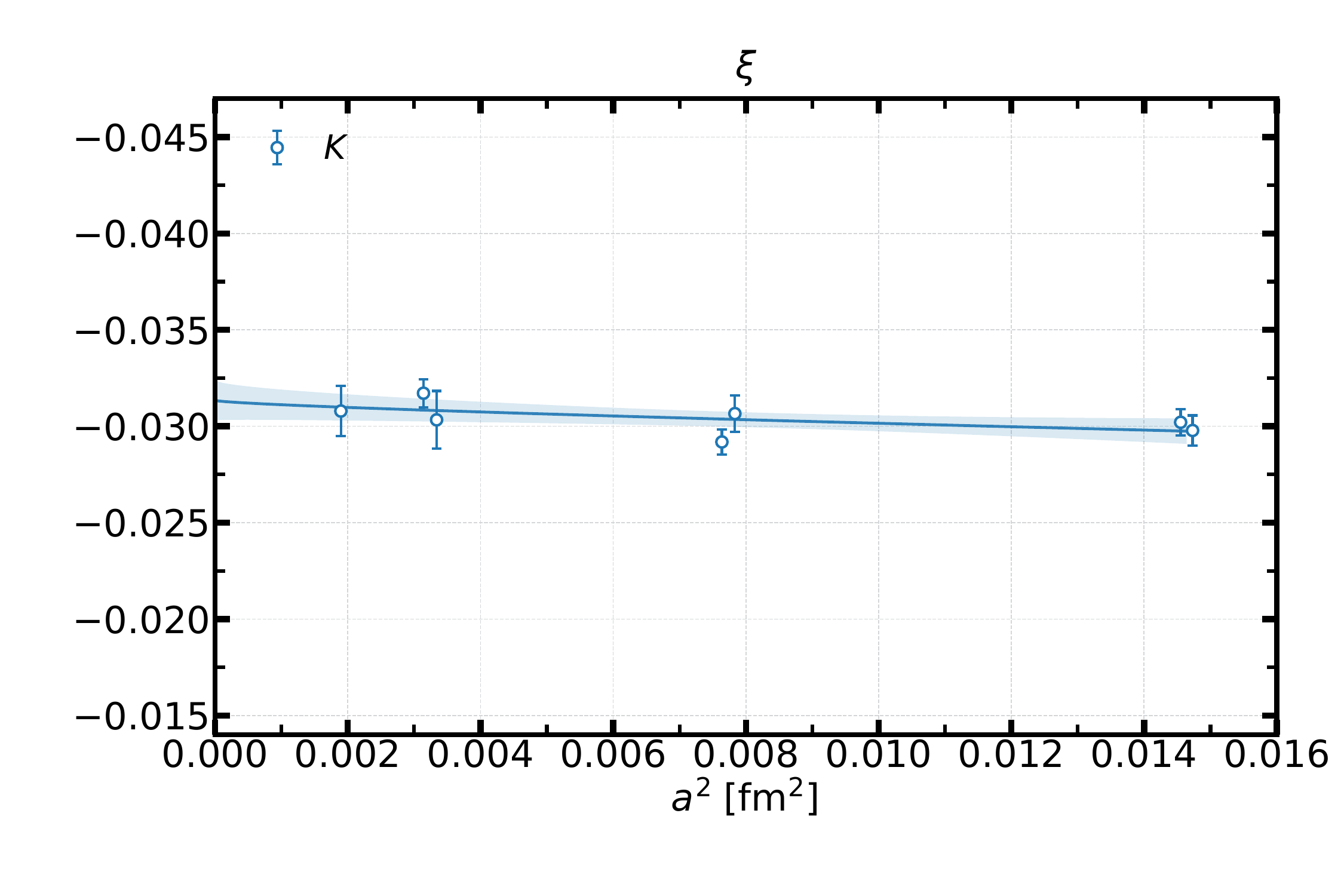}
    \includegraphics[width=0.48\linewidth]{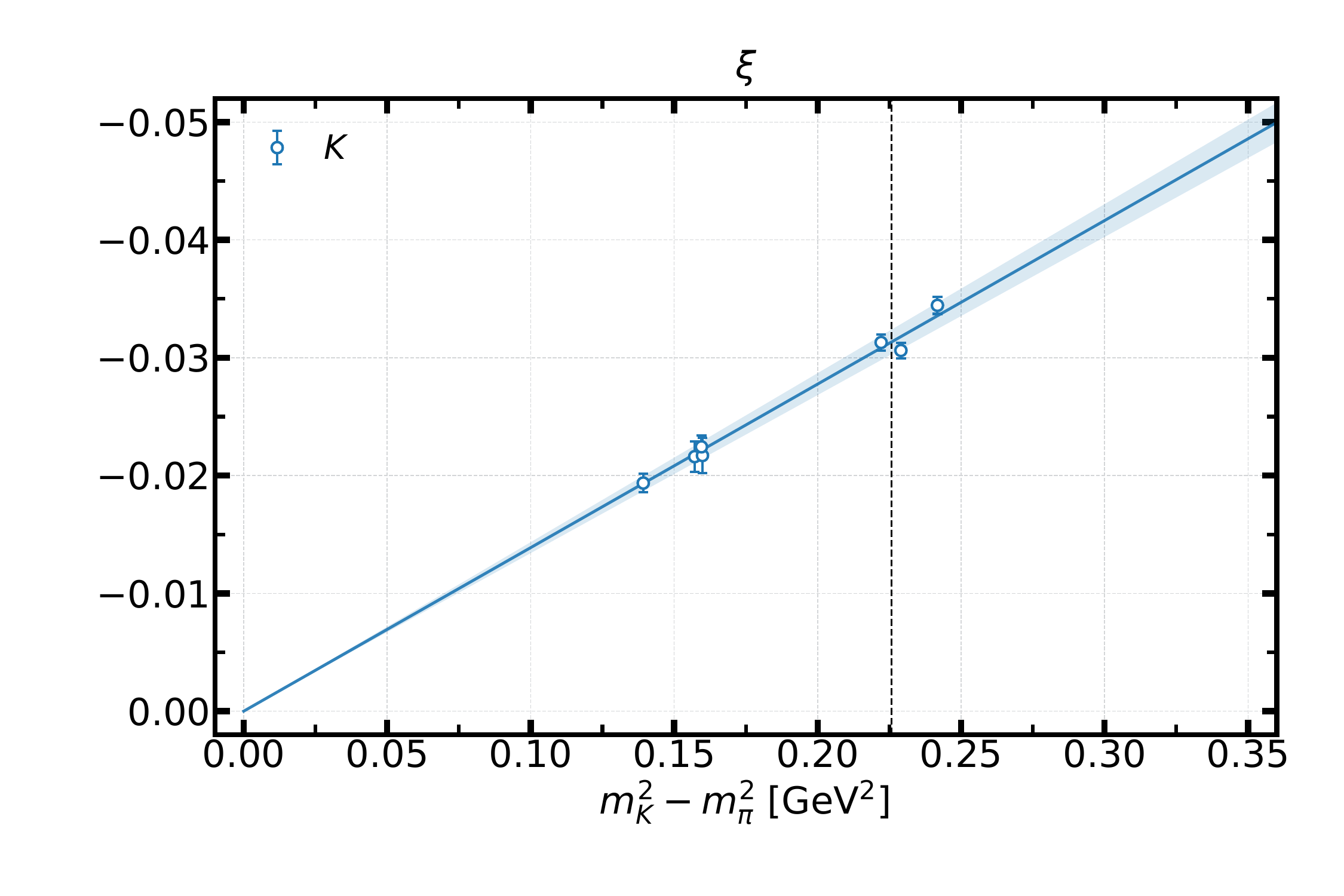}
    
    \caption{The left panel is the dependence of the first moments of $K$ on lattice spacing and right panel is the dependence on $m_K^2-m_{\pi}^2$.}
    \label{fig:first_moment_dependence}
\end{figure}

\begin{figure}
    \centering
    \includegraphics[width=0.48\linewidth]{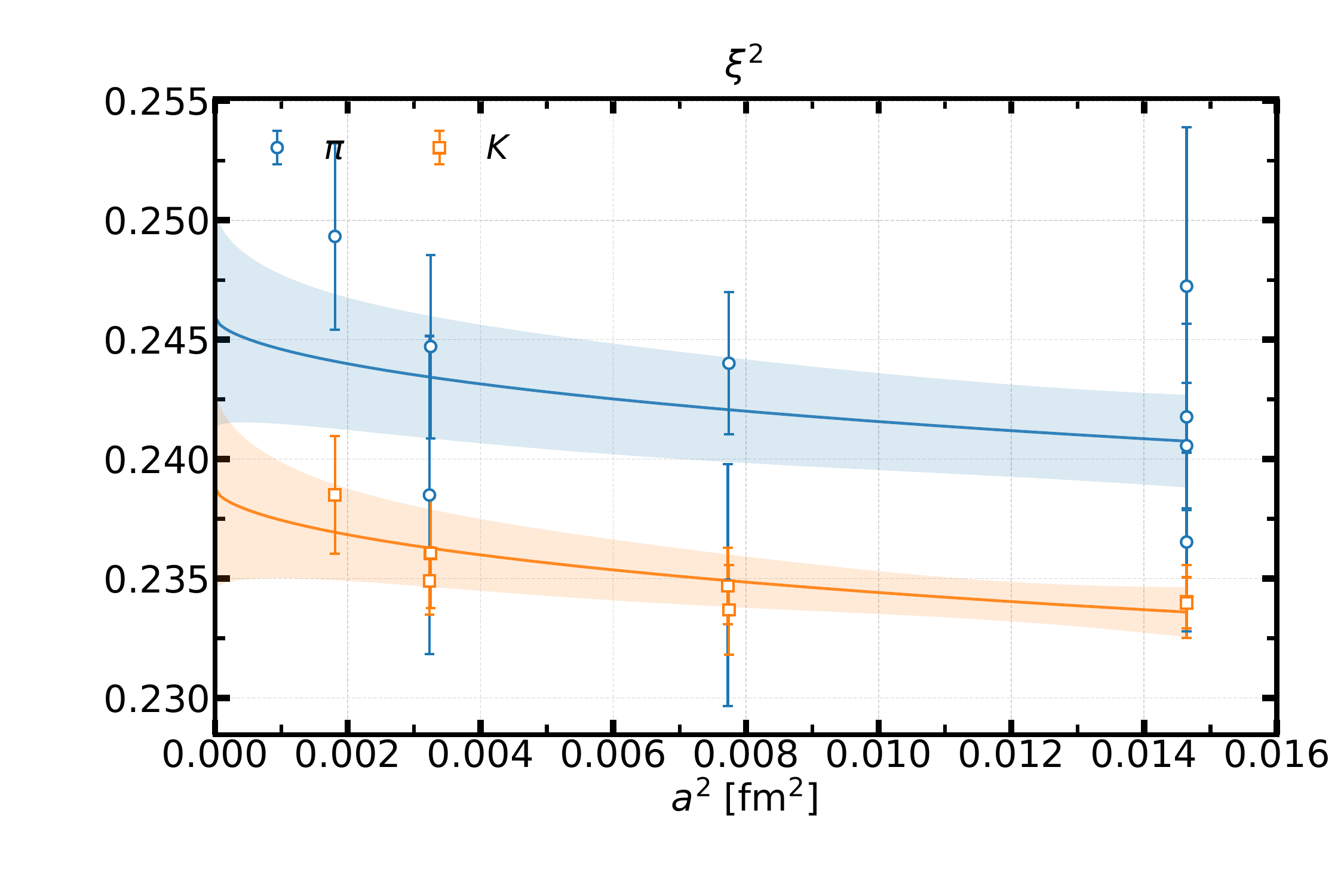}
    \includegraphics[width=0.48\linewidth]{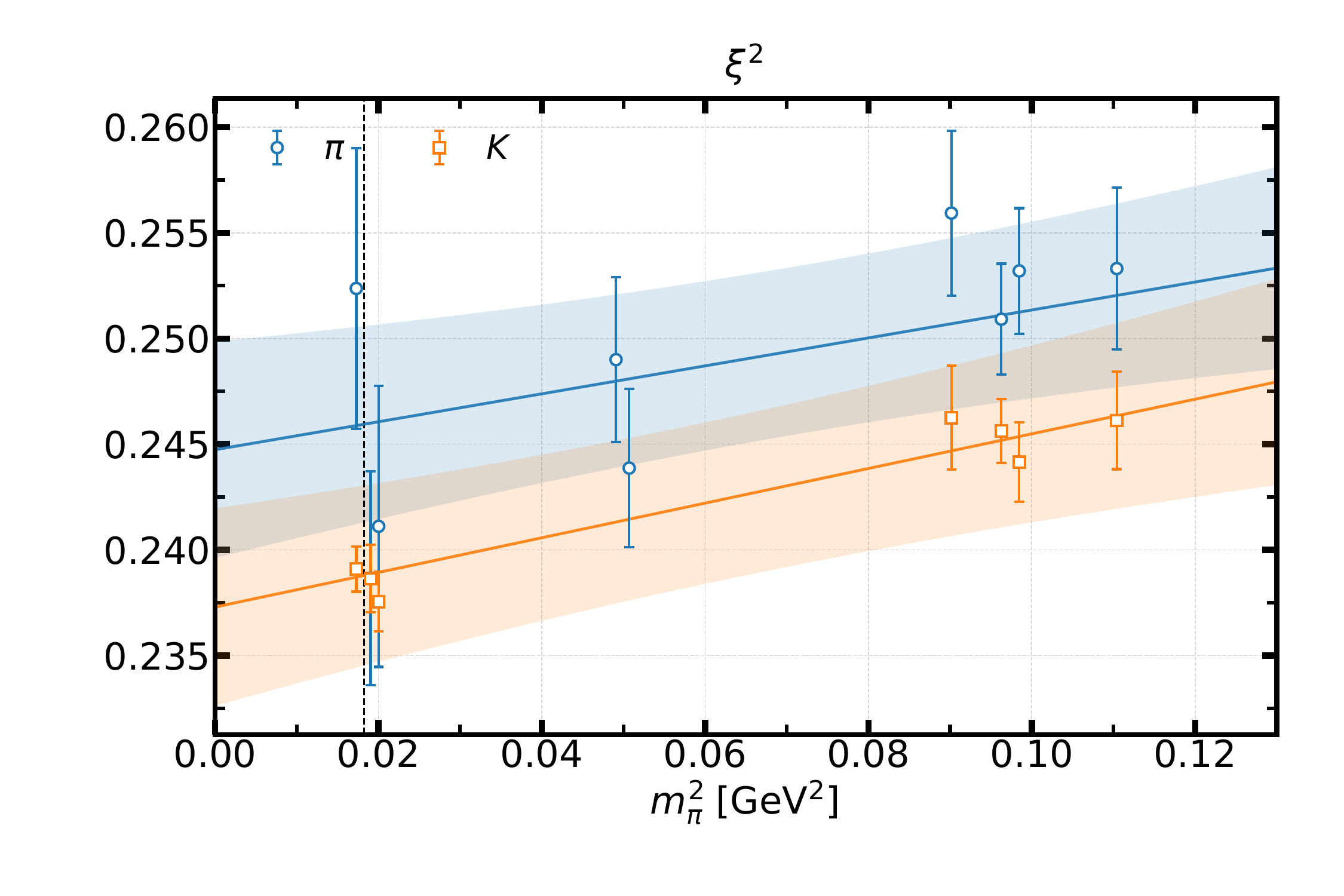}
    \caption{The left panel is the dependence of the second moments of $\pi$ and $K$ on lattice spacing and right panel is the dependence on $m_{\pi}^2$.}
    \label{fig:second_moment_dependence}
\end{figure}

Following Refs.~\cite{Braun:2015axa,RQCD:2019osh}, we test the normalization using the renormalized ratio $\langle 1^2\rangle_M=(Z_{21}R_{2,M}^-+Z_{22}R_{2,M}^+)/Z_A$. We extrapolate this ratio to the continuum using
\begin{equation}
\langle 1^2\rangle_M(a,m_{\pi,v})=I_M
+c_{a,M}^{(+)}a\,\bar{\alpha}_s+c_{a^2,M}^{(+)}a^2+c_{a^2m,M}^{(+)}a^2m_{\pi,v}^2,
\label{eq:rplus_continuum}
\end{equation}
with a free continuum intercept $I_M$ and independent discretization coefficients for each meson. As shown in Fig.~\ref{fig:rplus_continuum}, we obtain $I_\pi=0.988[29]_{\rm tot}(04)_{\rm st}(28)_{\rm re}$ and $I_K=0.990[29]_{\rm tot}(04)_{\rm st}(28)_{\rm re}$. Both are consistent with the expected continuum value of one when the statistical uncertainty (st) and the systematic uncertainty of the renormalization constants (re) are combined in quadrature (tot).

\begin{figure}[tbp]
    \centering
    \includegraphics[width=0.55\linewidth]{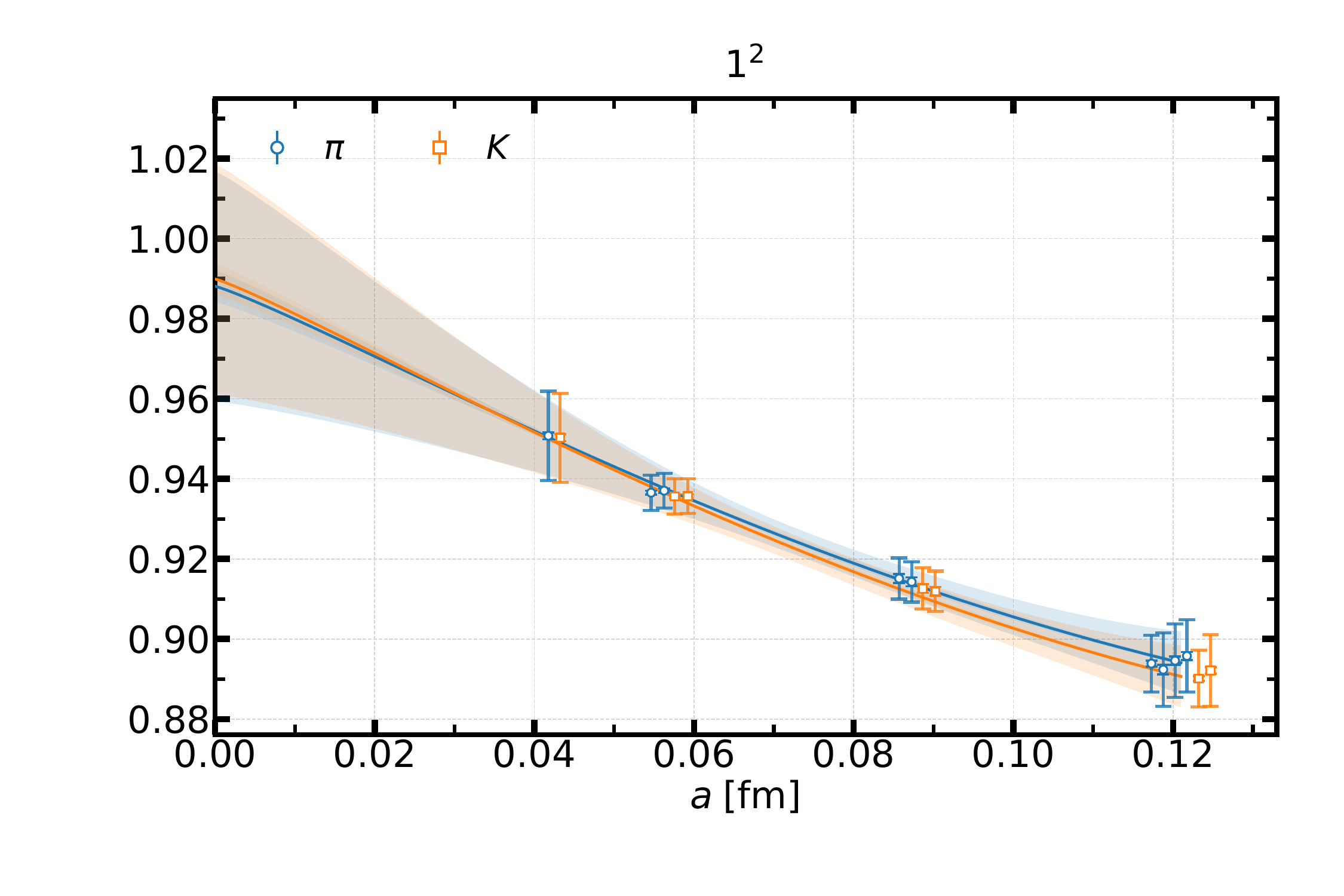}
    \caption{Continuum extrapolation of $\langle 1^2\rangle_M$ for the pion and kaon. The points are shifted to the physical pion mass and offset slightly in $a$ for visibility. The darker error bars and fit bands show the statistical uncertainties. The lighter error bars and bands include the renormalization systematic uncertainties in quadrature.}
    \label{fig:rplus_continuum}
\end{figure}

We estimate the systematic uncertainties in the moments following Ref.~\cite{RQCD:2019osh}. We consider systematic uncertainties from continuum extrapolation, physical-mass extrapolation, and renormalization. We do not assign a separate finite-volume uncertainty, since the results from the a12m220 and a12m220S ensembles agree within errors. We estimate the uncertainties as follows:
\begin{enumerate}
\item \textit{Continuum extrapolation:} Add an $a^3$ term to the global fit and take the shift in the central value.
\item \textit{Physical-mass extrapolation:} Add a $(\bar m_v^2)^2$ term for the second moments or a $\bar m_v^2\Delta_v$ term for the first moments, and take the shift in the central value. The added first-moment term vanishes at $\Delta_v=0$.
\item \textit{Renormalization:} Shift the renormalization constants on each ensemble for each of the four variants below, repeat the global fit, and combine the four shifts in quadrature.
\end{enumerate}

For the systematic uncertainty of the renormalization constants mentioned above, We consider four sources:
\begin{enumerate}
\item \textit{$a^2p^2$ fit window:} Use $a^2p^2\in[3,18]$ for the baseline fit. Estimate the uncertainty by deleting the lowest-momentum point and taking the difference between the two fits.
\item \textit{$\Lambda_{\mathrm{QCD}}^{\overline{\mathrm{MS}}}$:} Change the baseline from $0.332\,\mathrm{GeV}$ to $0.344\,\mathrm{GeV}$ and take the central-value difference as systematic uncertainty.
\item \textit{Conversion-factor truncation:} Use the three-loop anomalous dimensions as the baseline and estimate the uncertainty from the next-order term predicted by a Pad\'e approximation. Taking the difference between the central values obtained with dummy four-loop and three-loop as the truncation uncertainty.
\item \textit{Scale evolution:} Use the three-loop anomalous dimensions as the baseline and take the difference between the three-loop and two-loop central values.
\end{enumerate}

The final results and their comparison with the RQCD results are listed in Table~\ref{tab:moments_result}. Compared with the RQCD calculation, we have more tightly controlled results at physical point, which strongly constrains the pion-mass dependence of the pion second moment. As shown in Fig.~\ref{fig:second_moments_RQCD_compare}, our results of $\langle \xi^2 \rangle_{\pi}$ and the RQCD results show $\sim 2\sigma$ deviations at certain larger pion masses; however, the RQCD result at the physical pion mass has a relatively large error.

\begin{figure}
    \centering
    \includegraphics[width=0.48\linewidth]{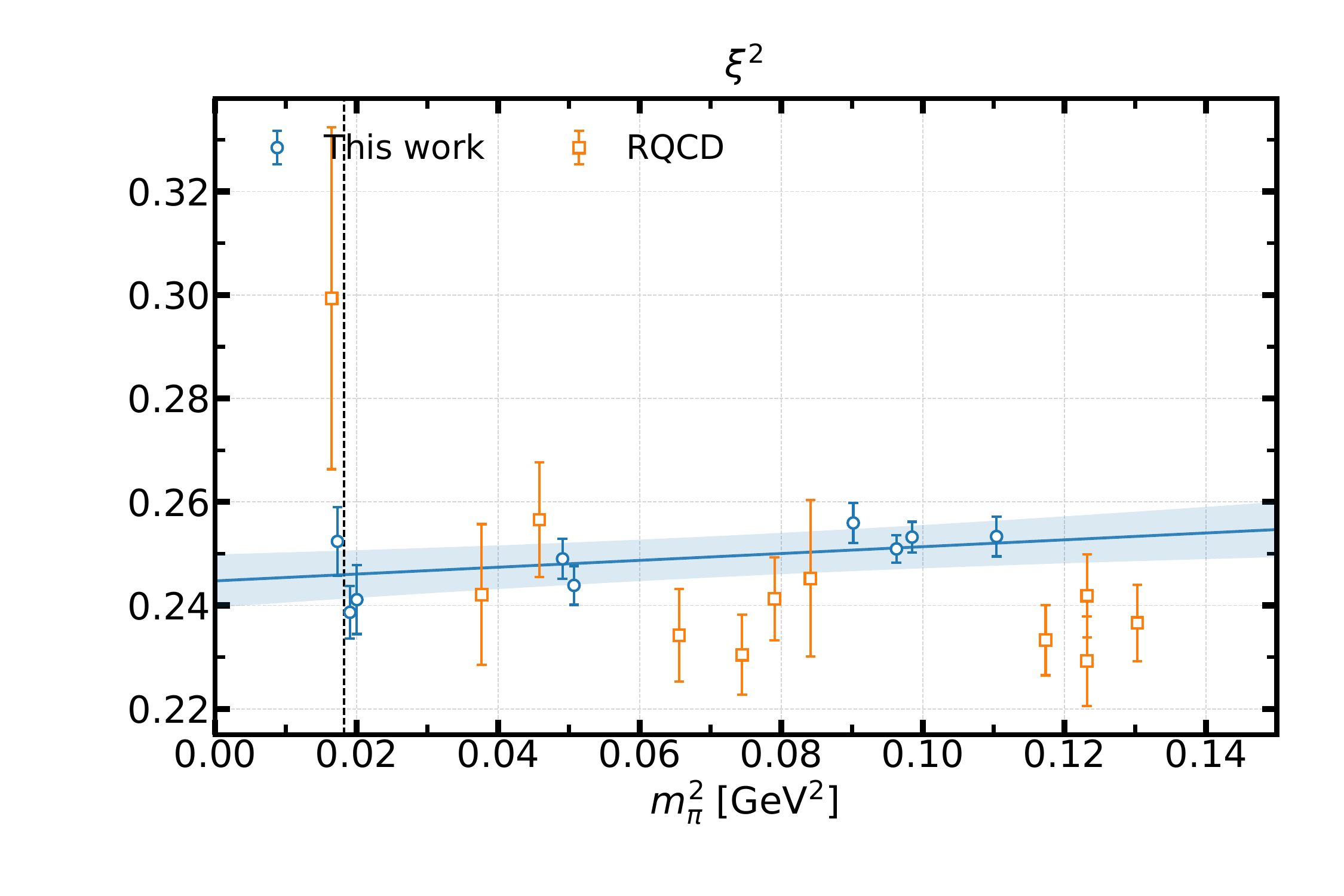}
    \caption{The dependence of the $\langle \xi^2 \rangle_{\pi}$ on $m_{\pi}^2$ in this work and in RQCD. The dashed line indicates the physical pion mass.}
    \label{fig:second_moments_RQCD_compare}
\end{figure}

\subsubsection{Moment fits from the non-local operator and OPE benchmark}
In coordinate-space, the LCDA can be expanded in Mellin moments at short distances:
\begin{align}
    \label{eq:moment_expansion_Mellin}
    {\cal I}_M(\lambda,\mu) = \sum_{n=0}^{\infty} \langle \xi^n\rangle_M(-i)^n\frac{\lambda^n}{2^n n!},
\end{align}
where $\lambda$ is LF-distance. Besides the Mellin moments introduced in the main text, there is another commonly used definition as Gegenbauer moments:
\begin{align}
    \label{eq:Gegenbauer_moment}
    a_{n}^M = \frac{2(2n+3)}{3(n+1)(n+2)} \int_{0}^{1} C^{3/2}_{n}(2x-1) \phi_M(x) \, \mathrm{d}x,
\end{align}
The LCDA can be expanded in Gegenbauer moments as:
\begin{align}
    \label{eq:moment_expansion_Gegenbauer}
    {\cal I}_M(\lambda,\mu) = \sum_{n=0}^{\infty} a_n^M \mathcal{G}_n(\lambda),
\end{align}
where
\begin{align}
    \mathcal{G}_n(\lambda) = \frac{3(n+1)(n+2)}{2} (-i)^n \frac{j_{n+1}(\lambda/2)}{\lambda/2}.
\end{align}

Using the moment expansion of the LCDA in coordinate space, we can fit the moments from the short-distance behavior of the coordinate-space LCDA. To control excited-state contamination, we fit the moments using the LCDA obtained from the fixed-$t$ ratio $R(t,z,P_z)$. We use the Gegenbauer-moment expansion truncated at $a_2$ to extract the moments. The fit window used here is $\lambda \in [1,4]$. For the largest momentum, $P_z=2.27~\mathrm{GeV}$, the corresponding range is from $0.087~\mathrm{fm}$ to $0.348~\mathrm{fm}$, which lies in the short-distance region. We extract the moments at each lattice spacing and momentum.

The left panels of Figs.~\ref{fig:second_moments_pion_a06}--\ref{fig:first_moments_kaon_a06} show the $a_{2}^{\text{eff}}$ of $\pi$ and $K$ and the $a_{1}^{\text{eff}}$ of $K$, extracted at $a=0.057~\mathrm{fm}$ and $P_z$ from $0.45~\mathrm{GeV}$ to $2.27~\mathrm{GeV}$. As shown in the Figs.~\ref{fig:second_moments_pion_a06}--\ref{fig:first_moments_kaon_a06}, both $\pi$ and $K$ differ from the OPE results at small momentum. However, as the momentum increases, the plateau approaches the OPE results. The results at larger momenta, $P_z=1.36~\mathrm{GeV}$, $1.81~\mathrm{GeV}$, and $2.27~\mathrm{GeV}$, suffer from significant excited-state contamination, which becomes stronger as the momentum increases. Nevertheless, when $t$ is larger than $0.7~\mathrm{fm}$, the results with large momentum approach the plateau and are also close to the OPE results. For the first moment of kaon, the excited-state contamination is extremely large and mixed with the $P_z$ dependence. When $t$ is larger than $0.8~\mathrm{fm}$,  the large-momentum plateaus approach the OPE result. Thus we use a fit window with $t>0.7~\mathrm{fm}$ for the second moments and $t>0.8~\mathrm{fm}$ for the first moment.

\begin{figure}
    \centering
    \includegraphics[width=0.325\linewidth]{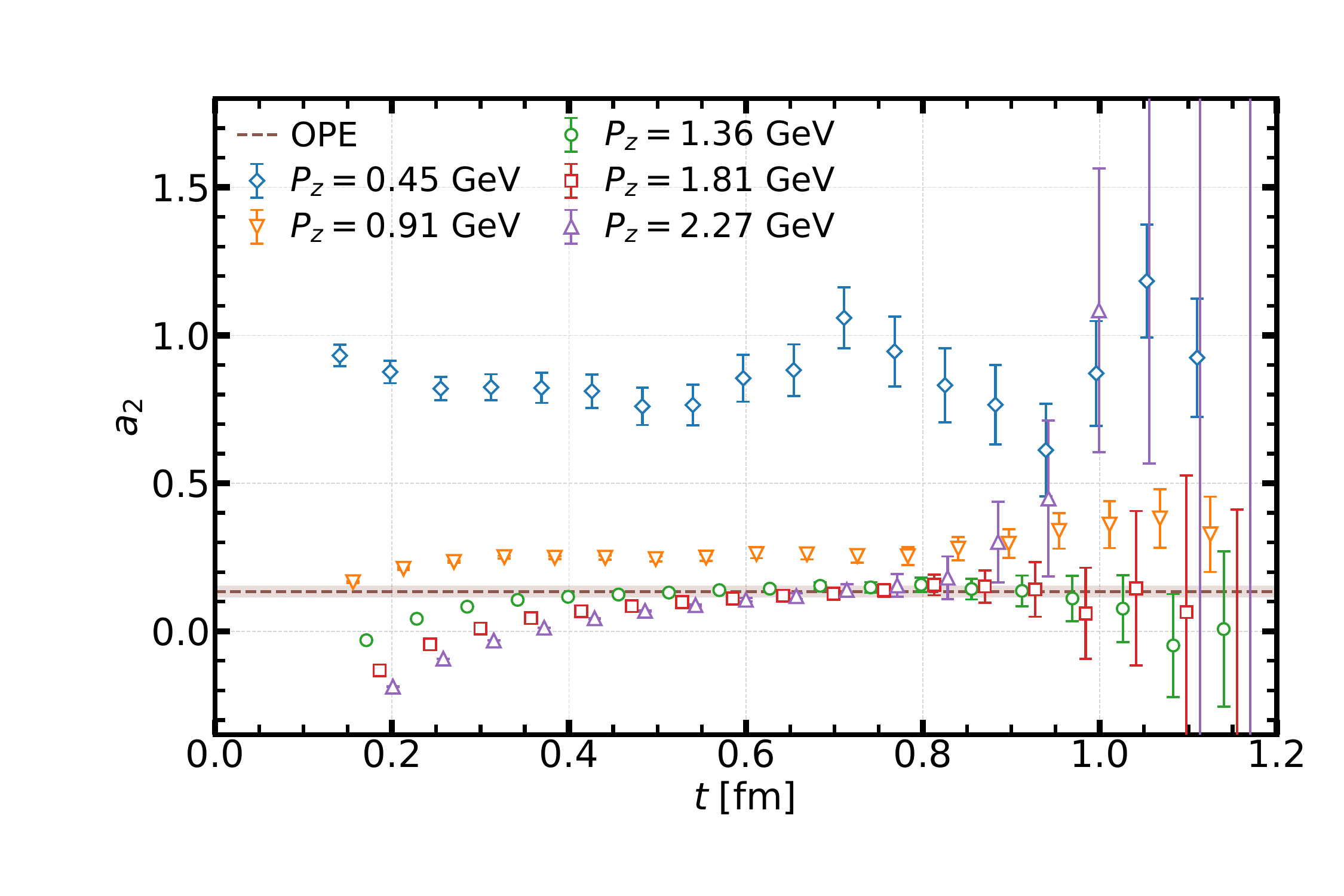}
    \includegraphics[width=0.325\linewidth]{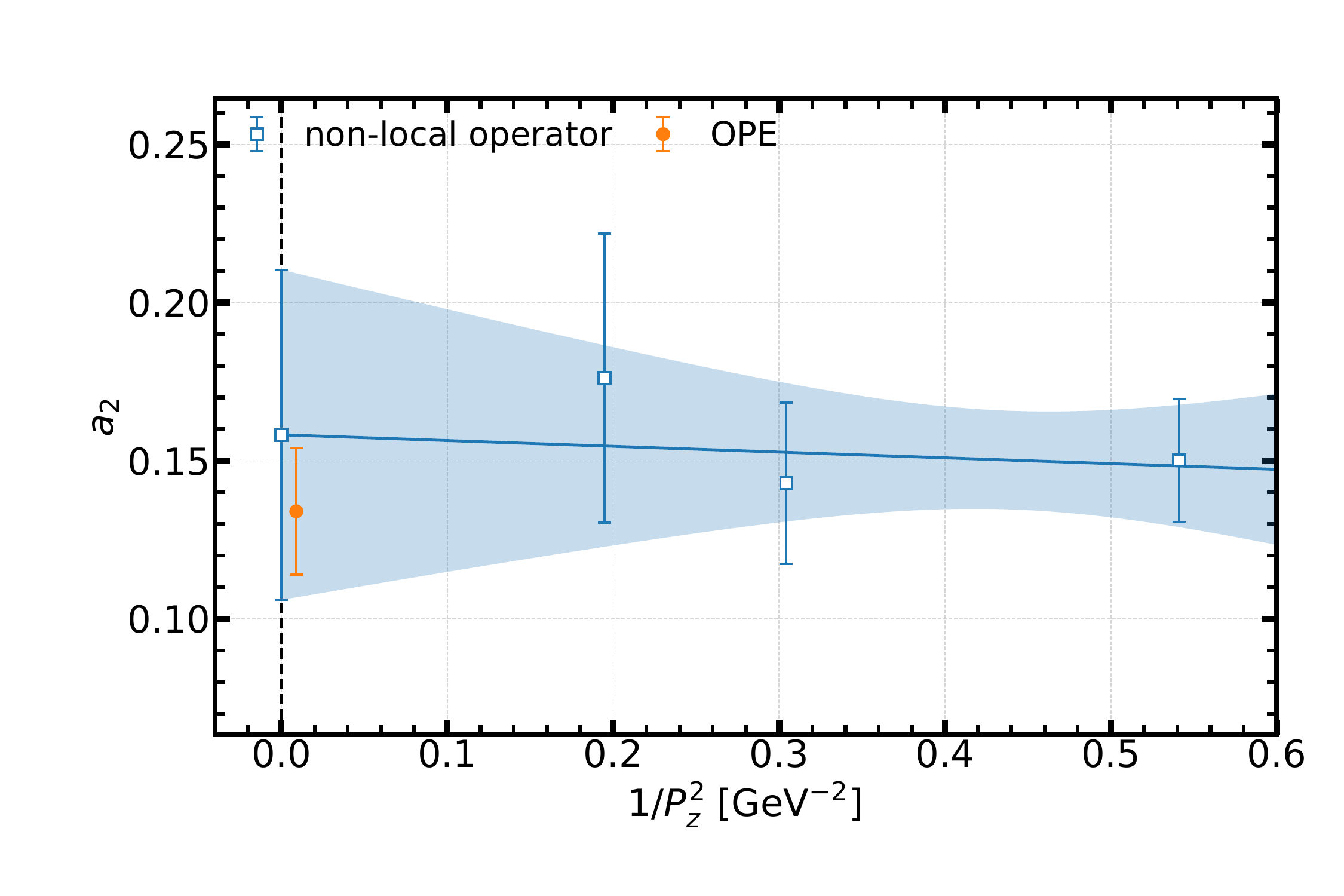}
    \includegraphics[width=0.325\linewidth]{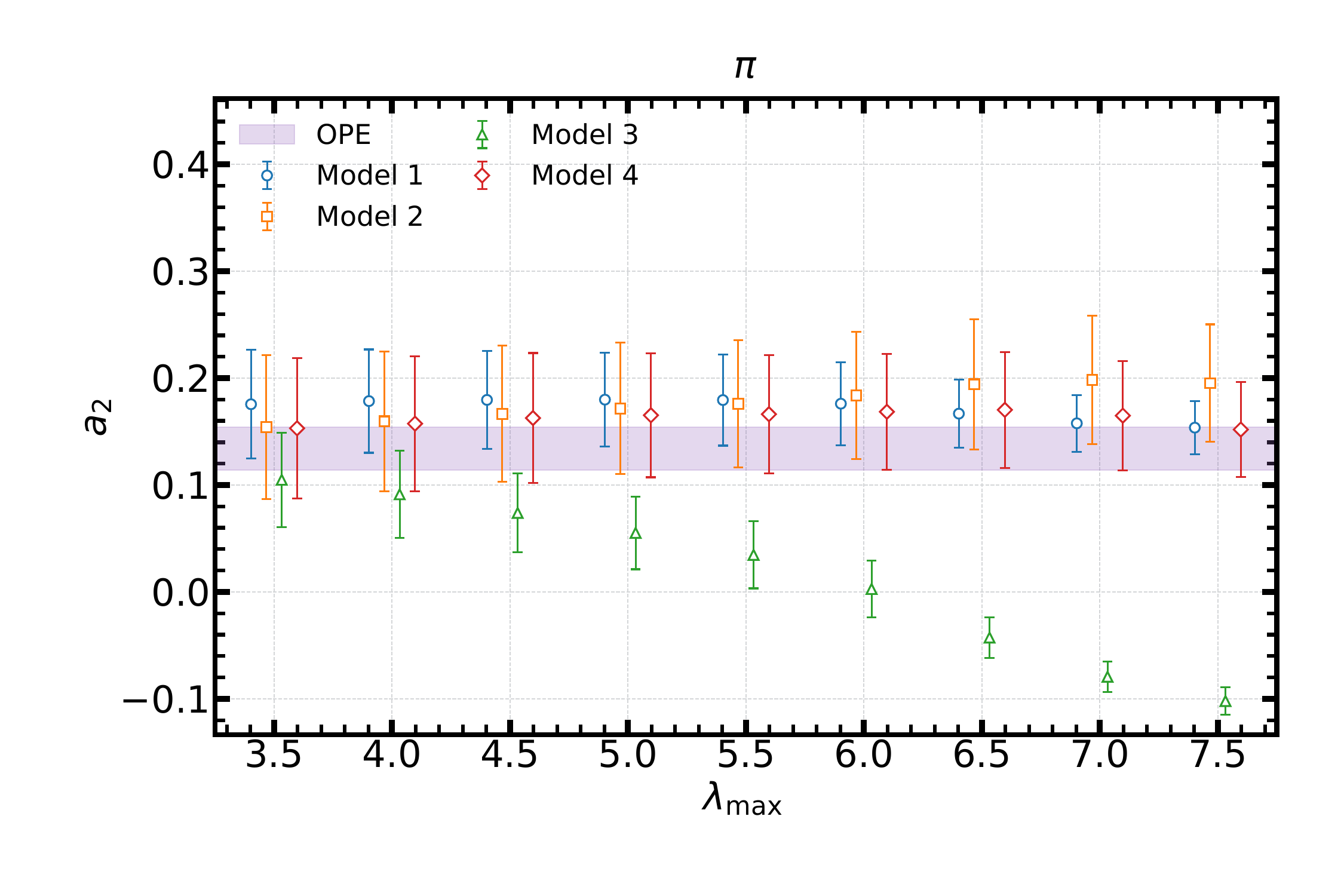}
    \caption{The fixed-$t$ dependence, $1/P_z^2$ dependence, and fit-window dependence of $a_{2,\pi}^{\text{eff}}$ at $a=0.057~\mathrm{fm}$. The left panel shows $a_{2,\pi}^{\text{eff}}$ extracted from the coordinate-space LCDA obtained using the fixed-$t$ ratio $R(t,z,P_z)$ with $P_z$ ranging from $0.45~\mathrm{GeV}$ to $2.27~\mathrm{GeV}$. The middle panel shows the $1/P_z^2$ dependence of $a_{2,\pi}^{\text{eff}}$ after ground-state extraction for $P_z=1.36~\mathrm{GeV}$, $1.81~\mathrm{GeV}$, and $2.27~\mathrm{GeV}$. The right panel shows the fit-window dependence of the moment fits using the coordinate-space LCDA at $P_z=2.27~\mathrm{GeV}$, with fit windows $[1,\lambda_{\max}]$. The labels model 1 and model 2 indicate that the Gegenbauer-moment expansion is truncated at $a_2$ and $a_4$, respectively. The labels model 3 and model 4 indicate that the Mellin-moment expansion is truncated at $\langle \xi^2 \rangle$ and $\langle \xi^4 \rangle$, respectively.}
    \label{fig:second_moments_pion_a06}
\end{figure}

\begin{figure}
    \centering
    \includegraphics[width=0.325\linewidth]{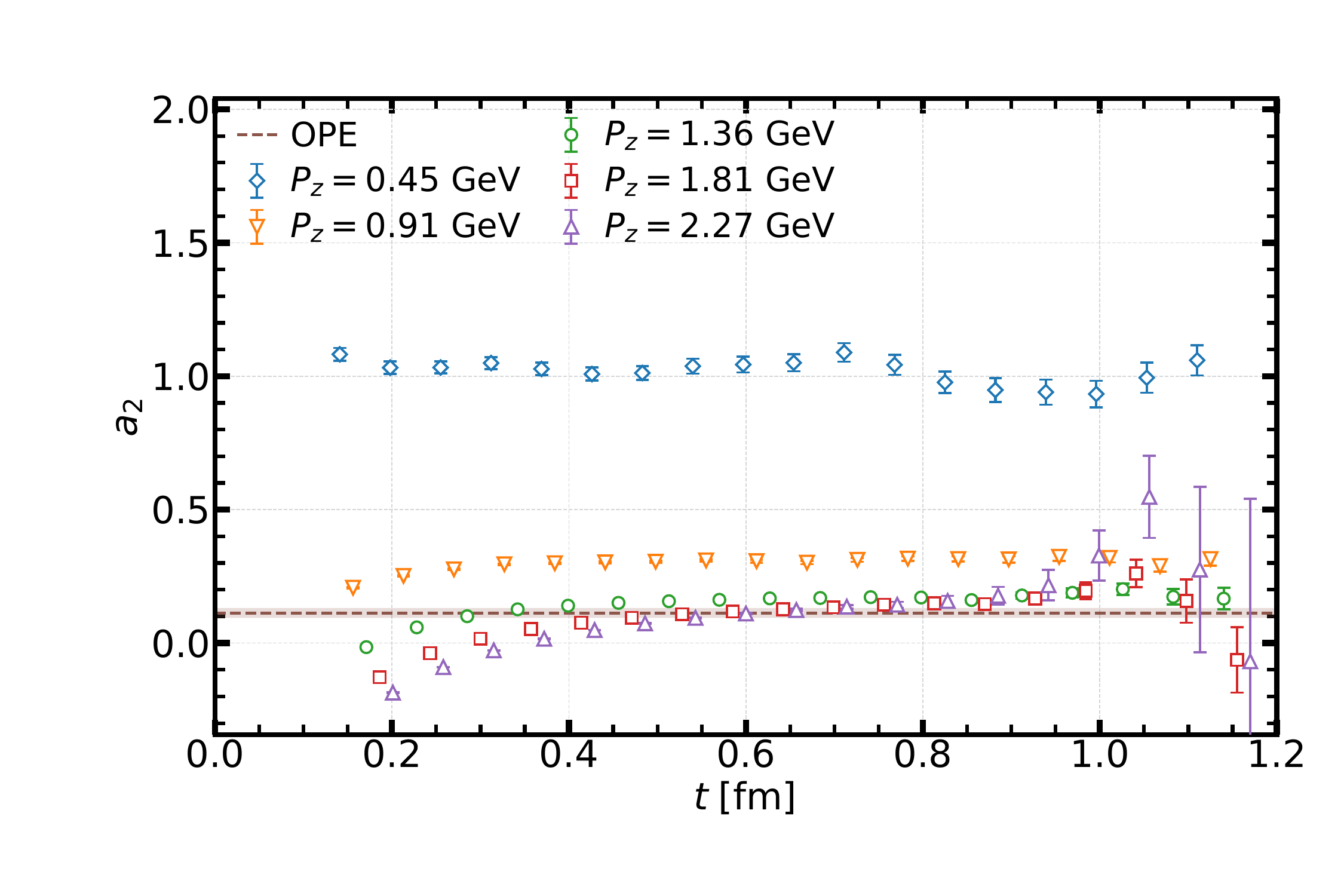}
    \includegraphics[width=0.325\linewidth]{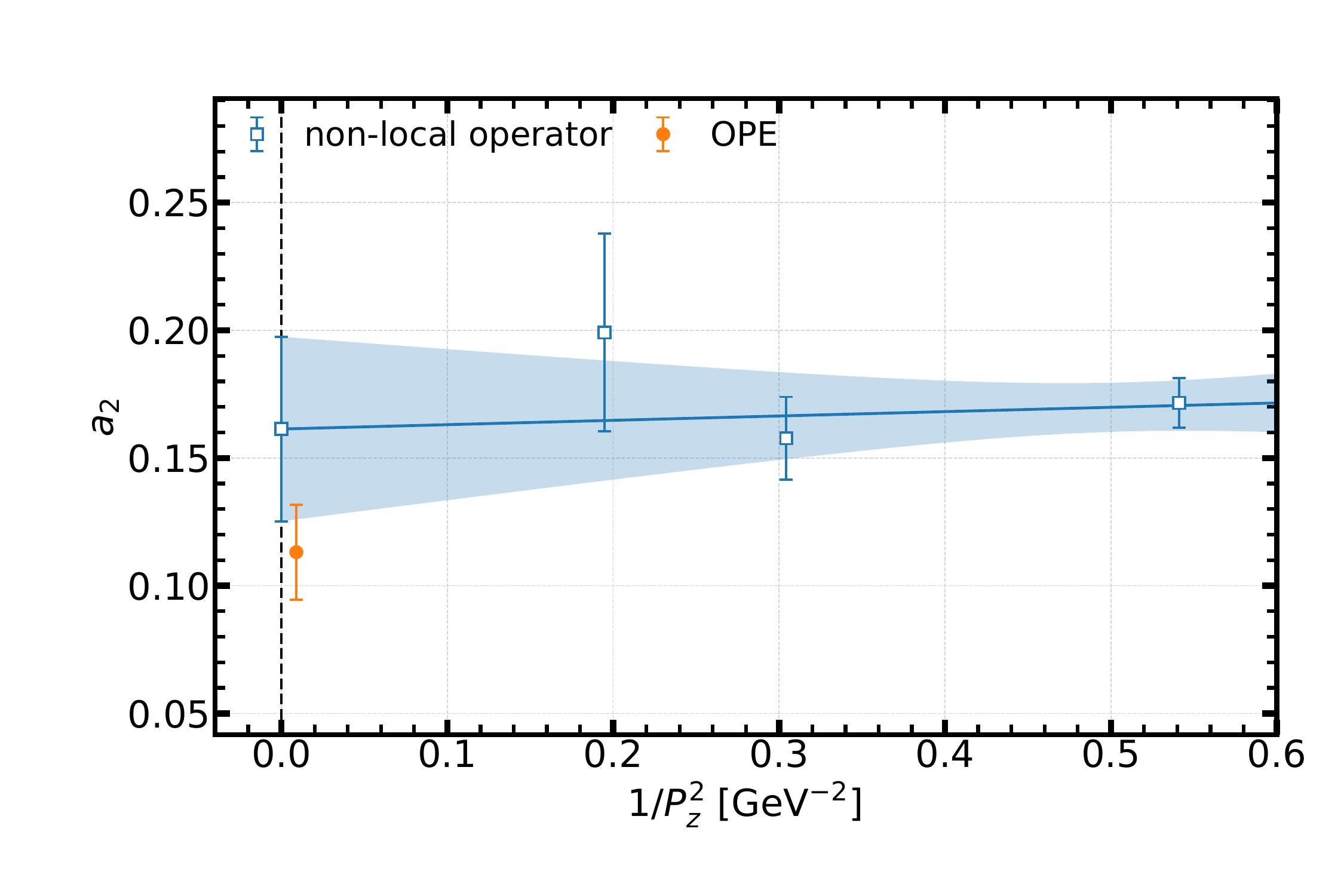}
    \includegraphics[width=0.325\linewidth]{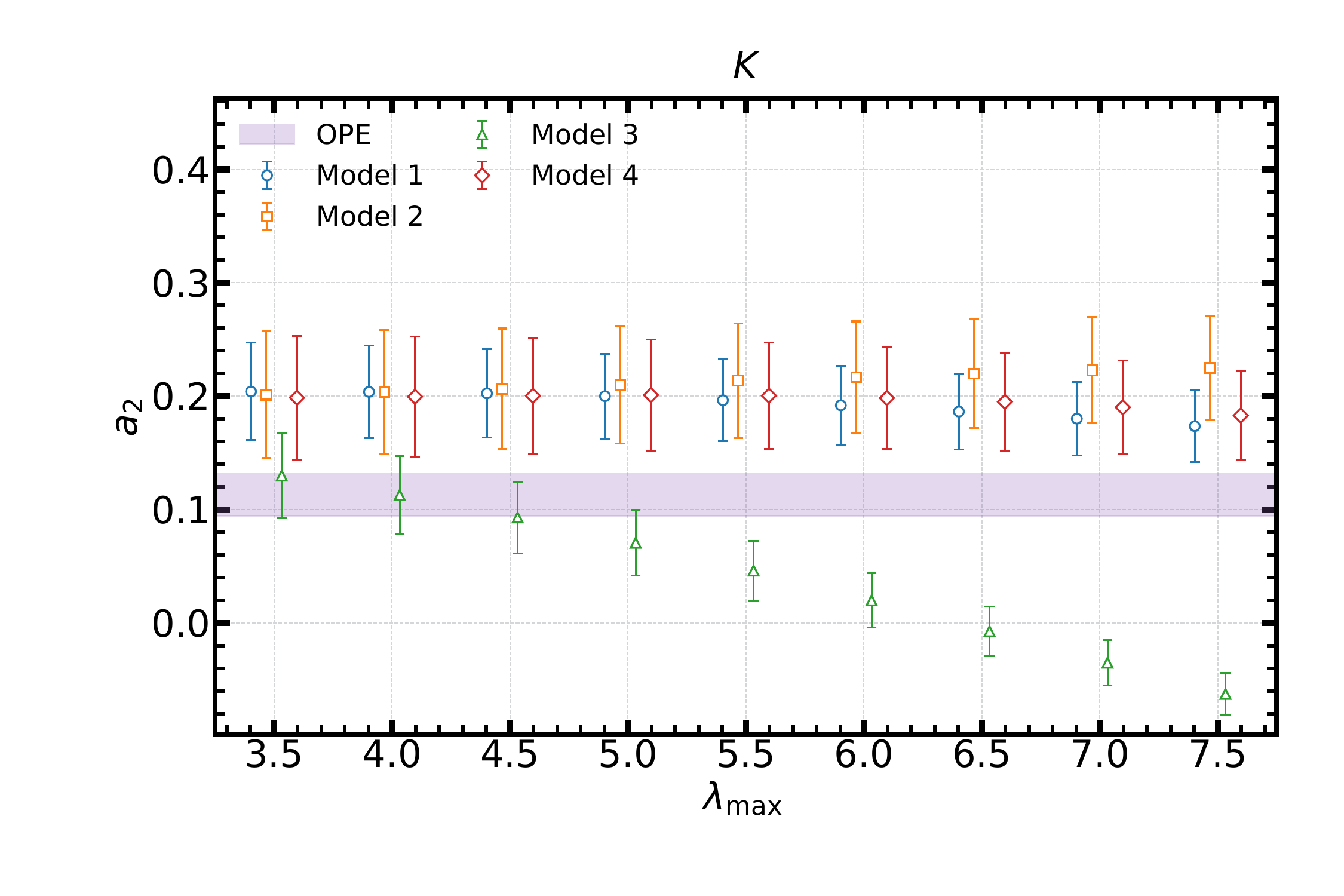}
    \caption{Similar to Fig.~\ref{fig:second_moments_pion_a06}, but for $a_{2,K}^{\mathrm{eff}}$.}
    \label{fig:second_moments_kaon_a06}
\end{figure}

\begin{figure}
    \centering
    \includegraphics[width=0.325\linewidth]{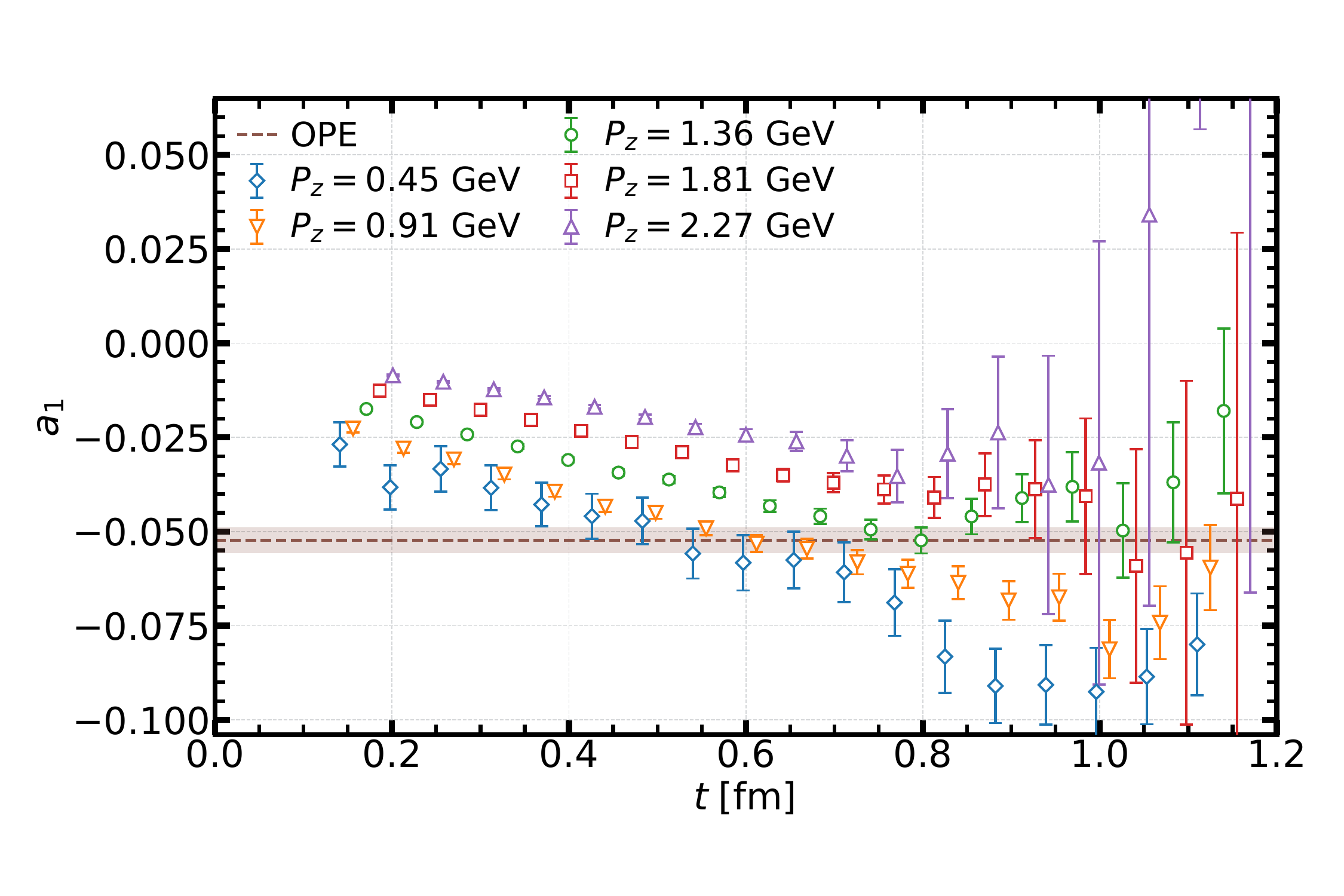}
    \includegraphics[width=0.325\linewidth]{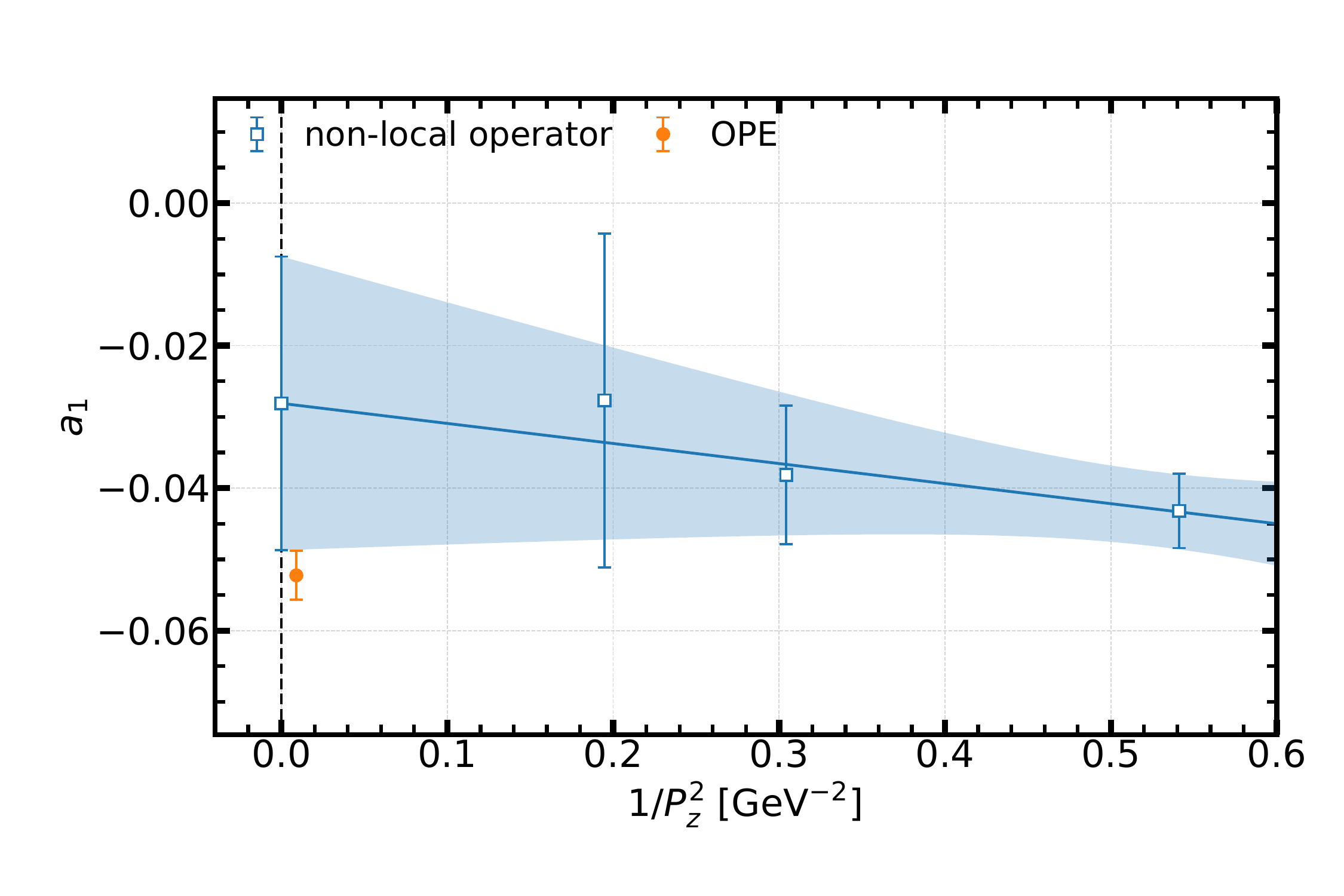}
    \includegraphics[width=0.325\linewidth]{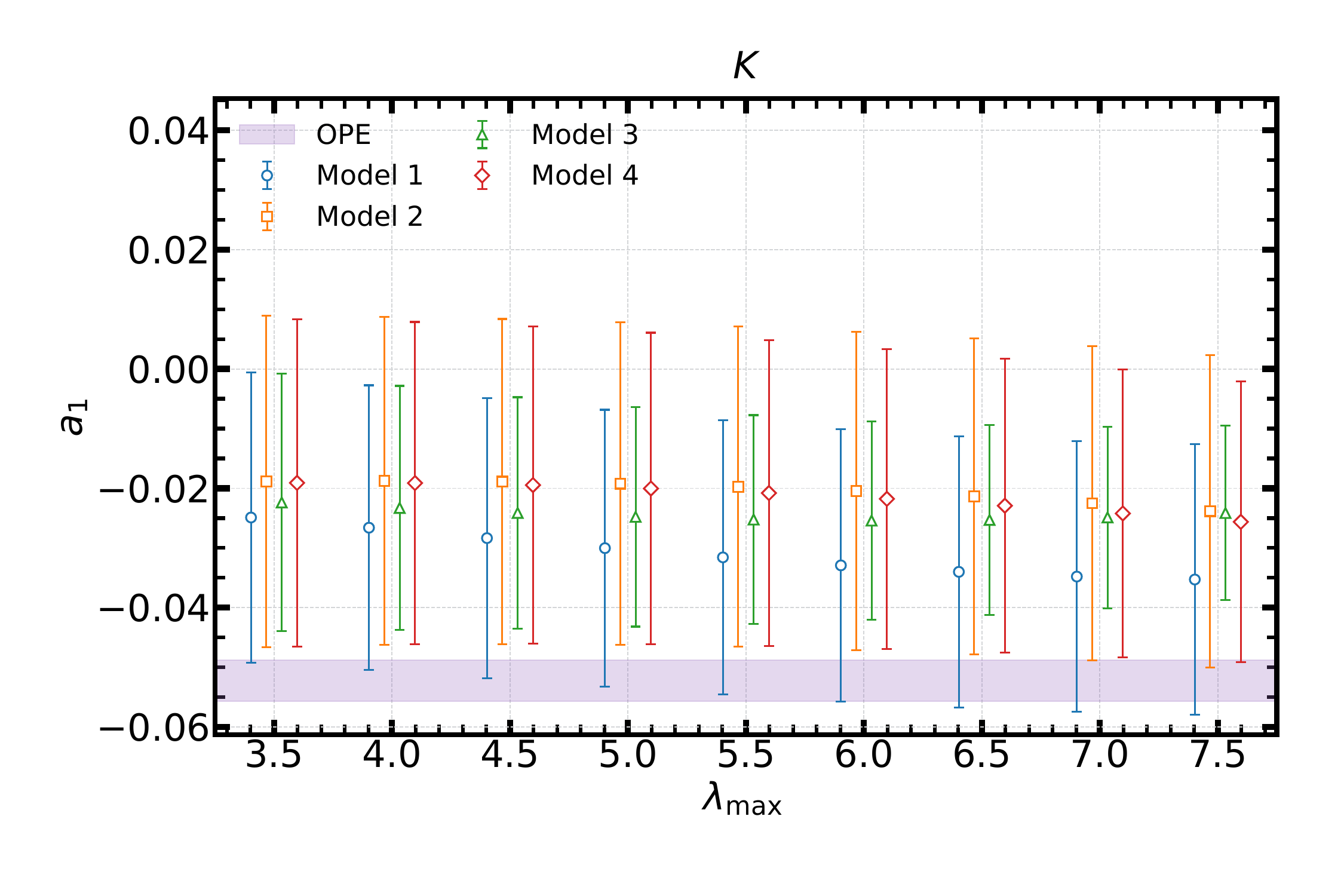}
    \caption{Similar to Fig.~\ref{fig:second_moments_pion_a06}, but for $a_{1,K}^{\mathrm{eff}}$. The right panel uses the odd moments through orders 1 and 3.}
    \label{fig:first_moments_kaon_a06}
\end{figure}

The middle panels of Figs.~\ref{fig:second_moments_pion_a06}--\ref{fig:first_moments_kaon_a06} present the $1/P_z^2$ dependence of the results after the plateau fit. After the plateau fit and the $1/P_z^2$ extrapolation, $a_{2,\pi}^{\mathrm{eff}}$, $a_{2,K}^{\mathrm{eff}}$, and $a_{1,K}^{\mathrm{eff}}$ are consistent with the OPE results. This indicates that if we carefully avoid the effects of excited-state contamination and the $P_z$ dependence, the moments obtained from the non-local LCDA can be consistent with the local OPE moments. These checks show that the precision of our nonlocal data allows excited-state contamination and finite-momentum effects to be resolved and controlled. The agreement with independently determined local OPE moments further supports the reliability of the nonlocal data and the resulting LCDA extraction.

Furthermore, we also use different fitting models to test the dependence on the fit window and the fitting model. The right panels of Figs.~\ref{fig:second_moments_pion_a06}--\ref{fig:first_moments_kaon_a06} show the fitting results obtained from the coordinate-space NNLO matrix elements on a06m130 at $P_z=2.27~\mathrm{GeV}$ using different fit windows $[1,\lambda_{\max}]$ and different fitting models. For the even moments, the labels model 1 and model 2 indicate that the expansion in Gegenbauer moments is truncated at $a_2$ and $a_4$, respectively. The labels model 3 and model 4 indicate that the expansion in Mellin moments is truncated at $\langle \xi^2 \rangle$ and $\langle \xi^4 \rangle$, respectively:
\begin{alignat*}{2}
    \text{Models 1, 2:}\quad &
    \sum_{n=0}^{n_{\max}} a_n^M \mathcal{G}_n(\lambda),
    \qquad & n_{\max} &= 2,4, \\
    \text{Models 3, 4:}\quad &
    \sum_{n=0}^{n_{\max}} \langle \xi^n\rangle_M
    (-i)^n\frac{\lambda^n}{2^n n!},
    \qquad & n_{\max} &= 2,4.
\end{alignat*}
The orders shown are for the even channel. The kaon first-moment fits retain odd orders through 1 and 3.
We can see that models 1, 2, and 4 are all consistent and insensitive to the fit window. For the even moments, model 3 shows a deviation at large $\lambda_{\max}$ because $\langle \xi^4 \rangle$ cannot be neglected in this fit range. On this basis, the higher-order fits are stable over the windows shown. For $a_2^K$, the central values from models 1, 2, and 4 at this finite momentum lie above the local OPE band.

\begin{table}[htbp]
    \centering
    \caption{Pion and Kaon Gegenbauer moments extracted from the momentum-space LCDA and the OPE method. The subscript 'tot' denotes the total error; 'st' denotes the statistical error; 'sys' denotes the systematic error.}
    \label{tab:moments}
    \par\vspace{12pt}
    \resizebox{\textwidth}{!}{%
    \begin{tabular}{llcccccc}
        \toprule
        & Method & \(a_1\) & \(a_2\) & \(a_3\)
        & \(a_4\) & \(a_5\) & \(a_6\) \\
        \midrule
        \multirow{2}{*}{Pion}
        & LaMET(non-local operator)
        & --
        & \mom{0.161}{66}{37}{54}
        & --
        & \mom{0.058}{29}{13}{26}
        & --
        & \mom{0.029}{18}{06}{17} \\
        & OPE(local operator)
        & --
        & \mom{0.134}{20}{14}{15}
        & -- & -- & -- & -- \\
        \midrule
        \multirow{2}{*}{Kaon}
        & LaMET(non-local operator)
        & \mom{-0.028}{26}{25}{08}
        & \mom{0.104}{51}{31}{41}
        & \mom{-0.004}{09}{08}{05}
        & \mom{0.033}{21}{06}{20}
        & \mom{-0.005}{03}{02}{02}
        & \mom{0.013}{22}{03}{22} \\
        & OPE(local operator)
        & \mom{-0.052}{03}{02}{03}
        & \mom{0.113}{19}{12}{14}
        & -- & -- & -- & -- \\
        \bottomrule
    \end{tabular}%
    }
\end{table}

\begin{figure}
    \centering
    \includegraphics[width=0.325\linewidth]{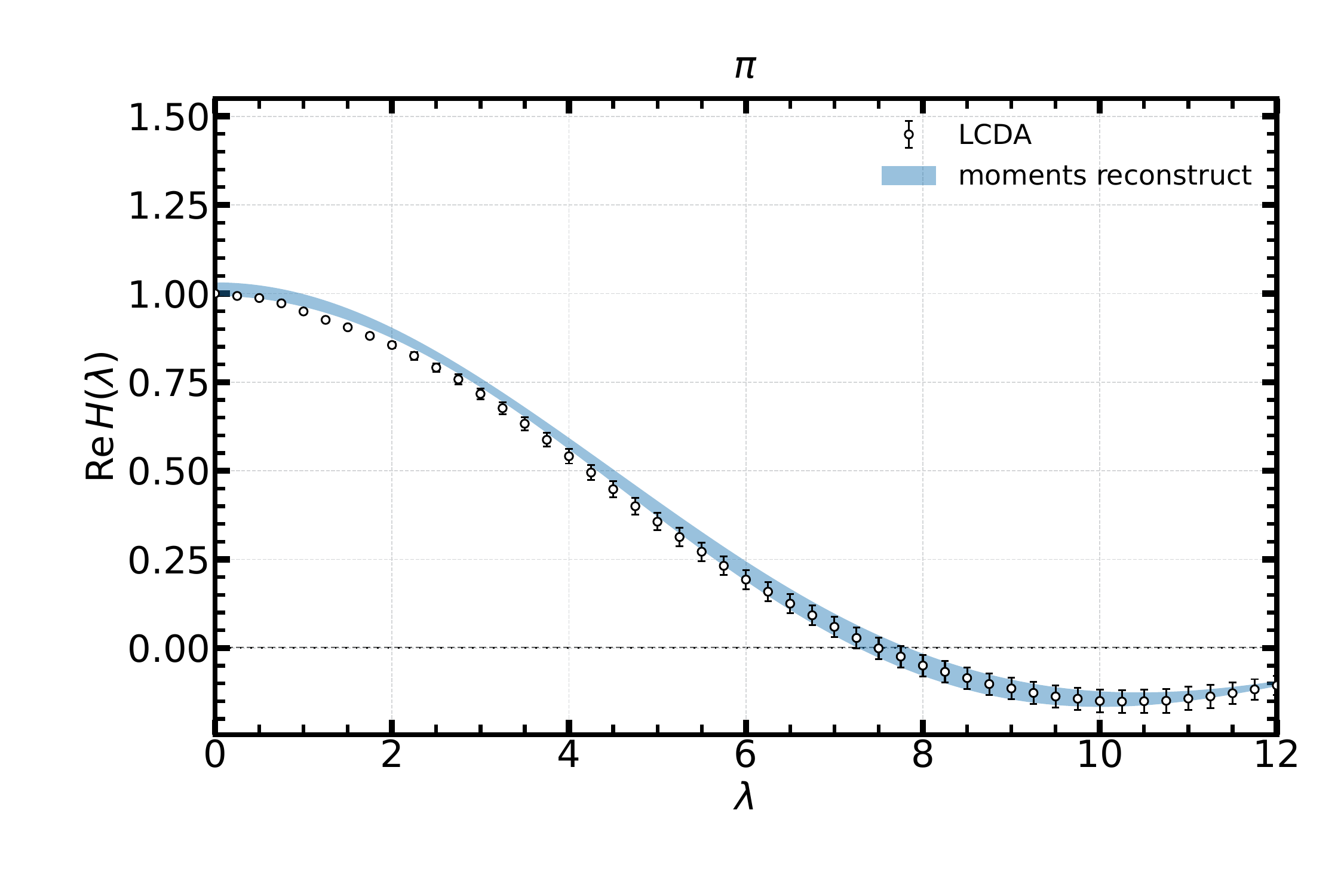}
    \includegraphics[width=0.325\linewidth]{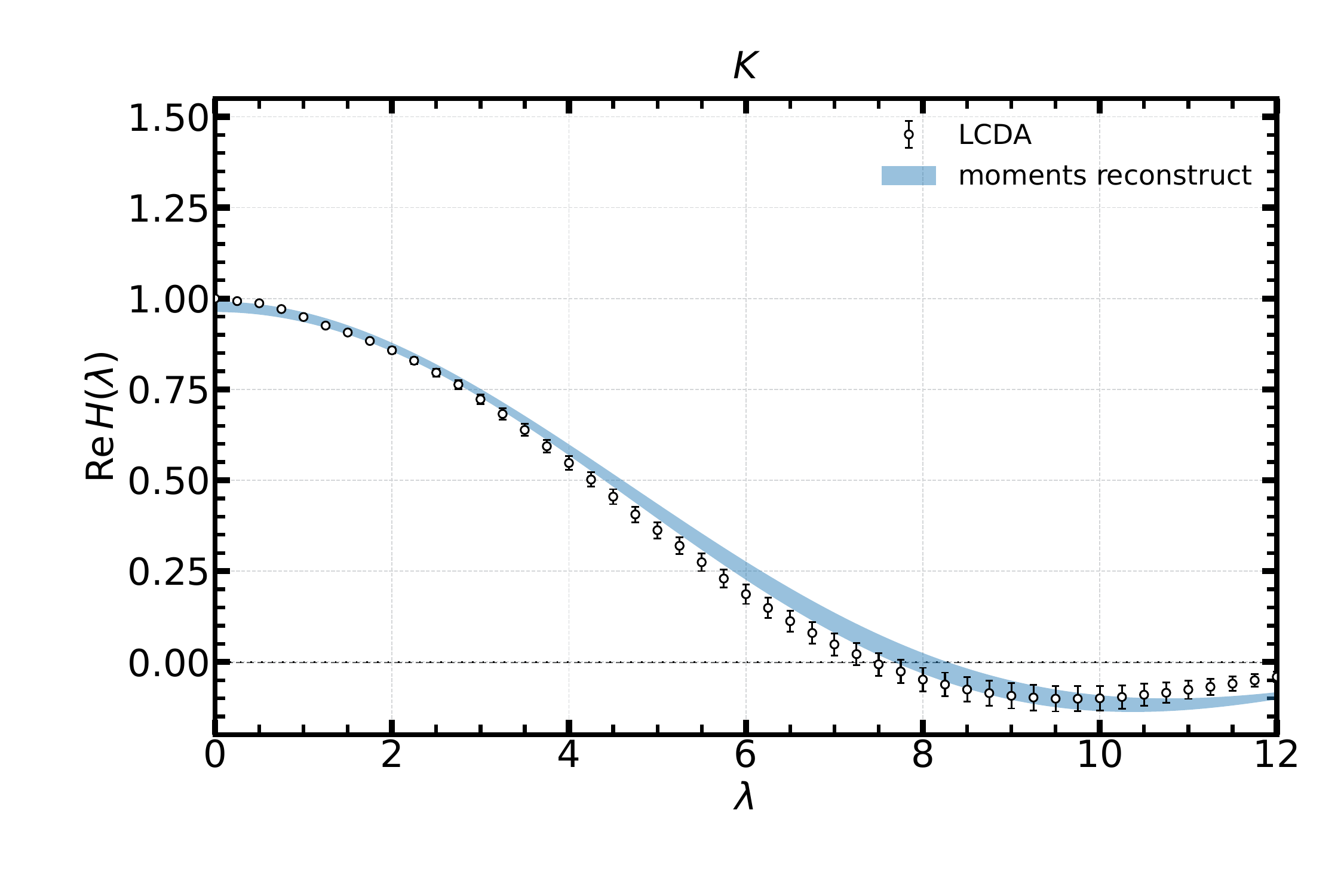}
    \includegraphics[width=0.325\linewidth]{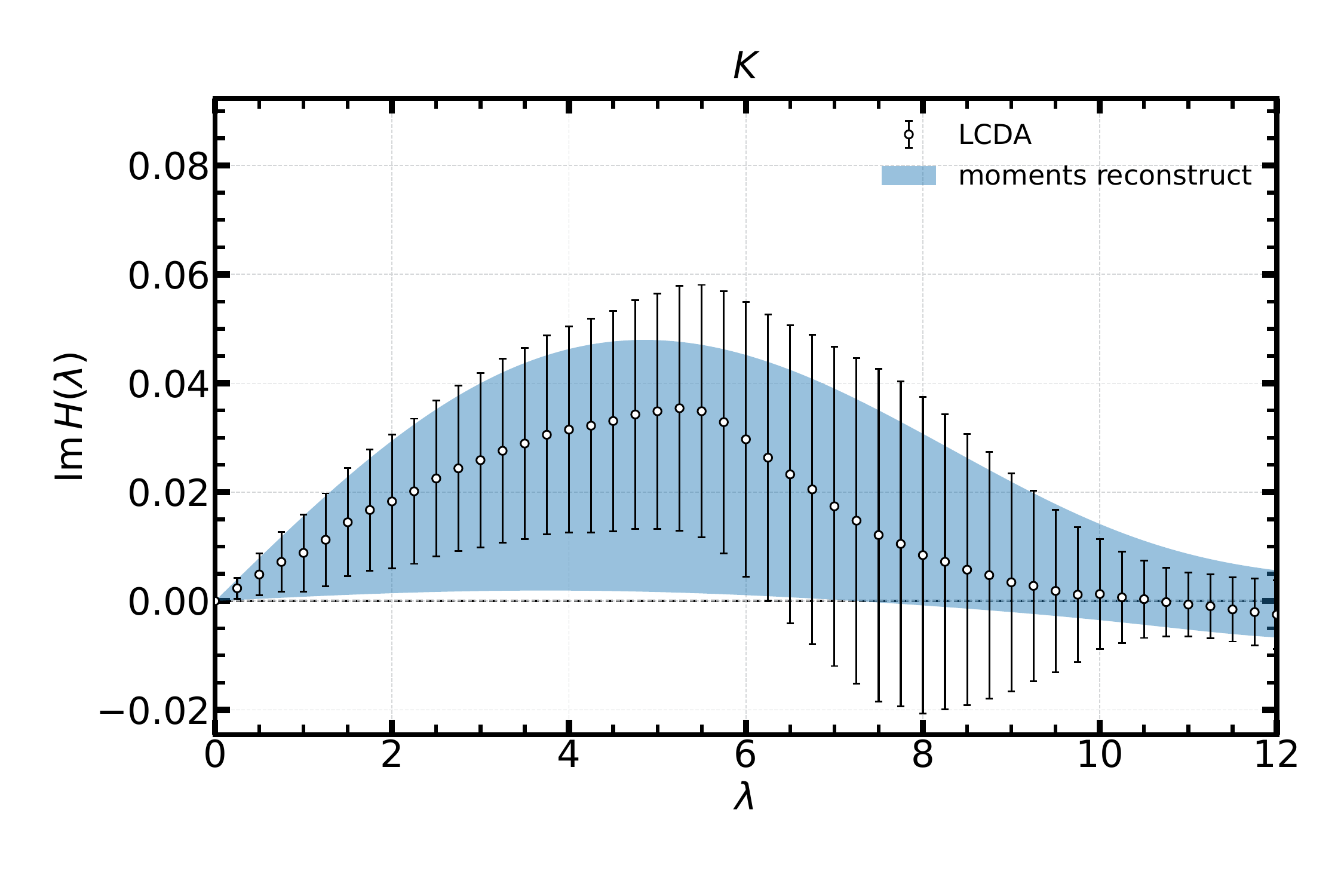}
    \caption{Comparison of the coordinate-space LCDAs with those reconstructed from the momentum-space moments: the real parts using $a_0,a_2,a_4,a_6$ and the imaginary parts using $a_1,a_3,a_5$. The left, middle, and right panels are for the real part of $\pi$, the real part of $K$, and the imaginary part of $K$, respectively.}
    \label{fig:comparsion_moments_reconstruct}
\end{figure}

In addition to the short-distance fits, we extract Gegenbauer moments
by integrating the final $x$-dependent LCDAs over the physical region
$0\leq x\leq1$ using Eq.~\ref{eq:Gegenbauer_moment}. We project the nonlocal LCDAs without rescaling them to unit integral. Their zeroth moments, $a_0^M=\int_0^1 dx\,\phi_M(x)$, are $a_0^\pi=1.012(41)$ and $a_0^K=0.977(30)$, with total uncertainties in parentheses. We project each systematic shift before combining the six contributions in quadrature.
These distributions are obtained from the coordinate-space results after Fourier transformation, momentum-space matching, and continuum and infinite-momentum extrapolations, with the large-distance continuation
described above.
Table~\ref{tab:moments} lists the extracted moments through $a_6$.
The low-order moments $a_2^\pi$, $a_1^K$, and $a_2^K$ agree with
the independent local OPE determinations within uncertainties.

Fig.~\ref{fig:comparsion_moments_reconstruct} compares the
lattice-determined coordinate-space LCDAs with those reconstructed
from these moments using Eq.~\ref{eq:moment_expansion_Gegenbauer}.
The real parts retain the even coefficients $a_0,a_2,a_4,a_6$,
while the kaon imaginary part uses $a_1,a_3,a_5$.
The reconstructed correlations reproduce the overall $\lambda$
dependence of the coordinate-space results over the range shown.
This agreement shows that the extracted moments preserve the
information constrained by the coordinate-space data after
restriction to the physical region and truncation of the Gegenbauer
expansion. It supports the reliability of both the momentum-space
reconstruction and the extracted moments.
Despite the enhanced sensitivity to power corrections near the
endpoints, the retained moments remain compatible with the
coordinate-space constraints at the present precision.

\subsubsection{Moments replacement}

Since the OPE method gives more accurate results, we can provide a more accurate result here by replacing $a_1$ and $a_2$ in the final results with the OPE results:
\begin{align}
    \phi_M^{\text{replaced}}(x) = \phi_M(x) + 6x(1 - x) \sum_{n=0}^{2} \left(a_{M}^{(n),\text{OPE}} - a_{M}^{(n),\text{LaMET}} \right) C^{\frac{3}{2}}_n(2x - 1).
\end{align}
This is equivalent to using $a_1$ and $a_2$ from the local OPE method together with all other moments from the LaMET LCDA to reconstruct the LCDA. We also replace $a_0$ with $1$ to ensure that the result is normalized. These results with additional constraints are provided for those who want more precise results for phenomenological studies; we do not use them as our final results of the LaMET LCDA.

Fig.~\ref{fig:comparsion_momentum_moment_replacement} shows a comparison between the original LCDA and the LCDA after moment replacement. After the moment replacement, the uncertainty is generally reduced in the interior, while the central value remains consistent with the original results. Table~\ref{tab:final-lcda-momentum-replaced} lists the central values with total, statistical and systematic uncertainties at the grid points in $0\leq x\leq 1$, with $\Delta x=0.04$ for the final pion and kaon LCDAs $\phi_\pi(x), \phi_K(x)$ and after replacing the moments with OPE results $\phi_\pi^{\text{replaced}}(x), \phi_K^{\text{replaced}}(x)$.

\begin{figure}
    \centering
    \includegraphics[width=0.48\linewidth]{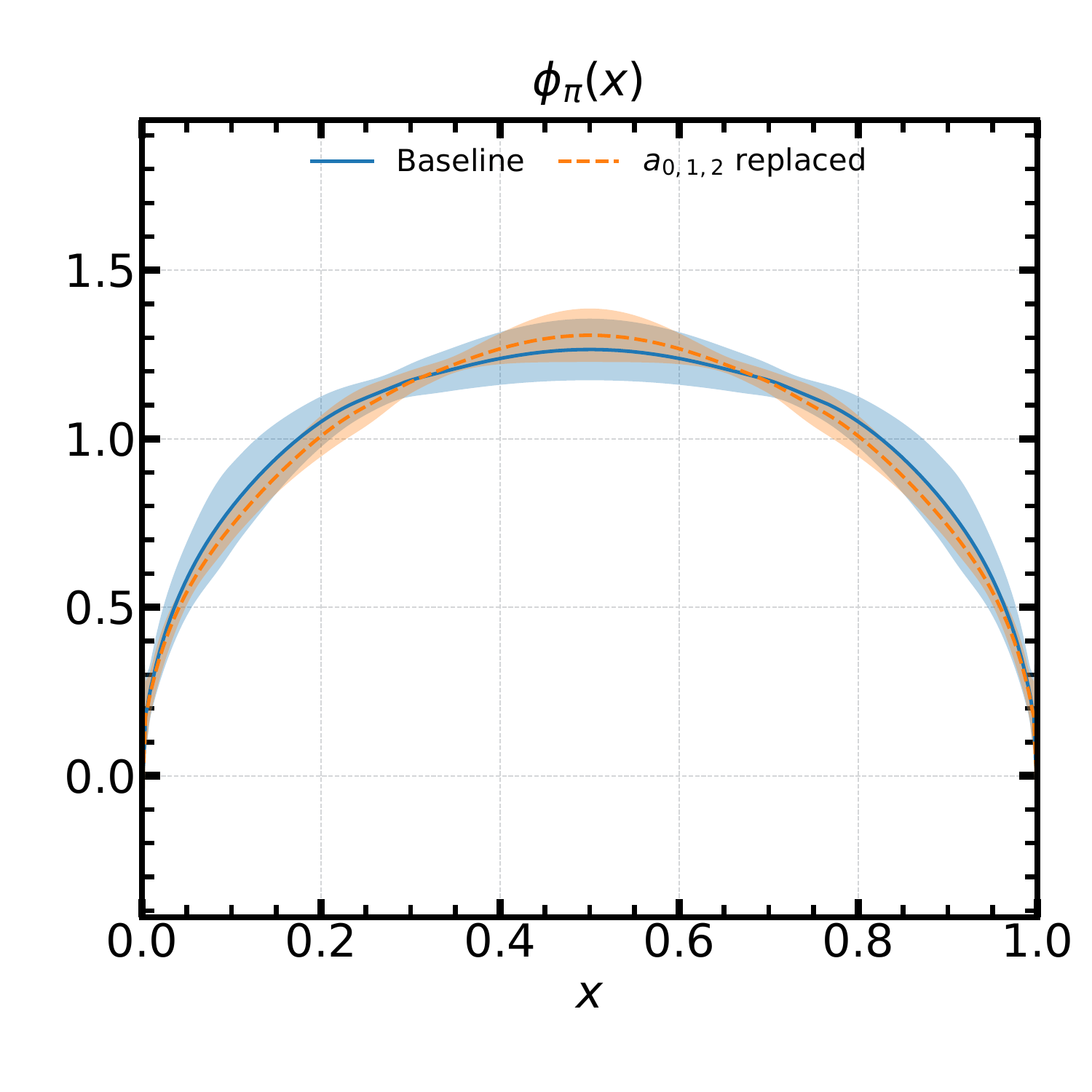}
    \includegraphics[width=0.48\linewidth]{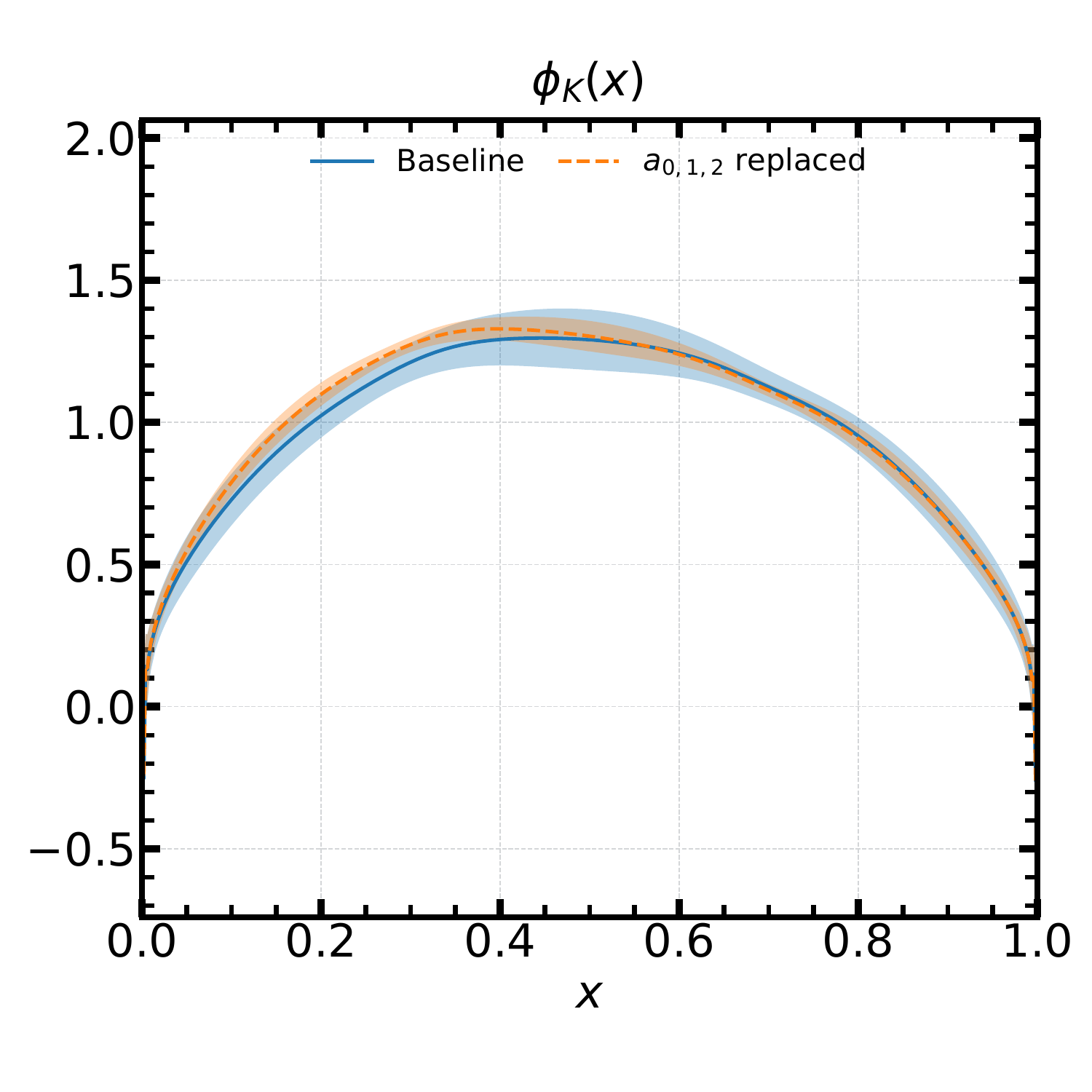}
    \caption{Comparison of the original LCDA and LCDA after moment replacement. $\phi_M(x)$ denotes the original result and $\phi_M^{\text{replaced}}(x)$ denotes the result after moment replacement, with $M=\pi,K$. The left panel is for $\pi$ and the right panel is for $K$.}
    \label{fig:comparsion_momentum_moment_replacement}
\end{figure}

\begin{table}[!h]
\centering
\small
\setlength{\tabcolsep}{10pt}
\renewcommand{\arraystretch}{0.92}
\caption{For the final pion/kaon LCDAs $\phi_\pi(x)$, $\phi_K(x)$, together with their OPE-replaced counterparts $\phi_\pi^{\text{replaced}}(x)$, $\phi_K^{\text{replaced}}(x)$, we list the central values along with the total/statistical/systematic uncertainties at the grid points $0\leq x\leq 1$ with $\Delta x=0.04$. For the OPE-replaced distributions, the replica error includes the local-input uncertainty.}
\label{tab:final-lcda-momentum-replaced}
\resizebox{.98\linewidth}{!}{\begin{tabular}{@{}rcccc@{}}
\hline
$x$ & $\phi_\pi(x)$ & $\phi_\pi^{\mathrm{replaced}}(x)$
    & $\phi_K(x)$ & $\phi_K^{\mathrm{replaced}}(x)$ \\
\hline
0.000 & \mom{-0.02}{24}{09}{22} & \mom{-0.02}{24}{09}{22} & \mom{-0.20}{33}{05}{32} & \mom{-0.20}{33}{05}{32} \\
0.040 & \mom{0.52}{10}{07}{08} & \mom{0.492}{45}{33}{31} & \mom{0.456}{84}{57}{61} & \mom{0.488}{46}{33}{32} \\
0.080 & \mom{0.72}{13}{07}{11} & \mom{0.672}{44}{34}{27} & \mom{0.649}{91}{67}{62} & \mom{0.702}{45}{34}{30} \\
0.120 & \mom{0.86}{12}{06}{10} & \mom{0.804}{47}{38}{28} & \mom{0.799}{89}{68}{57} & \mom{0.866}{46}{35}{30} \\
0.160 & \mom{0.967}{98}{53}{82} & \mom{0.914}{52}{38}{36} & \mom{0.922}{84}{64}{55} & \mom{0.996}{45}{33}{31} \\
0.200 & \mom{1.051}{75}{38}{65} & \mom{1.008}{61}{34}{50} & \mom{1.023}{78}{57}{53} & \mom{1.099}{41}{28}{30} \\
0.240 & \mom{1.110}{54}{25}{48} & \mom{1.081}{61}{27}{55} & \mom{1.108}{70}{49}{49} & \mom{1.180}{33}{21}{25} \\
0.280 & \mom{1.154}{44}{21}{38} & \mom{1.141}{44}{16}{40} & \mom{1.180}{66}{44}{49} & \mom{1.246}{26}{17}{20} \\
0.320 & \mom{1.188}{56}{27}{48} & \mom{1.191}{28}{16}{23} & \mom{1.238}{72}{42}{58} & \mom{1.295}{29}{21}{19} \\
0.360 & \mom{1.215}{67}{35}{57} & \mom{1.232}{27}{26}{09} & \mom{1.274}{81}{44}{68} & \mom{1.322}{35}{28}{21} \\
0.400 & \mom{1.238}{78}{42}{66} & \mom{1.267}{46}{37}{27} & \mom{1.291}{91}{48}{78} & \mom{1.329}{41}{35}{21} \\
0.440 & \mom{1.255}{86}{46}{73} & \mom{1.292}{66}{46}{47} & \mom{1.30}{10}{05}{09} & \mom{1.323}{48}{40}{26} \\
0.480 & \mom{1.264}{91}{49}{77} & \mom{1.305}{78}{52}{58} & \mom{1.29}{11}{05}{09} & \mom{1.311}{53}{43}{30} \\
0.520 & \mom{1.264}{91}{49}{77} & \mom{1.305}{78}{52}{58} & \mom{1.29}{11}{05}{09} & \mom{1.294}{53}{43}{31} \\
0.560 & \mom{1.255}{86}{46}{73} & \mom{1.292}{66}{46}{47} & \mom{1.269}{98}{51}{83} & \mom{1.270}{48}{40}{26} \\
0.600 & \mom{1.238}{78}{42}{66} & \mom{1.267}{46}{37}{27} & \mom{1.244}{86}{48}{71} & \mom{1.239}{40}{35}{20} \\
0.640 & \mom{1.215}{67}{35}{57} & \mom{1.232}{27}{26}{09} & \mom{1.204}{73}{44}{57} & \mom{1.195}{32}{28}{14} \\
0.680 & \mom{1.188}{56}{27}{48} & \mom{1.191}{28}{16}{23} & \mom{1.152}{62}{44}{44} & \mom{1.141}{24}{21}{11} \\
0.720 & \mom{1.154}{44}{21}{38} & \mom{1.141}{44}{16}{40} & \mom{1.096}{56}{46}{32} & \mom{1.084}{23}{17}{15} \\
0.760 & \mom{1.110}{54}{25}{48} & \mom{1.081}{61}{27}{55} & \mom{1.033}{56}{50}{26} & \mom{1.022}{31}{20}{23} \\
0.800 & \mom{1.051}{75}{38}{65} & \mom{1.008}{61}{34}{50} & \mom{0.952}{65}{55}{33} & \mom{0.943}{39}{27}{29} \\
0.840 & \mom{0.967}{98}{53}{82} & \mom{0.914}{52}{38}{36} & \mom{0.850}{75}{60}{44} & \mom{0.844}{44}{33}{30} \\
0.880 & \mom{0.86}{12}{06}{10} & \mom{0.804}{47}{38}{28} & \mom{0.726}{82}{62}{54} & \mom{0.723}{45}{35}{28} \\
0.920 & \mom{0.72}{13}{07}{11} & \mom{0.672}{44}{34}{27} & \mom{0.579}{86}{60}{61} & \mom{0.578}{43}{34}{27} \\
0.960 & \mom{0.52}{10}{07}{08} & \mom{0.492}{45}{33}{31} & \mom{0.397}{81}{52}{62} & \mom{0.398}{43}{32}{28} \\
1.000 & \mom{-0.02}{24}{09}{22} & \mom{-0.02}{24}{09}{22} & \mom{-0.20}{31}{05}{30} & \mom{-0.20}{31}{05}{30} \\
\hline
\end{tabular}}
\end{table}

\clearpage

\subsection{Phenomenological implications and discussion}
\label{sec:sm_phenomenology}

We evaluate the charged-pion and charged-kaon electromagnetic
form factors using our moment-replaced LCDAs and the Gegenbauer moments
projected from them as nonperturbative input to the
collinear-factorization calculations of
Refs.~\cite{Chen:2023byr,Chen:2024oem,Ji:2024iak}.
The pion calculation includes the corrections in the published
erratum to Ref.~\cite{Chen:2023byr}.
Figs.~\ref{fig:form_factors_combined}--\ref{fig:form_factor_time_like_a6_fullx}
show the resulting predictions through NNLO in the space-like
and time-like regions.
Following the conventions of these references, $Q^2$ denotes
the positive momentum-transfer squared in the space-like
region and the invariant mass squared in the
time-like region, where the modulus of the form factor is shown.
All predictions use $\mu_R=\mu_F=Q$.
The bands propagate the uncertainties of the LCDA inputs;
the direct-convolution band also includes the endpoint-treatment
uncertainty described below. 
The comparisons below concern large momentum transfer,
where the leading-twist collinear description is applicable;
the low-$Q^2$ data and the time-like resonance region are
shown for context.

Fig.~\ref{fig:form_factors_combined} compares predictions
obtained with our Gegenbauer moments from the local OPE for $a_2^\pi$ and $a_1^K,a_2^K$ and from LaMET for higher orders, the RQCD
input~\cite{RQCD:2019osh}, and the LPC22
input~\cite{LatticeParton:2022zqc}.
The reconstructions use the coefficients in
Table~\ref{tab:moments_result}, retaining moments through
$a_6$, $a_2$, and $a_4$, respectively.
Using common hard-scattering kernels and scales makes the effect
of the different LCDA inputs explicit.
Our predictions improve the description of the large-$Q^2$ data
relative to RQCD in both time-like channels and in the space-like
kaon channel. The pion predictions also have smaller LCDA-input
uncertainties than LPC22, as illustrated by the time-like comparison
in the main text.
The sparse space-like pion data at large $Q^2$ provide a less
stringent comparison, while the time-like kaon prediction still
underestimates part of the measured range.

\begin{figure}
    \centering
    \includegraphics[width=0.96\linewidth]{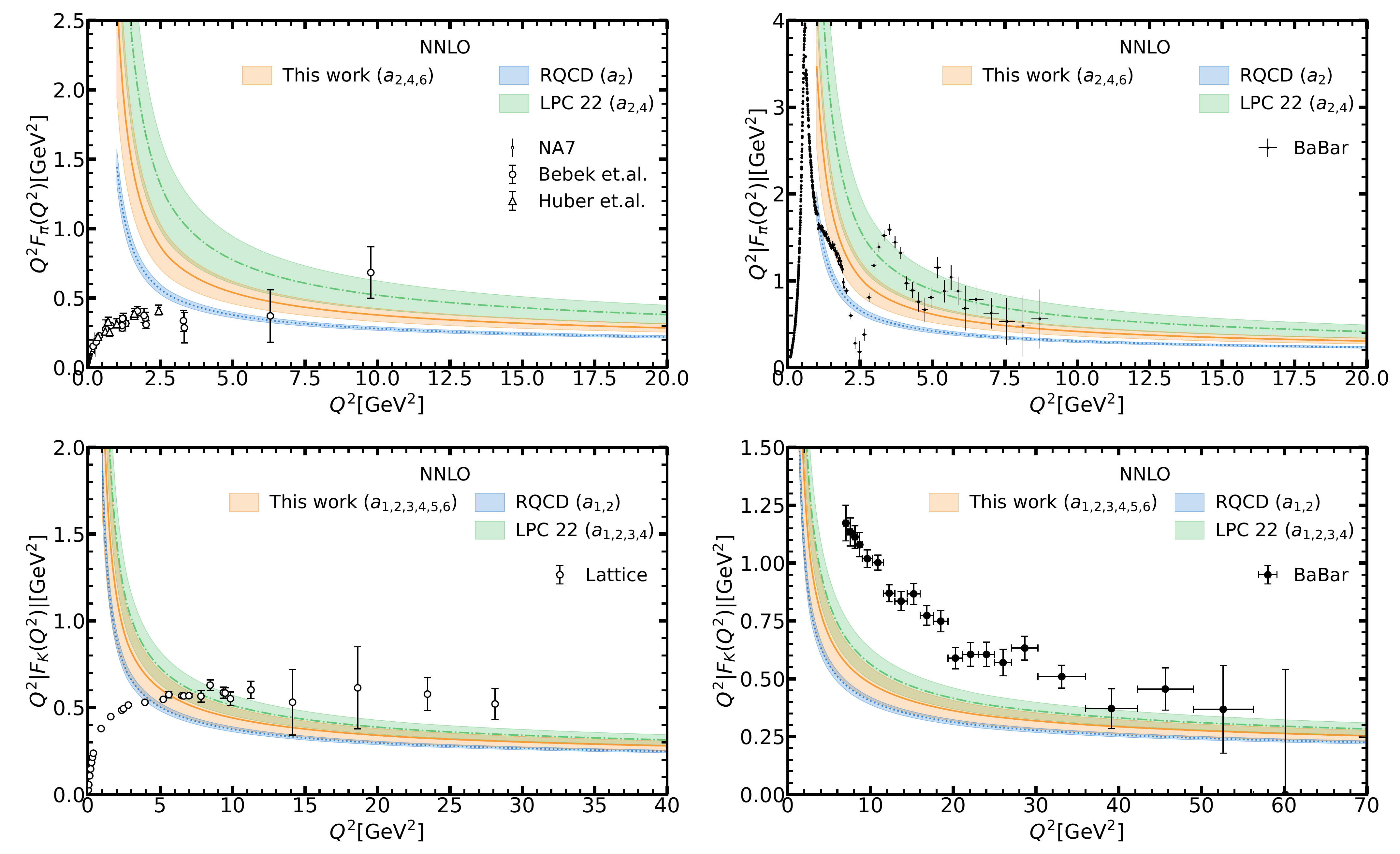}
    \caption{Pion (upper row) and kaon (lower row)
    electromagnetic form factors in the space-like (left) and
    time-like (right) regions, shown as $Q^2|F_M(Q^2)|$.
    Orange, blue, and green bands use our moment-replaced, RQCD,
    and LPC22 Gegenbauer inputs, truncated at $a_6$, $a_2$,
    and $a_4$, respectively; the kaon inputs include odd moments.
    All predictions use the NNLO kernels of
    Refs.~\cite{Chen:2023byr,Chen:2024oem,Ji:2024iak}, including the pion
    erratum, with $\mu_R=\mu_F=Q$.
    Bands propagate the retained-moment uncertainties and do not
    include Gegenbauer-truncation or perturbative scale uncertainties.
    Space-like pion data are from NA7 (squares)~\cite{NA7:1986vav},
    Bebek et al. (circles)~\cite{Bebek:1977pe}, and
    Huber et al. (triangles)~\cite{JeffersonLab:2008jve}.
    Space-like kaon points are direct lattice-QCD results of
    Ding et al.~\cite{Ding:2024lfj}; time-like pion and kaon
    data are from BaBar~\cite{BaBar:2012bdw,BaBar:2015lgl}.}
    \label{fig:form_factors_combined}
\end{figure}

Fig.~\ref{fig:form_factors_nnlo_moment_truncation_combined}
examines the Gegenbauer truncation using our own LCDA input
throughout, with the hard-scattering kernels fixed at NNLO.
Predictions retaining moments only through $a_2$ deviate
markedly from the data, particularly in the kaon channels.
Including moments through $a_4$ and then $a_6$ progressively
raises the predictions and improves the description at larger
$Q^2$. The change from $a_4$ to $a_6$ remains visible.
Although this comparison is limited to NNLO and by the precision
of the available data, it shows that the lowest moments alone
are insufficient for a reliable phenomenological description.
The narrower bands at lower truncation orders reflect only
the uncertainties of the retained moments; they do not account
for the omitted shape information.
This motivates a comparison with a direct convolution of the
numerical $x$-dependent LCDA.

\begin{figure}
    \centering
    \includegraphics[width=0.96\linewidth]{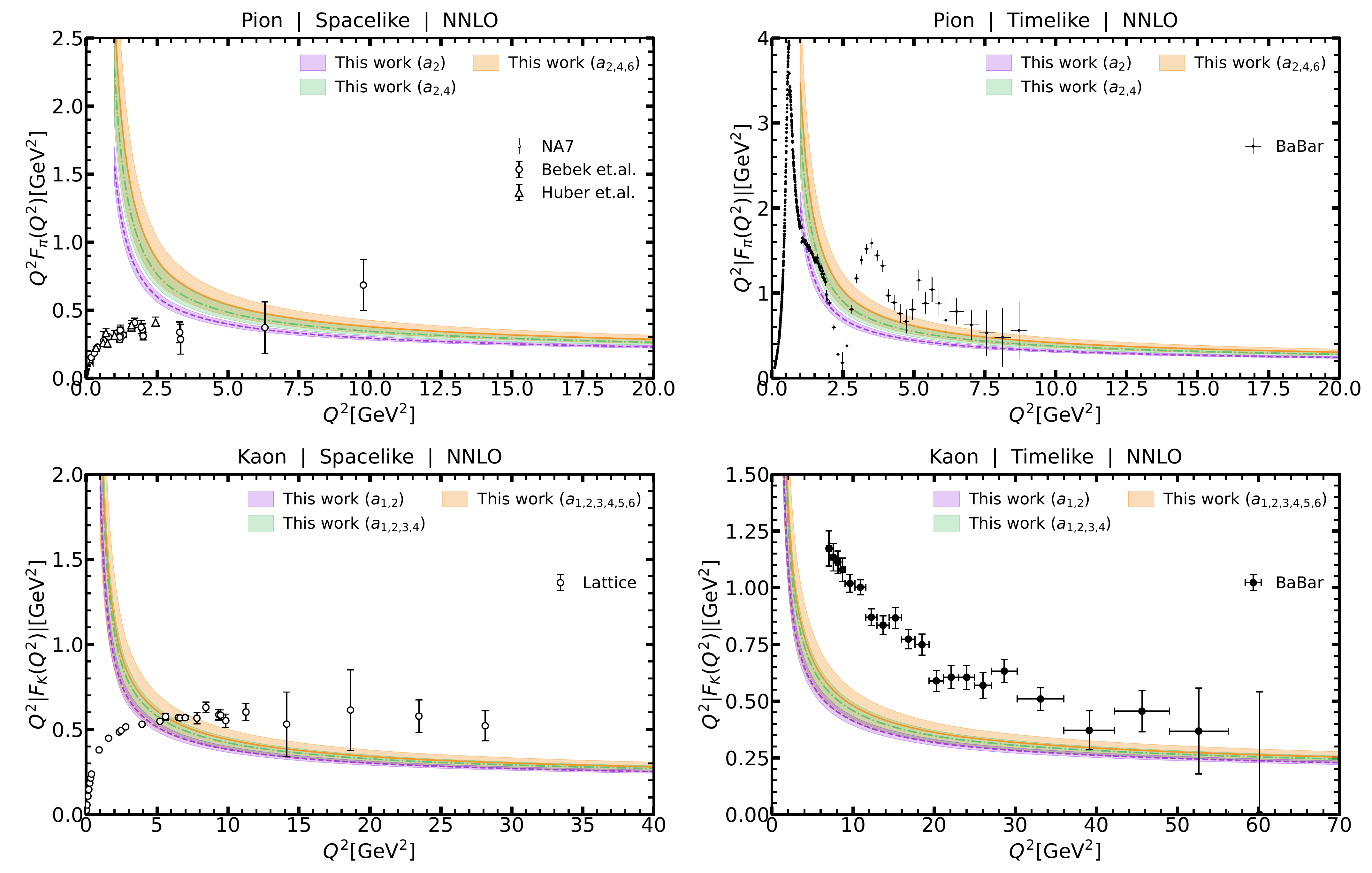}
    \caption{Effect of Gegenbauer truncation on the pion and kaon
    form factors using our moment-replaced LCDA input. Purple, green, and orange bands retain moments through
    $a_2$, $a_4$, and $a_6$, respectively, including odd moments
    for the kaon.
    The panel layout, data, NNLO setup, and uncertainty prescription
    are as in Fig.~\ref{fig:form_factors_combined}.}
    \label{fig:form_factors_nnlo_moment_truncation_combined}
\end{figure}

Fig.~\ref{fig:form_factor_time_like_a6_fullx} compares
the time-like pion and kaon form factors obtained by directly convolving
our moment-replaced numerical $x$-dependent LCDAs with the NNLO hard-scattering
kernels and by using their Gegenbauer expansions truncated at $a_6^M$,
with $M=\pi,K$.
The direct convolution requires separate treatment of the endpoints:
LaMET power corrections are enhanced as $x\to0,1$, making the
reconstructed LCDA less reliable there, while a nonzero endpoint
limit would render the form-factor convolution divergent.
We therefore parameterize the LCDA as
$x(1-x)(c_0+c_1x+c_2x^2)$ in $[0,0.05]$ and $[0.95,1]$, with two coefficients fixed by continuity of the value and first derivative at the join and the remaining coefficient fitted to the lattice results in the adjacent
intervals $[0.05,0.15]$ and $[0.85,0.95]$, respectively.
We retain the numerical LCDA between the endpoint regions.
To estimate the systematic uncertainty from this treatment,
we repeat the calculation with endpoint regions $[0,0.1]$ and
$[0.9,1]$ and fit intervals $[0.1,0.2]$ and $[0.8,0.9]$,
respectively, and include the resulting change in the form factor
in the direct-convolution band.

At larger $Q^2$, the direct convolution and the Gegenbauer expansion
through $a_6^M$ give consistent results within uncertainties for both mesons.
The direct-convolution bands reflect the statistical and
systematic uncertainties of the $x$-dependent LCDAs, including the
endpoint treatment. Together with the lattice constraints in the
central region, this treatment accounts for uncertainty in shape
information beyond the finite Gegenbauer truncation, effectively
incorporating uncertainties associated with higher moments.
While the truncated band propagates the statistical and systematic uncertainties of the retained coefficients, it makes no allowance for the discarded ones.
The direct convolution thus provides a more complete estimate of
the LCDA-input uncertainty for phenomenological predictions.

\begin{figure}
    \centering
    \includegraphics[width=0.48\linewidth]{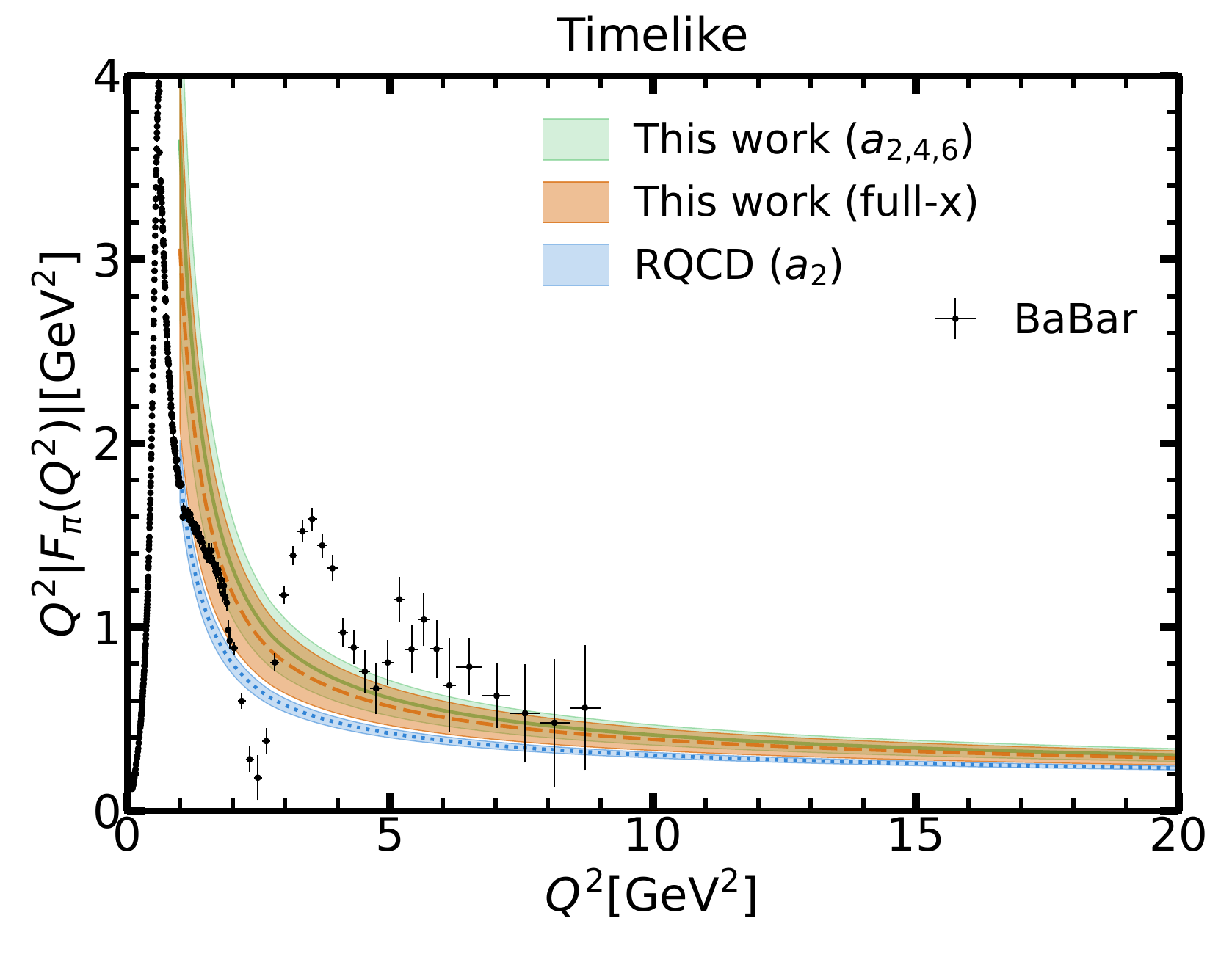}
    \includegraphics[width=0.48\linewidth]{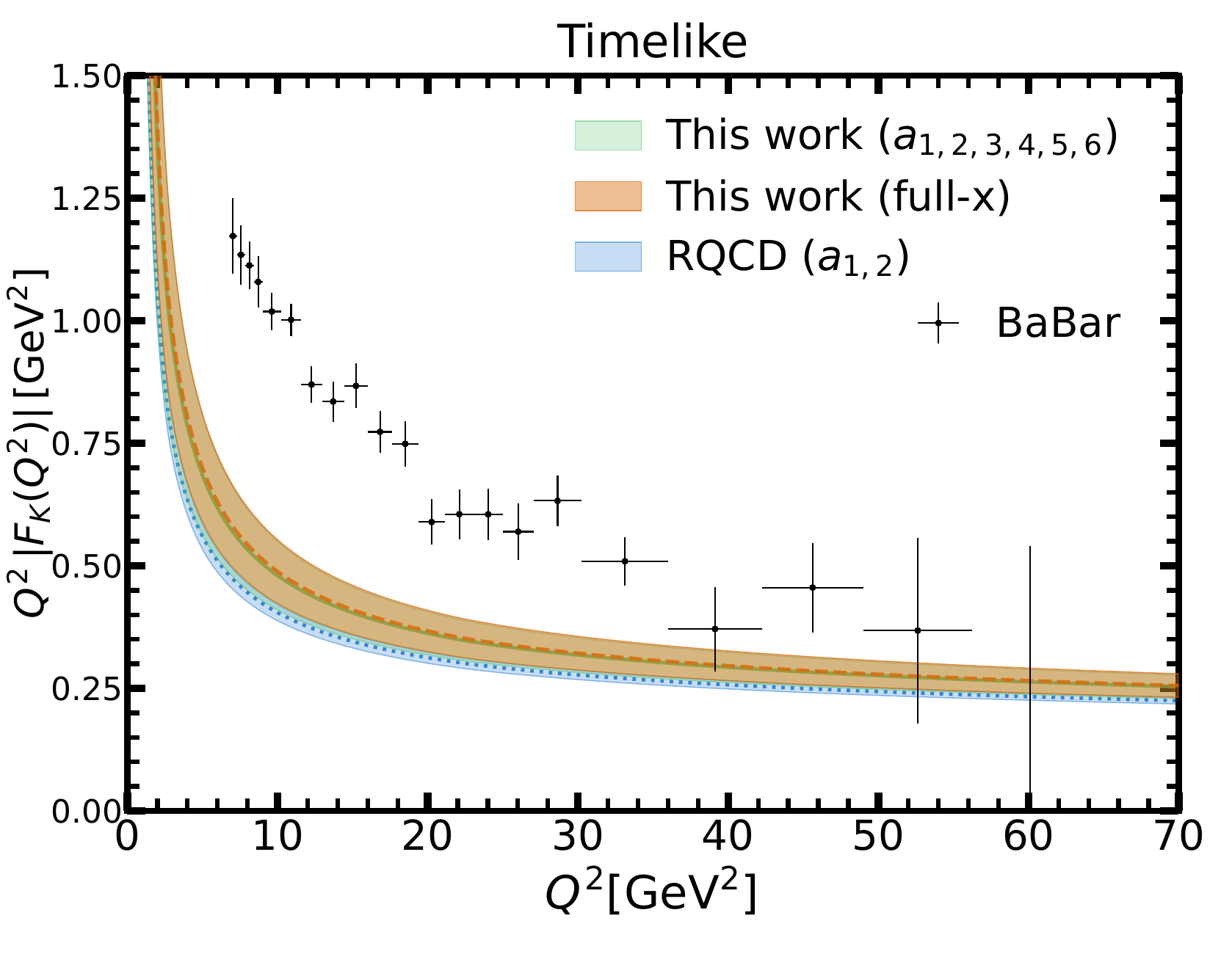}
    \caption{Time-like pion (left) and kaon (right) form factors obtained
    using our Gegenbauer moments through $a_6^M$ (green), direct numerical
    convolution of our LCDAs (orange), and the RQCD moments through $a_2^M$
    (blue), with $M=\pi,K$. The kaon expansions include odd moments.
    The NNLO setup and data are as in Fig.~\ref{fig:form_factors_combined}.
    The truncated band includes statistical and systematic uncertainties of the retained moments. The direct-convolution band includes statistical and systematic
    LCDA uncertainties, including the endpoint uncertainty estimated
    by varying the replacement and fit windows.}
    \label{fig:form_factor_time_like_a6_fullx}
\end{figure}

\end{widetext}

\end{document}